\documentclass[11pt,sort&compress]{elsarticle}
\usepackage[paper=a4paper,marginratio={1:1,5:6}]{geometry}
\makeatletter
\def\ps@pprintTitle{%
 \let\@oddhead\@empty
 \let\@evenhead\@empty
 \def\@oddfoot{\centerline{\thepage}}%
 \let\@evenfoot\@oddfoot}
\makeatother
\usepackage{natbib}
\usepackage[hyperref]{xcolor}
\definecolor{darkgreen}{rgb}{0.01, 0.75, 0.24}
\definecolor{darkblue}{HTML}{2B66D3}
\usepackage[colorlinks=true,
            linkcolor=darkblue,
            urlcolor=darkblue,
            citecolor=darkblue,linkcolor=darkblue]{hyperref}

\usepackage{amsmath}
\usepackage{amsfonts}
\usepackage{siunitx}
\usepackage{slashed}
\usepackage{accents}
\usepackage{amssymb}
\usepackage{mathrsfs}
\usepackage{mathtools}
\usepackage[utf8]{inputenc}
\usepackage[T1]{fontenc}
\let\oldbibliography\thebibliography
\renewcommand{\thebibliography}[1]{%
  \oldbibliography{#1}%
  \setlength{\itemsep}{1.4pt}%
}

\usepackage[english]{babel}

\usepackage[cal=boondox,calscaled=1]{mathalfa}
\DeclareMathAlphabet{\bbvar}{U}{BOONDOX-ds}{m}{n}
\DeclareMathAlphabet{\mathsl}{\encodingdefault}{\familydefault}{m}{sl}

\usepackage{psfrag}
\usepackage{pstool}
\usepackage{caption}
\usepackage{tabularx}
\usepackage{multirow}
\usepackage{pbox}
\usepackage{graphicx}
\newcommand{\hook}{\text{\large{$\lrcorner$}}}
\usepackage{relsize}

\newcommand{\qq}[1]{``#1''} 

\newcommand{\di}{\mathrm{d}}
\usepackage{tensor}
\newcommand{\ou}[3]{\tensor{#1}{^{#2}_{#3}}}
\newcommand{\uo}[3]{\tensor{#1}{_{#2}^{#3}}}

\newcommand{\vo}[3]{\tensor[^{\mathnormal{#1}}]{#2}{^{#3}}}
\newcommand{\vu}[3]{\tensor[^{\mathnormal{#1}}]{#2}{_{#3}}}
\newcommand{\vou}[4]{\tensor[^{\mathnormal{#1}}]{#2}{^{#3}_{#4}}}
\newcommand{\vuo}[4]{\tensor[^{\mathnormal{#1}}]{#2}{_{#3}^{#4}}}

\newcommand{\I}{\mathrm{i}} 
\newcommand{\E}{\mathrm{e}} 
\newcommand{\CC}{\mathrm{cc.}} 
\newcommand{\C}{\mathbb{C}}

\newcommand{\R}{\mathbb{R}}
\newcommand{\Z}{\mathbb{Z}}

\newcommand{\eref}[1]{(\ref{#1})}

\DeclareMathAlphabet{\bbgreek}{U}{bbold}{m}{n}

\newcommand{\mtext}[1]{\text{\it #1}}
\usepackage{tikz-cd}
\usetikzlibrary{arrows.meta, automata, 
                positioning, 
                quotes}
\usepackage[low-sup]{subdepth}

\newcommand\vpm{\mathbin{\vcenter{\hbox{
  \oalign{\hfil$\scriptstyle+$\hfil\cr
          \noalign{\kern-.3ex}
          $\scriptscriptstyle({-})$\cr}}}}}
\DeclareMathAlphabet{\sfit}{OT1}{fos}{sb}{it}
\DeclareMathAlphabet{\mathsf}{OT1}{fos}{sb}{n}

\definecolor{darkgreen}{rgb}{0.01, 0.75, 0.24}
\definecolor{darkblue}{HTML}{2B66D3}

\newcommand{\normord}[1]{{\boldsymbol{:}\mathrel{#1}\boldsymbol{:}}}
\usepackage[multiple, flushmargin,stable]{footmisc}
\let\originalleft\left
\let\originalright\right
\renewcommand{\left}{\mathopen{}\mathclose\bgroup\originalleft}
\renewcommand{\right}{\aftergroup\egroup\originalright}

\allowdisplaybreaks

\usepackage{scalerel}

\newcommand{\dbarvar}{{\mathrm{d}\mkern-7.5mu\lower.18ex\hbox{$\textasciitilde$}\mkern-1.5mu}}

\newcommand{\Tr}{\operatorname{Tr}}

\renewcommand{\emph}[1]{{\it #1}}
\usepackage{titlesec}

\usepackage{simpler-wick}

\newcommand{\ellp}{\ell_{\mathrm{P}}}
\begin{document}

\begin{abstract}
\noindent 
In this research, we continue our programme of a non-perturbative quantisation of gravity on a null surface. For each null ray, we identify an auxiliary conformal field theory (CFT) that carries a representation of the classical constraints of general relativity on a null surface. By quantising the CFT, we obtain a non-perturbative quantisation of the constraint algebra. The CFT consists of three constituent systems: A pair of scalar fields akin to the CFT of the $\beta\gamma$-system, a fermion (or boson), which is charged under a $U(1)$ gauge symmetry, and a non-abelian $T^\ast SU(1,1)$-valued boson, not identified before. These fields have the following physical interpretation: The $\beta\gamma$-system defines a quantum reference frame for time reparametrisations. The $U(1)$ charged boson (or fermion) measures the expansion of the null surface. Upon imposing the constraints, the non-linear graviton modes are the residual $SU(1,1)/U(1)$-valued observables. We compute quantum corrections to the classical constraint algebra and comment on the quantisation of area and expansion. We show that the spectrum of the area operator matches the spectrum of the flux of expansion along the null surface. Finally, we comment on the continuum limit and discuss possible limitations.
\smallskip

  \end{abstract}%
\title{Quantum Geometry of the Light Cone: Non-Perturbative Quantisation of the Gravitational Constraint Algebra}
\author{Charalampos Theofilis${}^{1,2}$ and Wolfgang Wieland${}^{1,2}$}

\address{${}^{1}$Institute for Quantum Gravity, Theoretical Physics III, Department of Physics\\Friedrich-Alexander-Universität Erlangen-Nürnberg\\Staudtstraße 7, 91058 Erlangen, Germany (EU)}
\address{${}^{2}$Erlangen Centre for Astroparticle Physics\\Friedrich-Alexander-Universität Erlangen-Nürnberg\\Nikolaus-Fiebiger-Straße 2, 91058 Erlangen, Germany (EU)
\\{\vspace{0.5em}\normalfont \today
}}

\maketitle
\vspace{-1.5em}
\hypersetup{
  linkcolor=black,
  urlcolor=black,
  citecolor=black
}
{\tableofcontents}\vspace{-0.5em}
\hypersetup{
  linkcolor=darkblue,
  urlcolor=darkblue,
  citecolor=darkblue,
}
\begin{center}{\noindent\rule{\linewidth}{0.4pt}}\end{center}

\makeatletter
\let\@afterindenttrue\@afterindentfalse
\makeatother

\section{Introduction}

\begin{flushright}
\parbox{25em}{
\noindent\small In anderer Hinsicht wieder vollzieht sich die Lösung einer geistigen Aufgabe
nicht viel anders, wie wenn ein Hund, der einen 
Stock im Maul trägt durch eine schmale Tür will: er dreht dann
den Kopf solange links und rechts, bis der Stock durchrutscht,
und ganz ähnlich tun wir's [...]\\
\phantom{x}\hfill Robert Musil, \emph{Der Mann ohne Eigenschaften} (1930).
}
\end{flushright}

\noindent In our previous research, we introduced a top-down and theory-independent framework for local amplitudes in quantum gravity \cite{Theofilis:2025ggs}. In the present research, we report on new results on the complementary viewpoint: A bottom-up approach based on the canonical and non-perturbative quantisation of gravitational null initial data \cite{Sachs:1962zzb,doublenull1,doublenull2,Chrusciel:2012ap,ChoquetBruhat:2010ih}. We present the following major results: 
First of all, we introduce a novel Fock quantisation of the gravitational phase space on a null surface in terms of an auxiliary euclidean conformal field theory (CFT). This field theory simply emerges from the usual $\I\varepsilon$-description of ordinary quantum field theory. There is no Wick rotation involved.  Our construction establishes a correspondence between the gravitational boundary data and the field content of an auxiliary CFT.  At the classical level, the boundary data is subject to constraints, which follow from the pull-back of the Einstein equations to the null surface: Upon imposing the constraints, we are left with a physical phase space 
that describes two phase space dimensions per point: These are the two modes of gravitational radiation that can cross the null surface \cite{Wieland:2021vef}. The correspondence between the CFT modes and the gravitational boundary data allows us to lift the classical constraint equations into the CFT. 
Through this construction, we obtain a non-perturbative quantisation of the Raychaudhuri equation. Next, we compute the constraint algebra and compare it with the classical Poisson algebra of the first-class and second-class constraints for general relativity on the kinematical phase space of a null surface.\smallskip 

The paper presents two secondary developments. 
First, we derive a consistency check for the quantisation of area: In our model, area can be understood as a gravitational boundary charge \cite{Wieland:2017cmf, Freidel:2020svx}. Through Noether's theorem, charges satisfy flux-balance laws: The difference of area between two consecutive cross sections of a three-dimensional null surface can be either understood as a difference of the surface charges or as a three-dimensional flux integral along the interjacent manifold. This suggests an internal consistency check: 
 The possible eigenvalues of the flux integral must match the spectra of the area operator. In this paper, we show that the spectra match. 
In addition, we comment on the continuum limit of our model. The continuum limit needs to be studied, because the model is derived through a regularisation: The two-dimensional cross sections of the null surface are tessellated into finitely many plaquettes: This allows us to sample the infinitely many $Y_{\ell m}$ angular modes by a fixed number of punctures. Fields that are smeared over these plaquettes are then promoted into CFT operators. Upon borrowing projective techniques from the the loop quantum gravity and spinfoam approaches to quantum geometry \cite{Ashtekar:1994mh,Fleischhack:2004jc,Ashtekar:1993wf,ALvacuum,Dittrich:2011ien,DittrichSteinhaus13,Dittrich:2014ala,Asante2023}, we can then define the physical Hilbert space of the model. In the continuum limit, the number of punctures is sent to infinity.
\smallskip 

Our results build on earlier results in this series \cite{Wieland:2017zkf,Wieland:2020gno,Wieland:2021vef,Wieland:2024dop,Wieland:2025LP,Wieland:2025qgx,Theofilis:2025ggs}. There are many related developments, some of which are very recent, that support our research or resonate with it. 
Rodrigo Andrade e Silva and Simone Speziale found an extension of the asymptotic radiative phase space of general relativity \cite{AndradeeSilva:2026mpa} that takes care of gravitational memory.
 One of our basic configuration variables is an $SU(1,1)$ group-valued configuration variable, which represents a non-abelian version of such gravitational memory at finite distance (a sort of gravitational mnemonomy). 
Laurent Freidel, Luca Ciambelli and Robert Leigh \cite{Ciambelli:2023mir,Ciambelli:2024swv} and Laurent Freidel and Joshua Kirklin \cite{Freidel:2026gcp,Freidel:2025ous} introduced a systematic perturbative quantisation (choice of vaccum, normal ordering, reference frames) for the spin-two graviton modes on finite null rays. The construction, albeit developed independently, utilises  similar techniques. For example, the choice of dressing time is the same \cite{Wieland:2021vef}, thus strengthening the common foundation and interoperability of the approaches. For earlier developments on the quantisation of gravitational null initial data at finite distance, we refer to research by Michael Reisenberger and Andreas Fuchs \cite{Fuchs:2017jyk,Reisenberger:2012zq,Reisenberger:2018xkn} and more recent works by Javier Peraza, Miguel Paternain and Michael Reisenberger \cite{Peraza:2019agr}.
Regarding the mathematical structure of the classical phase space, besides much earlier research \cite{Fuchs:2017jyk,Reisenberger:2012zq,Reisenberger:2018xkn,Wieland:2021vef,Wieland:2017zkf,Hopfmuller:2016scf}, there is a very recent paper by Oleksandra Hrytseniak, Luca Mrini, Aldo Riello and Michele Schiavina \cite{Hrytseniak:2026ebu}.
For connections to local observable algebras, relational observables, the quantisation of edge modes and quantum reference frames we refer to \cite{Rovelli:1990pi,DonnellyGiddings2015,Donnelly:2016auv,Wieland:2017cmf,Geiller:2019bti,Freidel:2020xyx,Carrozza:2021gju,Francois:2021aa,Freidel:2023bnj,Giacomini:2017zju,Giacomini:2018gxh,Hoehn:2019fsy,Carrozza:2021sbk,Kabel:2023jve,Giesel:2024xtb,Araujo-Regado:2024dpr,Fewster:2025ijg,Neri:2026vak,Kowalski-Glikman:2026bwg}. 
 Much of our results implicitly use elements of Carrollian geometry, for which there is a vast literature, see \cite{Ciambelli:2019lap,Donnay:2019jiz,Adami:2023wbe,Freidel:2024emv} and references therein. It would be interesting to strengthen the connections. Our construction borrows heavily from techniques originally built for the quantisation of isolated horizons \cite{Ashtekar:1999wa,Ashtekar:2000eq,Isohorizonreview,Engle:2010kt,DiazPoloPranzetti,FernandoBarbero:2009ai,Ghosh:2014rra}, but now the condition of vanishing expansion is dropped.\footnote{At the quantum level, such a condition could, in any case, only be satisfied on average---otherwise we run into conflict with the Heisenberg uncertainty relations. If the expansion vanishes sharply, the conjugate variable, which defines a quantum reference clock, has infinite fluctuations.} In addition, we utilise methods from the spinor representation of spin networks states \cite{Girelli:2005ii,twist,komplexspinors,Wieland:2017zkf}, and the quantisation of fermions in canonical loop quantum gravity \cite{Thiemannfermihiggs,thiemann}.

  \medskip

The paper is organised as follows. \hyperref[sec2]{Section 2} is a basic review to improve the pedagogical presentation of past results: We explain the construction of the gravitational bulk and boundary phase space on a partial null initial surface in terms of an $SU(1,1)/U(1)$ current algebra \cite{Wieland:2021vef,Wieland:2024dop,Wieland:2025LP,Wieland:2025qgx,Theofilis:2025ggs}. Using these variables, we introduce the gravitational constraints that define the physical phase space. We review the definition of a teleological clock (dressing time), which enters the kinematical phase space as an independent scalar degree of freedom \cite{Wieland:2021vef}. This clock can be then used to construct relational observables at the null boundary. \hyperref[sec3]{Section 3} develops the quantisation of the kinematical phase space in terms of an auxiliary CFT. In this CFT, shear and expansion form part of a loop algebra constructed from the natural Poisson algebra of $T^\ast SU(1,1)$. The main technical results of this research are developed in \hyperref[sec4]{Section 4}. Upon lifting the constraints into the auxiliary CFT, we compute their algebra. We obtain quantum corrections and a (positive) central charge among the Virasoro generators of reparametrisations of the null coordinate. In \hyperref[sec5]{Section 5}, we prove a quasi-local Ward identity for the gravitational boost charge (the area of a two-dimensional cross section of the null surface). Finally, we discuss in \hyperref[sec6]{Section 6} the continuum limit and how to define the physical Hilbert space. The paper contains an appendix in which we identify the correct operator ordering of the energy momentum tensor of the $SU(1,1)$ modes of the CFT.  The entire research programme---achieving quantum gravity through the quantisation of classical null initial data---is errected on a few tacit assumptions. In the conclusion, after a brief summary of results, we challenge our assumptions and consider where the programme could fail.\medskip

Our notation follows earlier research in this series: The metric signature is $(-$$+$$+$$+$$)$, $a,b,c,\dots$ are abstract indices \cite{penroserindler} for tensor fields in spacetime or at the null boundary itself. In case of confusion, we follow the convention of \cite{ashtekar} and use a prefix to distinguish fields defined intrinsically on the null surface boundary from fields that live in the interior of spacetime. When dealing with differential forms, we often drop abstract indices, in particular when they appear under an integral. In addition, $A,B,C,\dots=0,1$ are spinor indices \cite{penroserindler}, and $\alpha,\beta,\gamma=0,1,2,3,\dots$ are internal Lorentz indices \cite{Krasnov_2020}. In handling the CFT, we follow common notation in the literature \cite{CFT}: If $A(z)$ and $B(z)$ are holomorphic fields, their normally ordered product is $(AB)(z)$ and $A(z)B(w)=\pm B(w)A(z)$ denotes their radially ordered product with the relative sign depending on whether $A$ and $B$ satisfy bosonic or fermionic (anti)-commutation relations.

\section{Bulk and Boundary Phase Space on Null Initial Surfaces}\label{sec2}
\begin{flushright}
\parbox{25em}{
\noindent \small Selbst eine philosophische Abhandlung verstehen wir besser, wenn wir sie nicht \emph{zur Gänze} auf\-fressen in einem Zug,  sondern uns nur ein Detail herauspicken, von welchem wir dann auf das Ganze kommen, wenn wir Glück haben.\newline
\phantom{x}\hfill Thomas Bernhard, \emph{Alte Meister: Eine Komödie} (1985).
}
\end{flushright}

\subsection{Self-Dual Decomposition and Covariant Phase Space}
This section is a pedagogical summary of our earlier results reported in \cite{Wieland:2017zkf,Wieland:2021vef,Wieland:2025LP,Wieland:2017cmf}. Our starting point is the $\gamma$-Palatini--Holst action \cite{holst}. Given a configuration of the tetrad $\ou{e}{\alpha}{a}$ and the $\mathfrak{so}{(1,3)}$ spin connection $\ou{A}{\alpha}{\beta a}$ on an (orientable) topological manifold $\mathcal{M}$ in four spacetime dimensions, the action is the functional
\begin{equation}
S_{\mathcal{M}}[e,A]=\frac{1}{16\pi G}\int_{\mathcal{M}}\left(\ast(e_\alpha\wedge e_\beta)-\frac{1}{\gamma}(e_\alpha\wedge e_\beta)\right)\wedge F^{\alpha\beta}[A],\label{gamma-actn}
\end{equation}
where $\ou{F}{\alpha}{\beta}=\di\ou{A}{\alpha}{\beta}+\ou{A}{\alpha}{\gamma}\wedge\ou{A}{\gamma}{\beta}$ is the $\mathfrak{so}(1,3)$-valued field strength. This action has two coupling constants: Newton's constant $G$ (in units of $c=1$) and the Barbero--Immirzi parameter $\gamma$ \cite{Immirziparam,Barberoparam}, which is dimensionless. The operator \qq{$\ast$} is the internal Hodge dual on Lorentz tensor-valued differential forms, i.e.\ $\ast(e_\alpha\wedge e_\beta)=\frac{1}{2}\uo{\varepsilon}{\alpha\beta}{\alpha'\beta'}e_{\alpha'}\wedge e_{\beta'}$. The action and resulting field equations do no assume invertible tetrads.
This means that the Lorentz tensor-valued volume elements
\begin{equation}
d^n v_{\alpha_1\dots \alpha_{4-n}}=\frac{1}{n!}\varepsilon_{\alpha_1\dots \alpha_4}e^{\alpha_{4-n+1}}\wedge\dots\wedge e^{\alpha_4}
\end{equation}
may be degenerate. If, on the other hand, the tetrads are invertible, we can use them to measure angles, lengths, areas, three-volumes and four-volumes. For example, the area is the length of $d^2v_{\alpha\beta}$, i.e.\ $\mathrm{Ar}[\mathcal{C}]=\int_{\mathcal{C}}{\text{\small$\sqrt{\tfrac{1}{2}|d^2v_{\alpha\beta}d^2v^{\alpha\beta}|}$}}$, which becomes an operator at the quantum level \cite{PhysRevD.47.1703}. 
If the four-volume $d^4v$ does not vanish, the tetrad is invertible and the field equations are equivalent to the Einstein equations in terms of metric variables \cite{Krasnov_2020}. Using either the notation of differential forms, or the more standard tensor notation, the field equations impose both the vanishing of torsion and the vanishing of all curvature components other than the spin two Weyl component. This is the same as to say 
\begin{align}
\nabla e_\alpha=0\Leftrightarrow 2\nabla_{[a}\ou{e}{\alpha}{b]}=0,\label{Eeq1}\\
\ast \ou{F}{\alpha}{\beta}\wedge e^\beta =0\Leftrightarrow R_{ab}=0,\label{Eeq2}
\end{align}
where $R_{ab}[e,A]=\ou{R}{c}{acb}[e,A]$ and $R_{abcd}[e,A]=\ou{F}{\alpha}{\beta cd}[A]e_{\alpha a}\ou{e}{\beta}{b}$ denotes the curvature tensor and $\nabla_a$ is the $SO(1,3)$ covariant---or when acting on spinors, $SL(2,\C$) covariant---exterior derivative. We stress that the Barbero--Immirzi parameter drops out of the equations of motion.\smallskip

At the quantum level, the Barbero--Immirzi parameter determines the relative scale between the Planck area $\ellp^2=8\pi \hbar G/c^3$ and the fundamental loop quantum gravity area gap \cite{AshtekarLewandowskiArea,Ashtekar:2021kfp}. Thus, although $\gamma$ falls out of the classical equations of motion (\ref{Eeq1}, \ref{Eeq2}), it matters at the quantum level, where it controls the quantum fluctuations of the torsion scalar $\varepsilon^{\alpha\beta\gamma\delta}F_{\alpha\beta cd}[A]\ou{e}{c}{\gamma}\ou{e}{d}{\delta}$, see \cite{Freidel:2005sn}. In fact, the classical theory is not completely oblivious to $\gamma$ either. The  Barbero--Immirzi parameter alters the classical Poisson commutation algebra of gravitational edge modes \cite{Wieland:2017cmf,Wieland:2021vef,Freidel:2020svx}. This by itself is an important observation that informs us about the quantum theory. The Poisson algebra of classical observables emerges from an $\hbar\rightarrow 0$ semiclassical limit of the operator product expansion. Given coherent states $|p,q\rangle$, the Poisson algebra results from the limit $\{\cdot,\cdot\}|_{p,q}=\lim_{\hbar\rightarrow 0}\frac{\I}{\hbar}\langle p,q|[\cdot,\cdot]|p,q \rangle$ of expectation values. Thus, any finite $\gamma\neq 0$ must alter the algebra of the gravitational boundary charges (area, mass, energy, angular momentum) at the quantum level. Through flux balance laws, this alteration can then also leave an imprint on the spectrum of the radiative modes (gravitational radiation) \cite{Wieland:2025qgx,Wieland:2025LP}.\smallskip

This observation becomes manifest when considering the pre-symplectic potential on the covariant phase space
\begin{equation}
\Theta_{\Sigma}=\frac{1}{16\pi G}\int_{\Sigma}\left(\ast(e_\alpha\wedge e_\beta)-\frac{1}{\gamma}(e_\alpha\wedge e_\beta)\right)\wedge \bbvar{d}A^{\alpha\beta},\label{sympl-pot-0}
\end{equation}
which is obtained in one line from \eref{gamma-actn} through Stokes's theorem and noting that $\bbvar{d}\ou{F}{\alpha}{\beta}=\nabla\bbvar{d}\ou{A}{\alpha}{\beta}$, where $\bbvar{d}$ denotes the anti-commuting exterior derivative on the infinite-di\-men\-sion\-al space of  field configurations at the initial surface \cite{1987CrnkovicWitten,Ashtekar:1990gc,Wald:1999wa,G:2022ger}. When taking the pull back of \eref{sympl-pot-0} to the solution space of the field equations, we obtain the pre-symplectic potential on the physical phase space. On-shell, the second term vanishes, but only up to a boundary term proportional to $e_\alpha\wedge\bbvar{d}e^\alpha$. This is so because of $e_\beta\wedge\bbvar{d}A^{\alpha\beta}=-\bbvar{d}(\nabla e^\alpha)+\nabla(\bbvar{d}e^\alpha)\approx \nabla(\bbvar{d}e^\alpha)$. Thus, $\gamma$ alters the representation of boundary observables.\medskip

In what follows, we restrict the initial surface to be null. As we have argued elsewhere \cite{Theofilis:2025ggs}, this has numerous technical, conceptual and operational advantages.\footnote{Intuitively, a null hypersurface serves as a two-dimensional probe that moves at the speed of light through spacetime. Radiation can hit this probe only from one side of the interface. Furthermore, null hypersurfaces are \emph{ruled surfaces} generated by null rays, which are geodesics. This ruling serves as a natural scaffolding to construct relational observables \cite{Rovelli2001} from point coincidences of abstract null rays.} In fact, one of the strange particularities of four spacetime dimensions is that on null surfaces, there exist self-dual two-forms that neatly combine the two terms in \eref{sympl-pot-0} into one complex expression. It is at this point that it is useful to introduce a Newman--Penrose \cite{penroserindler,newmanpenrose} co-tetrad\footnote{When necessary, we introduce a prefix to distinguish fields that are obtained by taking the pull back to the null surface from fields defined in the interior of spacetime, thus $\varphi^\ast_{\mathcal{N}}[\vo{4}{k}{}]_a=k_a\in T^\ast\mathcal{N}$.} $(\vu{4}{k}{a},\vu{4}{\ell}{a},\vu{4}{m}{a},\vu{4}{\bar{m}}{a})$, in which one of its null vectors is surface orthogonal and aligned to the null boundary: 
\begin{equation}
\varphi^\ast_{\mathcal{N}}[\vo{4}{\ell}{}]_a=0,\qquad \vu{4}{\ell}{}_{[a}\nabla_b\vu{4}{\ell}{}_{c]}=0.
\end{equation}
The elements of the Newman--Penrose tetrad are normalised such that the only non-vanishing contractions are 
\begin{equation}
\vu{4}{k}{a}\vo{4}{\ell}{a}=-\vu{4}{m}{a}\vo{4}{\bar{m}}{a}=-1.
\end{equation}
The normalisation is chosen such that both $\vo{4}{k}{a}$ and $\vo{4}{\ell}{a}$ are future pointing. To match the Newman--Penrose co-tetrad $(\vu{4}{k}{a},\vu{4}{\ell}{a},\vu{4}{m}{a},\vu{4}{\bar{m}}{a})$ with the configuration variables $(\vou{4}{e}{\alpha}{a},$ $\vou{4}{A}{\alpha}{\beta a})$ that enter the pre-symplectic potential \eref{sympl-pot-0}, we introduce an associate spinor dyad $(k^{A},{\ell}^{A})$ on $\mathcal{N}$, normalised as $\epsilon_{AB}{k}^{A}{\ell}^{B}={k}_{A}{\ell}^{A}=1$, such that we can write
\begin{equation}
\varphi^\ast_{\mathcal{N}}[\vou{4}{e}{A\bar{A}}{}]_a=
-\I \ell^{A}{\bar\ell}^{\bar{A}}k_{a}+\I {\ell}^{A}{\bar k}^{\bar{A}}{\bar{m}}_{a}+\I{k}^{A}{\bar\ell}^{\bar{A}}{m}_{a}.
\end{equation}
We can then insert this decomposition back into the pre-symplectic potential \eref{sympl-pot-0}. In this way, we obtain the null surface pre-symplectic potential in terms of the Newman--Penrose variables,
\begin{equation}
\Theta_{\mathcal{N}}=\left[\frac{\I}{8\pi\gamma G}(\gamma+\I)\int_{\mathcal{N}}\ell_{(A}\big(\ell_{B)}k-k_{B)}m\big)\wedge\bar{m}\wedge\bbvar{d}A^{AB}\right]+\CC,\label{sympl-pot-1}
\end{equation}
where $\ou{A}{A}{Ba}$ is the complex Ashtekar connection \cite{newvariables} on $\mathcal{N}$. The two two-forms $k\wedge m$ and $k\wedge \bar{m}$ are (anti)-self-dual, i.e.\ $\ast (k\wedge m)=\I(k\wedge m)$. In addition, there is the area two-form $\varepsilon=-\I m\wedge \bar{m}$, which defines the oriented area of any two-dimensional surface $\mathcal{C}\subset\mathcal{N}$,
\begin{equation}
\mathrm{Ar}[\mathcal{C}]=\int_{\mathcal{C}}\varepsilon.\label{areaoprtr}
\end{equation}
Notice that the pre-symplectic potential \eref{sympl-pot-1} is manifestly invariant under boosts, $U(1)$ rotations and null rotations, parametrised by $\alpha,\lambda\in\R$ and $f\in\C$ respectively,
i.e.\
\begin{multline}
(k_A,\ell_A,m_a,k_a)\rightarrow \big(\E^{-\frac{1}{2}(\lambda+\I\alpha)}(k_A+\bar{f}\ell_A),\E^{\frac{1}{2}(\lambda+\I\alpha)}\ell_A,\\\E^{\I\alpha}m_a,\E^{-\lambda}(k_a+\bar{f} m_a+{f}\bar{m}_a)\big).\label{frame-rot}
\end{multline}
This observation is important, because it allows us to immediately set $k=-\di u$ given an appropriate clock variable along $\mathcal{N}$. See \hyperref[sec2.3]{Section 2.3} below.

\subsection{A Few Important Connection Coefficients}
To better understand the physical meaning of the various terms that appear in the pre-symplectic potential \eref{sympl-pot-1}, we need to review a few basic elements of null surface geometries \cite{newmanpenrose,penroserindler} and the relationship with our choice of variables and action. Notation and presentation follow earlier works in this series \cite{Wieland:2021vef,Wieland:2017cmf,Wieland:2025qgx}. \smallskip

First of all, we note that the metric at the null surface is degenerate,
\begin{equation}
q_{ab}:=\varphi^\ast_{\mathcal{N}}g_{ab}=2 m_{(a}\bar{m}_{b)},\label{q-def}
\end{equation}
which shows that the co-frame fields $(m_a,\bar{m}_a)$ on $\mathcal{N}$ define an orthonormal co-basis. The metric is clearly invariant under $U(1)$ frame rotations sending $m_a$ into $\E^{\I\alpha}m_a$. The other linearly independent $U(1)$ invariant bilinear that we can build from them is the area two-form already mentioned above
\begin{equation}
\varepsilon_{ab}:=-2\I m_{[a}\bar{m}_{b]}.\label{epsi-def}
\end{equation}
In loop quantum gravity, this two-form becomes an operator, whose flux is quantised \cite{FernandoBarbero:2009ai,Wieland:2017cmf}. This is a direct consequence of $0<\gamma<\infty$ and the compactness of the   group of $U(1)$ frame rotations. Both the metric $q_{ab}$ and the area two-form $\varepsilon_{ab}$ are orthogonal to the null vectors that generate the null surface,
\begin{equation}
q_{ab}\ell^b=\varepsilon_{ab}\ell^b=0.
\end{equation}
In what follows, we identify $\ell^a\in T\mathcal{N}$ with the restriction of the Newman--Penrose basis vector $\vo{4}{\ell}{a}\in T\mathcal{M}$ to the null surface.
\smallskip

Next, we need to consider derivatives. Since the $q_{ab}$-metric is degenerate, there is no natural metric compatible covariant derivative available on $\mathcal{N}$. Instead, we have to work with the structures at hand. A structureless manifold is always equipped with a Lie derivative, which can be used to compute the shear  and expansion of the null congruence $\{\ell^a\}$ generating $\mathcal{N}$. In fact,
\begin{equation}
\mathcal{L}_\ell m=\ell\hook \di m =\left(+\I\varphi_{(\ell)}+\frac{1}{2}\vartheta_{(\ell)}\right)m+\sigma_{(\ell)}\bar{m},\label{Lie-m}
\end{equation}
where $\mathcal{L}_\ell(\cdot)$ is the Lie derivative intrinsic to $\mathcal{N}$. In here, $\vartheta_{(\ell)}$ denotes the expansion, which measures the fractional change of area along the null generators, i.e.\
\begin{equation}
\mathcal{L}_\ell\varepsilon=\vartheta_{(\ell)}\varepsilon.
\end{equation}
In addition, $\sigma_{(\ell)}$, which is the shear, combines the two components of the shear tensor $\sigma_{ab}=\bar{\sigma}_{(\ell)}m_am_b+\CC$ into one complex number. The Lie derivative of $m_a$ along $\ell^a$ also generates a $U(1)$ phase $\varphi_{(\ell)}$, which is the null component of the $U(1)$ connection
\begin{equation}
\Gamma_a = \I k_AD_a\ell^A+\CC,\quad \varphi_{(\ell)}=-\ell^a\Gamma_a,\label{Gamma-def}
\end{equation}
where $D$ is the $SL(2,\C)$ covariant derivative for the Ashtekar connection \cite{ashtekar} on the null surface, i.e.\ $D=\varphi^\ast_{\mathcal{N}}\nabla$. On any two-dimensional spacelike cut $\mathcal{C}$ of $\mathcal{N}$, the pull-back of the $U(1)$ connection $\Gamma_a$ to $\mathcal{C}$ is nothing but the $U(1)$ spin connection associated to the $U(1)$ frame fields $(\varphi^\ast_\mathcal{C} m_a,\varphi^\ast_\mathcal{C}\bar{m}_a)$. In particular, if the torsionless equation is satisfied, which we shall assume in this section throughout, the pull-back of $\di\Gamma$ to $\mathcal{C}$ is (twice) the Gaußian curvature of $\mathcal{C}$.\smallskip

Besides the $U(1)$ frame rotations, there is an additional abelian gauge symmetry: dilations of the null normal sending $\ell^a$ into $\E^\lambda \ell^a$. The associated connection is the null surface version of the extrinsic curvature,
\begin{equation}
K_a= k_AD_a\ell^A+\CC
\end{equation}
The component of $K_a$ into the direction of $\ell^a$ determines the non-affinity of the null generators,
\begin{equation}
\vo{4}{\ell}{b}\nabla_b\vo{4}{\ell}{a} =\kappa_{(\ell)}\vo{4}{\ell}{a},\quad\kappa_{(\ell)}=\ell^aK_a. 
\end{equation}
The sum $K_a-\I \Gamma_a$ is an abelian null surface anaologue of the selfdual Ashtekar connection on a spacelike hypersurface. Its components are given by
\begin{equation}
k_AD_a\ell^A=-\frac{1}{2}\left(\kappa_{(\ell)}+\I\varphi_{(\ell)}\right)k_a+\mathcal{j}\bar{m}_a+\bar{\mathcal{j}}m_a,\label{kDl}
\end{equation}
where $k_a=\varphi^\ast_{\mathcal{N}}[\vu{4}{k}{}]_a$. The spatial components of this one-form are $\mathcal{j}$ and $\bar{\mathcal{j}}$, which represent currents related to angular momentum \cite{Wieland:2021vef,Wieland:2020gno}.\smallskip

Finally, we should also note the relationship between the spin connection and shear and expansion. Upon imposing the torsionless equation, we obtain
\begin{equation}
\ell_AD_a\ell^A=-\left(\frac{1}{2}\vartheta_{(\ell)}m_a+\bar{\sigma}_{(\ell)}m_a\right).\label{lDl}
\end{equation}
If we compare this equation with our earlier expression for the Lie derivative of the co-dyad $(m_a,\bar{m}_a)$ in equation \eref{Lie-m}, we see that $\ell_AD_a\ell^A$ extracts  the $U(1)$ invariant part of $\mathcal{L}_\ell m_a$. Combining \eref{kDl} and \eref{lDl} it is easy to show that the Raychaudhuri equation, i.e.\ the ${\ell}^{a}{\ell}^{b}$-component of the Einstein equations is nothing but
\begin{equation}
\ell_A D^2\ell^A\wedge \bar{m}=0.\label{Rychdhr-cons1}
\end{equation}
Notice that we have written here the Raychaudhuri equation as a three-form, which is, we believe, the proper way to understand it in a theory, where we do not assume the tetrads to be globally invertible. Indeed, in the first-order formalism, the Einstein equations impose the vanishing of the vector-valued three-forms $\ast F_{\alpha\beta}\wedge e^\beta=0$. Only by dividing \eref{Rychdhr-cons1} by the three-volumene element $-\I k\wedge m\wedge \bar{m}$, which may diverge at caustics, do we obtain the more familiar form
\begin{equation}
\mathcal{L}_l[\vartheta_{(\ell)}]-\kappa_{(\ell)}\vartheta_{(\ell)}+\frac{1}{2}\vartheta_{(\ell)}^2=-2\sigma_{(\ell)}\bar{\sigma}_{(\ell)}.\label{Rychdhr-cons2}
\end{equation}
\subsection{Teleological Clocks and $SU(1,1)$ Reference Frames on the Null Surface}\label{sec2.3}
We have argued earlier that local amplitudes for gravitational observables can be successively constructed from a quantum representation of the bulk (radiative modes) and boundary modes (edge modes) on a single slab of null geometry. Amplitudes are then built by a (quantum) characteristic gluing procedure \cite{Aretakis:2021lzi} in which tensor products of vacuum states are entangled across two-dimensional corners by summing over the interjacent boundary (edge) modes \cite{Theofilis:2025ggs}.  
The restriction to such null initial data can be understood as a mere gauge fixing of the diffeomorphism group in which the initial surface is composed of a possibly infinite number of null slabs $\{\mathcal{N}_i\}_{i}$ glued across co-dimension two corners $\{\mathcal{C}_{ij}\}_{\langle ij\rangle}$. The key advantage compared to other gauge fixings, which are typically based on e.g.\ constant mean curvature slices \cite{Mercati:2014aa,Gomes:2011zi,Isenberg:2013iva,Isenberg:2021nzn} or matter reference fields \cite{Domagala:2010bm}, is that null surfaces come with a natural ordering structure: Each null surface is generated by its null rays. Further, null rays can be used to define point coincidences. Along each null slab, we can then introduce a monotonically increasing time coordinate $\mathcal{U}$ (assuming no closed timelike curves) that transforms covariantly under diffeomorphisms $\varphi$ of the null surface, i.e.\
\begin{equation}
\mathcal{U}[g_{ab}]\circ\varphi=\mathcal{U}[\varphi^\ast g_{ab}]
\end{equation}
Each event on the null slab is then labelled by the light ray it intersects and the momentary reading of the clock $\mathcal{U}$. In this way, we obtain geometric reference frames that allow us to construct relational observables---Rovelli's evolving constants of motion \cite{PhysRevD.42.2638,Rovelli:1989jn}.\smallskip

In what follows, we briefly review how to construct a convenient choice for such clocks (dressing time) on an elementary null slab of geometry. In addition, we explain how to introduce $SU(1,1)/U(1)$-valued data to characterise the cross sectional geometry \cite{Wieland:2021vef}. From the perspective of the $SU(2)$ spin network representation of Riemannian quantum geometry \cite{Haggard:2023tnj}, the appearance of $SU(1,1)$ variables may seem perhaps a little unexpected: On a spacelike hypersurface, we have a $SU(2)$ spin network representation, because $SU(2)$ is the (universal cover) of the little group of the normal vector to the hypersurface. On a null hypersurface, the normal vector is light like, its little group is  $ISO(2)$. One might thus expect to see a representation of quantum null geometries in terms of $ISO(2)$ spin network states. However, this intuition is misleading. The constraints are more difficult to handle. For more details we refer to the discussion in \cite{Panella:2025fkj}.\smallskip

 To proceed, we assume each elementary null slab $\mathcal{N}$ has the topology of a two-sphere $\mathcal{C}\simeq S_2$ times an open interval, e.g.\ $(-\pi,\pi)$. To introduce a reference frame on each such null slab $\mathcal{N}$, we proceed as follows. First of all, we choose a fiducial round two sphere metric $q^{o}_{ab}$ on $\mathcal{C}$ with spherical coordinates $\vec{\theta}=(\vartheta,\varphi)$. Setting their Lie derivative along the null generators to zero, i.e.\ requiring that $\mathcal{L}_\ell\vartheta=0$ and $\mathcal{L}_\ell\varphi=0$, we can then extend these coordinates along the entire null generators obtaining angular coordinates on $\mathcal{N}$. In this way, we obtain a fiducial co-dyad on the null hypersurface
\begin{equation}
m^{(0)}=\frac{1}{\sqrt{2}}\left(\di\vartheta-\I\sin\vartheta\,\di\varphi\right).
\end{equation}
The physical Newman--Penrose co-dyads $m_a$ and $\bar m_a$ on $\mathcal{N}$, which we considered above, can be expressed in terms of the latter through a simple matrix rotation,
\begin{equation}
\begin{pmatrix}
m\\\bar{m}
\end{pmatrix}=
\Omega
\begin{pmatrix}
a & b\\
\bar{b} & \bar{a}
\end{pmatrix}
\begin{pmatrix}
m^{(0)}\\\bar{m}^{(0)}
\end{pmatrix}
, 
\end{equation}
in which $\Omega$ is the conformal factor and the $SU(1,1)$ matrix
\begin{equation}
S:=\begin{pmatrix}
a & b\\
\bar{b} & \bar{a}
\end{pmatrix}
\end{equation}
has determinant one, i.e.\ $a\bar{a}-b\bar{b}=1$. The conformal factor $\Omega$ is a measure for how much the physical area two-form $\varepsilon_{ab}$ on $\mathcal{N}$ deviates from the fiducial area two-form of the round two-sphere,
\begin{equation}
\varepsilon_{ab}=\Omega^2\varepsilon^{(0)}_{ab}\equiv-\I \Omega^2 m^{(0)}\wedge\bar{m}^{(0)}.
\end{equation}
The $SU(1,1)$ matrix on the other hand has three degrees of freedom. One of them is an unphysical $U(1)$ phase that generates $U(1)$ rotations of the co-dyads sending $m_a$ into $\E^{\I\alpha}m_a$. The other two represent the time-ordered integral of the shear tensor. In other words, the $SU(1,1)$ matrix describes a notion of gravitational memory \cite{memory_frauendiener}.\smallskip

Next, we extend $(\vartheta,\varphi)$ into a three-dimensional coordinate system on $\mathcal{N}$ by choosing a third independent auxiliary time coordinate $u:\mathcal{N}\rightarrow (-\pi,+\pi)$ such that $u=\pm\pi$ labels events at the future (past) boundary of $\mathcal{N}:\partial\mathcal{N}=\mathcal{C}^{-1}_+\cup\mathcal{C}_-$. The corresponding vector field $l^a=\partial^a_u$ is null. In what follows, we treat the coordiante system $(u,\vartheta,\varphi)$ as an auxiliary background structure, thus
\begin{equation}
\bbvar{d}u=\bbvar{d}\theta=\bbvar{d}\varphi=0.
\end{equation}

Given the clock $u$, we obtain shear and expansion in terms of ordinary partial derivatives of the elementary configuration variables $S:\mathcal{N}\rightarrow SU(1,1)$ and $\Omega:\mathcal{N}\rightarrow\R$. Going back to \eref{Lie-m}, we can now make the identifications
\begin{align}
\Omega^{-2}\frac{\di}{\di u}\Omega^2&=\vartheta,\label{theta-defntn}\\
\frac{\di}{\di u} SS^{-1}&=\varphi J +\sigma \bar{X} +\bar{\sigma}X\label{shear-defntn},
\end{align}
in which $\vartheta$ is the expansion, $(\sigma,\bar{\sigma})$ is the shear and $\varphi$ denotes the $u$-component of the abelian connection \eref{Gamma-def}. In addition, we introduced the matrices
\begin{equation}
J=
\begin{pmatrix}
+\I & 0\\
0 & -\I
\end{pmatrix},\qquad
X=
\begin{pmatrix}
0& 0\\
1 & 0
\end{pmatrix},\qquad
\bar{X}=
\begin{pmatrix}
0& 1\\
0 & 0
\end{pmatrix}.\label{palimatrices}
\end{equation}

To link the auxiliary null time coordinate $u$ with a physical clock, we consider first the non-affinity $\kappa$ and the expansion of the auxiliary null vector $l^a:l^a|_{\partial\mathcal{N}}=\partial^a_u$, i.e.\
\begin{equation}
l^b\nabla_bl^a=\kappa l^a,\qquad \mathcal{L}_l\varepsilon=\vartheta \varepsilon.
\end{equation}
Next, we solve the differential equations
\begin{align}
&\frac{\di}{\di u}\mathcal{U}=\E^{\chi},\label{clock-fix-1}\\
&\frac{\di}{\di u}\chi=\kappa -\frac{1}{2}(p-1)\vartheta,\label{clock-fix-2}
\end{align}
for a free parameter $p$ and boundary conditions
\begin{equation}
\mathcal{U}\big|_{\mathcal{C}_\pm}=\pm\pi.
\end{equation}
Notice that these boundary conditions make the construction teleological: By solving (\ref{clock-fix-1}, \ref{clock-fix-2}) for the given boundary conditions, the clock variable will depend on the entire history along $\mathcal{N}$. Given this clock, we can now introduce the dressed fields
\begin{equation}
\sigma_\circ = \sigma\E^{-\chi},\quad\vartheta_\circ = \vartheta \E^{-\chi},\qquad\varphi_\circ=\varphi \E^{-\chi}.
\end{equation}

The solution to these first-order differential equations (\ref{clock-fix-1},\ref{clock-fix-2}) defines a coordinate transformation $(u,\vec{\theta})\rightarrow\big(\mathcal{U}(u,\vec{\theta})\big)$. The new vector field $\mathring{\ell}^a:=\partial^a_{\mathcal{U}}$ is again null and simply given by $\partial^a_{\mathcal{U}}=\E^{-\chi}\partial^a_u$. This clock is constructed in such a way that the non-affinity and expansion of the correspoonding null congruence $\{\ell_\circ^a\}$ satisfy
\begin{equation}
\kappa_\circ+\frac{1}{2}(p-1)\vartheta_\circ=0,
\end{equation}
where $\vartheta_\circ$ and $\kappa_\circ$ are determind through
\begin{align}
\vartheta_\circ =\Omega^{-1}\frac{\di}{\di\mathcal{U}}\Omega^2,\\
\mathring{\ell}^b\nabla_b\mathring{\ell}^a=\kappa_\circ\mathring{\ell}^a.
\end{align}

Upon choosing this teleological clock, i.e.\ the dressing time $\mathcal{U}$, the Raychaudhuri equation \eref{Rychdhr-cons1} turns into a Schrödinger-type differential equation at zero energy,
\begin{equation}
\frac{\di^2}{\di\mathcal{U}^2}\Omega^p=-p\sigma_\circ\bar{\sigma}_\circ\Omega^p.\label{Rychdhr-cons3}
\end{equation}
The analogy with the Schrödinger equation helps us with our internal visualisation of the  solutions to this equation. In this analogy, the conformal factor plays the role of the wave function, $\hat{T}=-\frac{1}{2}\frac{\di^2}{\di\mathcal{U}^2}$ is the kinetic term and $\hat{V}=-\tfrac{p}{2}\sigma_\circ\bar{\sigma}_\circ$ is the potential.\footnote{We are aware that the analogy is a bit of a stretch. When solving the Schrödinger equation on the interval $[-\pi,\pi]$, we need to impose boundary conditions: For example, the wave function should vanish at the boundary or be $2\pi$-periodic. When solving \eref{Rychdhr-cons3} we will usually not impose such conditions, but rather impose $\Omega_\pm(\vec{\theta})=\Omega(\mathcal{U}=\pm\pi,\vec{\theta})$ for free boundary data $\Omega_\pm(\vec{\theta})$ at $\partial\mathcal{N}$, see e.g.\ \cite{Wieland:2025LP}.}\smallskip

So far, we left the parameter $p$ unspecified. Geometrically, $p=1$ may seem a good choice. In that case, $\mathcal{U}$ is simply an affine time coordinate $(\kappa_\circ=0)$. However, there are other considerations to be made. In quantum gravity, as Eugenio Bianchi likes to stress, areas are more fundamental than lengths. For $p=2$, the Raychaudhuri equation \eref{Rychdhr-cons3} turns into a simple second order differential equation for the area element on the null surface \cite{Wieland:2021vef}. In loop quantum gravity, area is quantised. If we want to understand how these area quanta, or \emph{embadons} in the terminology of Luca Ciambelli, Laurent Freidel and Robert Leigh \cite{Ciambelli:2024swv}, evolve between consecutive cross sections of the null surface, the value $p=2$ seems a more appropriate choice. From now on, we thus consider $p=2$ such that \eref{Rychdhr-cons3} turns into
\begin{equation}
\frac{\di^2}{\di\mathcal{U}^2}\Omega^2=-2\sigma_\circ\bar{\sigma}_\circ\Omega^2.\label{Rychdhr-cons4}
\end{equation}
This equation is solved for given shear $\sigma_\circ=\E^\chi\sigma$, which is to be inferred from the time derivative of the $SU(1,1)$ modes on $\mathcal{N}$, see \eref{shear-defntn} above.

\subsection{Canonical Variables and Mode Expansion}
The symplectic potential \eref{sympl-pot-1} contains gauge redundancies: Besides the frame rotations considered in \eref{frame-rot}, there are diffeomorphisms of $\mathcal{N}$ and internal $SL(2,\C)$ transformations. The internal $SL(2,\C)$ gauge redundancy can be removed in one stroke by considering the one-forms $k_AD\ell^A$ and $\ell_AD\ell^A$, see \eref{kDl} and \eref{lDl} above, which allow us to write\footnote{This can be most easily shown by first noting that any pair of normalised spin frames $(k_A,\ell_A)$ and $(k_A',\ell_A')$, normalised as $k_A\ell^A=k'_A\ell'^A=1$, are related by a local $SL(2,\C)$ transformation. This implies that any variation of $(k_A,\ell_A)$  can be always made undone by a gauge transformation of both the Ashtekar connection $\ou{A}{A}{Ba}$ and the spin frame $(k_A,\ell_A)$, which, in turn, gives rise to the  boundary term in the second line.}
\begin{multline}
 \Theta_{\mathcal{N}}=\left[\frac{\I}{8\pi\gamma G}(\gamma+\I)\int_{\mathcal{N}}\right.\left(-k\wedge\bar{m}\wedge\bbvar{d}(\ell_AD\ell^A)+m\wedge\bar{m}\wedge\bbvar{d}(k_AD\ell^A)\right)+\\
\left.+\int_{\partial\mathcal{N}}\pi_A\bbvar{d}\ell^A\right]+\CC,\label{sympl-pot-2}
\end{multline}
where we introduced the spinor-valued boundary mode
\begin{equation}
\pi_A=\frac{\I}{8\pi\gamma G}(\gamma+\I)\varphi^\ast_{\partial\mathcal{N}}\left[(\ell_A k-k_A m)\wedge\bar{m}\right].\label{pi-spinr-def}
\end{equation}
The first line of \eref{sympl-pot-2} contains the shear degrees of freedom, which are collected into the one-form $\ell_AD\ell^A$. Then, there is also $k_AD\ell^A$, which contains the expansion and non-affinity of the null congruence. The non-affinity $\kappa_{(\ell)}$ transforms under an infinitesimal boost as $\delta_\lambda[\ell^a]=\lambda\ell^a$, whereas $\kappa_{(\ell)}$ transforms as a connection coefficient: $\delta[\kappa_{(\ell)}]=\lambda\kappa_{(\ell)}+\ell^b\nabla_b\lambda$. As mentioned above, see \eref{frame-rot}, the pre-symplectic potential is invariant under these transformations: The three-dimensional integral over $\mathcal{N}$ gives rise to a boundary term, which is precisely canceled by the variation of the boundary spinor $\delta_\lambda[\ell^A]=\frac{\lambda}{2}\ell^A$. In short, $\Theta_{\mathcal{N}}(\delta_\lambda)=0$. This means that we can choose, without loss of generality, from all possible spin frames $(\mathring{k}_A,\mathring{\ell}_A)$ and associate null vector $\mathring{\ell}^a\in T\mathcal{N}$ and co-frame field $\mathring{k}_a\in T^\ast \mathcal{N}$ any possible representative.\smallskip

In the previous section, we introduced a $p$-parameter family of teleological clocks $\mathcal{U}$ and then restricted ourselves to the case of $p=2$, in which the area element $\Omega^2$ grows linearly for shear-free null surfaces. We can now align this clock with a spin frame  $(\mathring{k}_A,\mathring{\ell}_A)$ such that
\begin{align}
\mathring{k}_a&=\I\mathring{k}^A\mathring{\bar{k}}^{\bar{A}}\varphi^\ast_{\mathcal{N}}[\vu{4}{e}{A\bar{A}}]_a=-[\di\mathcal{U}]_a\in T^\ast\mathcal{N},\\
\mathring{\ell}^a&=\I\mathring{\ell}^A\mathring{\bar{\ell}}^{\bar{A}}\vuo{4}{e}{A\bar{A}}{a}\big|_{\mathcal{N}}=\partial^a_{\mathcal{U}}=\dot{\mathcal{U}}\partial^a_u\in T\mathcal{N}.
\end{align}
The next step is to evaluate the pre-symplectic potential for this particular choice of teleological clock and associate spin frame  $(\mathring{k}_A,\mathring{\ell}_A)$. At the same time, we can now also partially fix the diffeomorphism group of $\mathcal{N}$ to vertical diffeomorphisms that preserve the null direction. Under this restriction, all variations of the null vector $\mathring{\ell}^a$ will satisfy
\begin{equation}
\bbvar{d}\mathring{\ell}^a\propto\mathring{\ell}^a.\label{horizontal-gauge}
\end{equation}
On the other hand, diffeomorphisms that would violate this condition are generated by a boundary charge, which is simply given by the boundary current
\begin{equation}
J_\xi[\mathcal{C}_\pm]=\pm\oint_{\mathcal{C}_\pm}\pi_A\xi^aD_a\ell^A.\label{J-def-charge}
\end{equation}
at the upper (lower) boundary of $\mathcal{N}$ with $\xi^a\in T\mathcal{C}$, see \cite{Wieland:2017zkf,Wieland:2021vef}.\smallskip

The condition \eref{horizontal-gauge} is very helpful in actual calculations, because it greatly simplifies the symplectic structure. For example, it allows us to say
\begin{equation}
\bbvar{d}\mathring{\ell}^a=-\mathring{k}_b(\bbvar{d}\mathring{\ell}^b)\mathring{\ell}^a=+\bbvar{d}(\mathring{k}_b)\mathring{\ell}^b\mathring{\ell}^a=-\bbvar{d}[\di\mathcal{U}]_b\mathring{\ell}^b\mathring{\ell}^a=-\di[\bbvar{d}\mathcal{U}]_b\mathring{\ell}^b\mathring{\ell}^a=-\mathcal{L}_{\mathring{\ell}}[\bbvar{d}\mathcal{U}]\mathring{\ell}^a.
\end{equation}
This, in turn, simplifies the second term in \eref{sympl-pot-2},
\begin{align}\nonumber
&m\wedge \bar{m}\wedge\bbvar{d}(\mathring{k}_AD\mathring{\ell}^A)=-\mathring{k}\wedge m\wedge \bar{m}\,\mathring{\ell}^a\bbvar{d}(\mathring{k}_AD_a\mathring{\ell}^A)=\\
\nonumber&\qquad =-\mathring{k}\wedge m\wedge \bar{m}\,\bbvar{d}(\mathring{\ell}^a\mathring{k}_AD_a\mathring{\ell}^A)
-\mathcal{L}_{\mathring{\ell}}[\bbvar{d}\mathcal{U}]\mathring{k}\wedge m\wedge \bar{m}\,\mathring{\ell}^a\mathring{k}_AD_a\mathring{\ell}^A=\\
&\qquad =-\mathring{k}\wedge m\wedge \bar{m}\,\bbvar{d}(\mathring{\ell}^a\mathring{k}_AD_a\mathring{\ell}^A)
-\mathcal{L}_{\mathring{\ell}}[\bbvar{d}\mathcal{U}]\, m\wedge \bar{m}\wedge\mathring{k}_AD\mathring{\ell}^A.
\end{align}
It also simplifies the first term in \eref{sympl-pot-2}, because it implies through $\mathring{\ell}^a\bbvar{d}m_a=-m_a\bbvar{d}\mathring{\ell}^a=0$ that we then also have
\begin{equation}
\bbvar{d}m=\frac{1}{2}\Omega^{-2}\bbvar{d}\Omega^2-\frac{\I}{2}\Tr\left(J\bbvar{d}SS^{-1}\right)m+\Tr\left(X\bbvar{d}SS^{-1}\right)\bar{m},
\end{equation}
where $\Tr(\cdot)$ is the trace in the $\mathfrak{su}(1,1)$ algebra. Bringing everything together, we obtain the identity
\begin{align}
\nonumber\Theta_{\mathcal{N}}&=-\frac{1}{16\pi G}\int_{\partial\mathcal{N}}d^2v_o\,\bbvar{d}\Omega^2+\int_{\partial\mathcal{N}}\left(\pi_A\bbvar{d}\ell^A+\CC\right)+\\
&+\frac{1}{8\pi G}\int_{\mathcal{N}}d^2v_o\wedge\bbvar{d}[\di\mathcal{U}]\frac{\di}{\di\mathcal{U}}\Omega^2+\frac{1}{8\pi\gamma G}\int_{\mathcal{N}}d^2v_o\wedge\bbvar{d}[\di\mathcal{U}\varphi_\circ]\Omega^2+\nonumber\\
&+\int_{\mathcal{N}}\di\mathcal{U}\wedge d^2v_o\Tr\left(\Pi_\circ\bbvar{d}SS^{-1}\right).\label{sympl-pot-3}
\end{align}
In here, $d^2v_o$ denotes the fiducial area $d^2v_o=-\I\,m^{(0)}\wedge\bar{m}^{(0)}$. In addition, we introduced the $\mathfrak{su}(1,1)$-valued current
\begin{equation}
\Pi_\circ=-\frac{1}{16\pi\gamma G}\vartheta_\circ\Omega^2 J-\frac{1}{8\pi\gamma G}(\gamma+\I)\sigma_\circ\Omega^2\bar{X}
-\frac{1}{8\pi\gamma G}(\gamma-\I)\bar{\sigma}_\circ\Omega^2{X}.
\end{equation}
To obtain a quantum representation of the physical phase space, we proceed as follows: First of all, we lift each term in \eref{sympl-pot-3} separately into the quantum theory. Then, we impose the constraints that reduce them to the physical phase space. At the kinematical level, there are three independent sectors: the chronoton, which is the phase space for the logarithm of the lapse function $\dot{\mathcal{U}}$, the embadon sector, which takes care of the $U(1)$ holonomy and the quantisation of the expansion, and the $SU(1,1)$ sector which contain the shear degrees of freedom. In what follows, we briefly review the construction.

\subsubsection{Chronoton Sector}
First of all, we have the chronoton $\chi$  and its canonical momentum $p_\chi$, which measures the expansion of the null generators,
\begin{align}
\E^\chi&=\dot{\mathcal{U}}> 0,\\
p_\chi&=\frac{1}{8\pi G}\frac{\di}{\di u}\Omega^2.
\end{align}
The chronoton measures the rate in which the physical clock $\mathcal{U}$ runs relative to the unphysical fiducial coordinate $u$. 
The third term in equation \eref{sympl-pot-3} shows that this choice of variables is consistent with the kinematical Poisson brackets
\begin{equation}
\big\{p_\chi(u,\vec{\theta}),\chi(u',\vec{\theta}')\big\}=\delta(u-u')\delta^{(2)}(\vec{\theta},\vec{\theta}'),
\end{equation}
where $\delta^{(2)}$ is the two-dimensional Dirac distribution. On each cut, this distribution is normalised as $\oint_{\mathcal{C}}d^2v_o\,\delta^{(2)}=1$. Next, we introduce a mode expansion
\begin{align}
\chi&=\frac{1}{\sqrt{2\pi}}\sum_{n=-\infty}^\infty \chi_n(\vec{\theta})\E^{-\I nu},\label{chi-mode}\\
p_\chi&=\frac{1}{\sqrt{2\pi}}\sum_{n=-\infty}^\infty p_n(\vec{\theta})\E^{-\I nu}.\label{pchi-mode}
\end{align}
We obtain the algebra
\begin{equation}
\big\{p_n(\vec{\theta}),\chi_m(\vec{\theta}')\big\}=\delta_{m+n}\delta^{(2)}(\vec{\theta},\vec{\theta}').\label{p-chi-poisson}
\end{equation}
In here, $\chi$ (chronoton) is dimensionless, whereas $p_\chi$ has dimensions of $\hbar$.
\subsubsection{Embadino Sector}
Next, we introduce the embadino,\footnote{Terminology taken from Laurent Freidel and collaborators, see \cite{Ciambelli:2024swv}.} which is the square root of the conformal factor dressed with the holonomy of the $U(1)$ spin connection along the light rays
\begin{equation}
b=\frac{1}{\sqrt{8\pi\gamma G}}\sqrt{\left|\frac{\di}{\di u}\Omega^2\right|}\E^{+\I\varsigma \Delta},\label{b-def}
\end{equation}
where $\Delta$ is the $U(1)$ angle
\begin{equation}
\Delta(u,\vec{\theta})=\int_0^u\di u'\,\E^{\chi(u',\vec{\theta})}\varphi_\circ(u',\vec{\theta}).\label{Delta-def}
\end{equation}
In addition, $\varsigma$ is the sign\footnote{At the quantum level, this becomes a spin operator: $\hat{\varsigma}|\psi_\pm\rangle=\pm|\psi_\pm\rangle$ that measures the sign of the expansion of the null surface. In quantum gravity, we can thus have quantum superpositions of ingoing and outgoing null surfaces. This resonates with recent ideas in quantum foundations on quantum superpositions of causal structures \cite{Oreshkov:2012aa,Brukner:2014aa,Castro-Ruiz:2017gzs}.  }
\begin{equation}
\varsigma = \operatorname{sign}\left(\frac{\di}{\di u}\Omega^2\right).
\end{equation}
From the fourth term in \eref{sympl-pot-3}, we infer the Poisson commutation relations
\begin{equation}
\big\{b(u,\vec{n}),\bar{b}(u',\vec{n}')\big\}=\I\,\delta(u-u')\delta^{(2)}(\vec{\theta},\vec{\theta}').\label{metaspin-def}
\end{equation}
We introduce the mode expansion,
\begin{align}
b(u,\vec{\theta})&=\frac{1}{\sqrt{2\pi}}\sum_{n=-\infty}^\infty b_n(\vec{\theta})\E^{-\I nu},\\
\bar{b}(u,\vec{\theta})&=\frac{1}{\sqrt{2\pi}}\sum_{n=-\infty}^\infty \bar{b}_n(\vec{\theta})\E^{-\I nu},
\end{align}
in which the coefficients satisfy the reality conditions $(b_n)^\ast=\bar{b}_{-n}$. The resulting Heisenberg oscillator algebra is 
\begin{equation}
\big\{b_n(\vec{n}),\bar{b}_m(\vec{n}')\big\}=\I\delta_{m+n}\delta^{(2)}(\vec{\theta},\vec{\theta}'),\label{b-b-Poisson-modes}
\end{equation}
in which the embadino has dimensions of $\sqrt{\hbar}$.

\subsubsection{SU(1,1) sector} 
Finally, we have the non-abelian variables that take values in $SU(1,1)$ and its Lie algebra. We introduce the currents
\begin{align}
\mu(u,\vec{\theta})&=\mu_i(u',\vec{\theta}')T^i=\Big(\frac{\di}{\di u}S(u,\vec{\theta})\Big)S^{-1}(u,\vec{\theta}),\\
\Pi(u,\vec{\theta})&=\Pi_i(u',\vec{\theta}')T^i=\E^{\chi(u,\vec{\theta})}\Pi_\circ(u,\vec{\theta}).
\end{align}
In here, $T_i$ are $\mathfrak{su}(1,1)$ generators. For the corresponding metric and the structure functions of the algebra, we use the following notation
\begin{equation}
g_{ij}=\Tr(T_iT_j),\qquad [T_i,T_j]=\uo{f}{ij}{k}T_k,
\end{equation}
where $g_{ij}$ is the signature $(-$$+$$+)$ Killing metric. To connect this representation with our earlier choices, see \eref{palimatrices}, we introduce a triad $(t^i,m^i,\bar{m}^i)$ that satisfies 
\begin{equation}
g_{ij}t^it^j=-1,\qquad g_{ij}m^i\bar{m}^j=1,\qquad g_{ij}t^im^j=g_{ij}m^im^j=0,\label{t-m-mbar}
\end{equation}
such that we can set
\begin{equation}
T_it^i=\frac{1}{\sqrt{2}}J,\qquad T_im^i=X,\qquad T_i\bar{m}^i=\bar{X}.
\end{equation}
We then also have
\begin{equation}
\uo{f}{ij}{k}t^im^j=-\sqrt{2}\,\I\, m^k,\quad\uo{f}{ij}{k}t^i\bar{m}^j=\sqrt{2}\,\I\,\bar{m}^k,\quad \uo{f}{ij}{k}m^i\bar{m}^j=\sqrt{2}\,\I\,t^k.
\end{equation}

The final term in \eref{sympl-pot-3} is the symplectic potential for $T^\ast SU(1,1)$. The corresponding Poisson commutation relations are
\begin{align}
\big\{\Pi_i(u,\vec{\theta}),S(u',\vec{\theta}'\big\}&=\delta(u-u')\delta^{(2)}(\vec{\theta},\vec{\theta}')T_iS(u',\vec{\theta}),\label{Pi-S-Poiss}\\
\big\{\Pi_i(u,\vec{\theta}),\Pi_j(u',\vec{\theta}'\big\}&=\delta(u-u')\delta^{(2)}(\vec{\theta},\vec{\theta}')\uo{f}{ij}{k}\Pi_k(u',\vec{\theta}).\label{Pi-Pi-Poiss}
\end{align}
We introduce a mode expansion of the currents, i.e.\
\begin{align}
\Pi_i(u,\vec{\theta})&=\frac{1}{2\pi}\sum_{n=-\infty}^\infty \Pi_{i|n}(\vec{\theta})\E^{-\I nu},\label{Pi-modes}\\
\mu_i(u,\vec{\theta})&=\sum_{n=-\infty}^\infty\mu_{i|n}(\vec{\theta})\E^{-\I nu}.\label{mu-modes}
\end{align}
The Poisson brackets (\ref{Pi-S-Poiss}, \ref{Pi-Pi-Poiss}) for these currents are given by\footnote{In here, the vertical stroke between indices is added as a separator to aide reading.}
\begin{align}
\big\{\Pi_{i|n}(\vec{\theta}),\mu_{j|m}(\vec{\theta}')\big\}&=+\I n g_{ij}\delta_{n+m}\delta^{(2)}(\vec{\theta},\vec{\theta}')-\delta^{(2)}(\vec{\theta},\vec{\theta}')\uo{f}{ij}{k}\mu_{k|n+m}(\vec{\theta}),\label{S-Pi-Poiss-modes}\\
\big\{\Pi_{i|n}(\vec{\theta}),\Pi_{j|m}(\vec{\theta}')\big\}&=-\delta^{(2)}(\vec{\theta},\vec{\theta}')\uo{f}{ij}{k}\Pi_{k|m+n}(\vec{\theta}),\label{Pi-Pi-Poiss-modes}
\end{align}
Notice that these Poisson brackets are consistent with the physical dimensions of these fields: the current $\mu_j$ is dimensionless and $\Pi_j:[\Pi_j]=\unit{\joule\second}$ has dimensions of angular momentum (per solid angle).

\subsection{Constraints}
The Poisson brackets (\ref{p-chi-poisson}, \ref{b-b-Poisson-modes}, \ref{S-Pi-Poiss-modes}, \ref{Pi-Pi-Poiss-modes}) define the symplectic structure of the kinematical phase space (we only list non-vanishing brackets). We obtain the physical phase space by imposing that the following first-class and second class-constraints vanish. 

\begin{enumerate}
\item\emph{Hamiltonian constraint}. The Hamiltonian or Raychaudhuri constraint, which is the generator of angle-dependent reparametrisations of the null coordinate $u\mapsto f(u,\vec{\theta})$, is given by
\begin{equation}
H[N]=\int_{\mathcal{N}}d^3v_o\left[p_\chi(N\dot{\chi}+\dot{N})+\frac{\I}{2}(\bar{b}\dot{b}-\CC)+N\Tr(\Pi\dot{S}S^{-1})\right],\label{Ham-def-1}
\end{equation}
where $\dot f=\partial_u f$ denotes the partial time derivative with respect to the fiducial (undynamical) time variable $u$ and $d^3v_o$ is the fiducial measure
\begin{equation}
d^3v_o=\di u\wedge d^2v_o,\qquad d^2v_o=-\I\, m^{(0)}\wedge\bar{m}^{(0)}.
\end{equation}
Physical configurations must satisfy $H[N]=0$ for all test functions $N:\mathcal{N}\rightarrow\R$ that vanish at the boundary of $\mathcal{N}$. The boundary condition needs to be satisfied, because otherwise $H[N]$ only vanishes up to a boundary term that depends on the expansion at the upper and lower cuts,
\begin{equation}
H[N]\approx\frac{1}{8\pi G}\int_{\partial\mathcal{N}}d^2v_oN\frac{\di}{\di u}\Omega^2,\label{Hmltn-def}
\end{equation}
where \qq{$\approx$} means equality up to terms constrained to vanish. The Hamiltonian constraint $H[N]$ is a first-class constraint provided the boundary condition $N|_{\partial\mathcal{N}}=0$ is satisfied.\smallskip
\item\emph{Gauß constraint}. Next, we have the Gauß constraint, which is the generator of $U(1)$ frame rotations,
\begin{equation}
G[\Lambda]=\int_{\mathcal{N}} d^3v_o\,\Lambda[\varsigma \bar{b}b+2Q],\label{Gauss-def}
\end{equation}
where we introduced the $U(1)$ current
\begin{equation}
Q=-\frac{1}{2}\Tr(\Pi J)=-\frac{1}{\sqrt{2}}\Pi_jt^j,
\end{equation}
with $J$ given in \eref{palimatrices}. The constraint $G[\Lambda]=0$ is to be imposed for all test functions $\Lambda=\bar{\Lambda}$. As generator of a $U(1)$ gauge symmetry, it is a first-class constraint.\smallskip
\item\emph{Second-class constraints}. Finally, we wave the second-class constraints. They are the phase-matching constraint $\Psi[\lambda]=0$, the expansion-matching constraint $\Upsilon[\lambda]=0$ and the shear-matching constraint $\Xi[\nu]=\bar{\Xi}[\bar{\nu}]=0$, which are to be imposed for all test functions $\lambda:\mathcal{N}\rightarrow\R$ and $\nu:\mathcal{N}\rightarrow\C$. The constraints are explicitly given by the null surface integrals
\begin{align}
\text{$U(1)$ phase-matching:}\hspace{-1em}&&\Psi[\lambda]&=\int d^3v_o\,\lambda\left[\frac{\I}{2}(\bar{b}\dot{b}-\CC)+\gamma^{-1}p_\chi\varphi\right],\label{Psi-def}\\
\text{expansion-matching:}\hspace{-1em}&&\Upsilon[\lambda]&=\int d^3v_o\,\lambda\Big[p_\chi+2\gamma Q\Big],\label{Y-def}\\\label{Xi-def}
\text{shear-matching:}\hspace{-1em}&&\Xi^+[\nu_+]&=\int d^3v_o\,\nu_+\left[\Pi_j+\frac{1}{8\pi\gamma G}(\gamma+\I)\mu_j\Omega^2\right]m^j,\\
&&\Xi^-[\nu_-]&=\int d^3v_o\,\nu_-\left[\Pi_j+\frac{1}{8\pi\gamma G}(\gamma-\I)\mu_j\Omega^2\right]\bar{m}^j,\label{Xi-def2}
\end{align}
where $\Omega^2$ is defined as the integral
\begin{equation}
\Omega^2(u,\vec{\theta})=8\pi G\int_{-\pi}^u\di u'\, p_\chi(u',\vec{\theta}),\label{Om-def}
\end{equation}
and $\varphi$ is the $u$-component of the $U(1)$ connection,
\begin{equation}
\varphi=-\frac{1}{\sqrt{2}}\mu_jt^j.
\end{equation}
Notice that in \eref{Om-def} we implicitly chose an initial condition for the conformal factor: as $u\rightarrow-\pi$, the conformal factor $\Omega^2$ goes to zero. The initial cut collapses into the tip of a light cone. At the quantum level, this boundary condition turns into a regularity condition of the conformal factor near the origin, see \eref{Om-regular} below.\medskip

We notice that the shear matching constraints (\ref{Xi-def}, \ref{Xi-def2}) are akin to a non-abelian version of a set of Landau oscillators on $L^2(\C,-\I\,\di z\wedge\di \bar{z})$. If we recall the definition of the  Landau oscillators
\begin{align}
a&=\frac{1}{\sqrt{2}}\left(\frac{p}{\bar{\omega}}-\I\omega\bar{z}\right),\hspace{-6em}& a^\dagger &=\frac{1}{\sqrt{2}}\left(\frac{\bar{p}}{\omega}+\I\bar{\omega}z\right),\\
b&=\frac{1}{\sqrt{2}}\left(\frac{\bar{p}}{{\omega}}-\I\bar\omega{z}\right),\hspace{-6em}& b^\dagger &=\frac{1}{\sqrt{2}}\left(\frac{{p}}{\bar\omega}+\I\omega\bar{z}\right).
\end{align}
where $p=-\I\frac{\partial}{\partial z}$ and $\bar{p}=-\I\frac{\partial}{\partial \bar{z}}$, it is clear that the constraints (\ref{Xi-def}, \ref{Xi-def2}) are a non-abelian version in which we have an operator-valued complex frequency $\omega\sim\frac{\gamma+\I}{\gamma-\I}\Omega$ that contains the Immirzi angle $\theta_\gamma=(\gamma+\I)/(\gamma-\I)$. 
\end{enumerate}

\section{Auxiliary Boundary Conformal Field Theory}\label{sec3}
The basic idea of this section is to identify a non-perturbative quantisation of the constraints (\ref{Hmltn-def}, \ref{Gauss-def}, \ref{Psi-def}, \ref{Xi-def}, \ref{Y-def}) on the Hilbert space of an auxiliary conformal field theory (CFT), whose operator product expansion (OPE) returns the classical Poisson commutation relations (\ref{p-chi-poisson}, \ref{b-b-Poisson-modes}, \ref{S-Pi-Poiss-modes}, \ref{Pi-Pi-Poiss-modes}) in the $\hbar\rightarrow 0$ limit.\smallskip

The starting point is to introduce a regularisation of the infinitely many $Y_{\ell m}$ modes by introducing a tessellation of the two-dimensional cross-section into $N$ pairwise disjoint plaquettes $\mathcal{C}_I:\bigcup_{I=1}^N\mathcal{C}_I=\mathcal{C}$ that each contain a marked point $\vec{\theta}_I$. We can then introduce the smeared variables
\begin{align}
\chi(u,I)&=\chi(u,\vec{\theta}_I),\\
p_\chi(u,I)&=\int_{\mathcal{C}_I}d^2v_o\,p_\chi(u,\vec{\theta}),\\
b(u,I)&=\int_{\mathcal{C}}d^2v_o\,b_\chi(u,\vec{\theta})\,\delta_I^{(1)}(\vec{\theta}),\\
\bar{b}(u,I)&=\int_{\mathcal{C}}d^2v_o\,b_\chi(u,\vec{\theta})\delta_I^{(1)}(\vec{\theta}),\\
S(u,I)&=S(u,\vec{\theta}_I),\\
\Pi_i(u,I)&=\int_{\mathcal{C}_I}d^2v_o\,\Pi_i(u,\vec{\theta}),
\end{align}
where $\delta_I^{(1)}(\vec{\theta})=\sqrt{\delta^{(2)}(\vec{\theta},\vec{\theta}_I)}$ is a distributional half-density. What makes this truncation useful is that neither the constraints nor the Poisson brackets contain angular derivatives. In short, we arrive at a simple Poisson algebra in each sector. For example,
\begin{equation}
\big\{b(u,I),\bar{b}(u',J)\big\}=\I\,\delta(u-u')\delta_{IJ},
\end{equation}
and equally for the other variables. In what follows, we restrict the entire construction to a single plaquette, thus dropping the labels $I=1,\dots, N$. \smallskip

Next, we quantise the kinematical phase space in terms of an auxiliary CFT. To illustrate the basic idea, consider, for a moment, a classical scalar field degree of freedom $\phi(u)$ on the null surface $\mathcal{N}$. We identify its operator version $\check{\phi}(u)$ with an auxiliary quantum field $\hat{\phi}(z)$ on the complex plane such that all $n$-point functions satisfy
\begin{equation}
\big\langle \emptyset\big|\mathcal{T}(\check{\phi}(u_1)\dots\check{\phi}(u_{n}))\big|\emptyset\big\rangle:=\lim_{\varepsilon\searrow 0}\big\langle\mathcal{R}\big(\hat{\phi}(\E^{\I(1-\I\varepsilon))u_1})\dots\hat{\phi}(\E^{\I(1-\I\varepsilon))u_n})\big)\big\rangle_{\mathrm{CFT}}\label{CFT-strtgy}
\end{equation}
 where $\mathcal{T}(\dots)$ is the time ordering along the null surface and $\mathcal{R}(\dots)$ is the radial ordering of the auxiliary CFT. The complexification that sends $u$ into $(1-\I\varepsilon)u$ is simply the usual Feynman $\I\varepsilon$-procedure. The $n$-point functions depend on a choice of vacuum \eref{CFT-strtgy}. We will argue below that it is the null surface analogue of the Ashtekar--Lewandowski \emph{no-geometry vacuum} \cite{ALvacuum,status,Fleischhack:2004jc,thiemann}.
 In what follows, we follow common CFT notation: hat(chek)s above operators are dropped, the product of two operators $A(z)B(w)$ is always understood as radially ordered, and radial normal ordering and operator contractions are defined as
\begin{align}
\normord{AB}(z)&\equiv (AB)(z)=\frac{1}{2\pi\I}\int_{K_o(z)}\di x\frac{1}{x-z}A(x)B(z),\\
\nonumber A(z)B(w)&=\sum_{n=-\infty}^\infty\frac{\{AB\}_n(w)}{(z-w)^n}\\
&\equiv \wick{\c1{A(z)} {\c1{B(w)}} }+\sum_{n=0}^\infty(z-w)^n\{AB\}_{-n}(w),\\
 A(z)B(w)&\sim\wick{\c1{A(z)} {\c1{B(w)}} },
\end{align}
where $\{AB\}_n(w)$ are the coefficients of the OPE and $K_o(z)$ is a small circle around $x$, which is shrunk into $x$ upon performing the integral, see \cite{CFT}.
\subsection{Chronoton Sector}
The conformal factor (embadon) and the chronoton are bosonic fields with OPE
\begin{align}
\Omega^2(z)\chi(w)&\sim - 4\hbar G\ln(z-w),\label{Om-chi-OPE}\\
\chi(z)\Omega^2(w)&\sim - 4\hbar G\ln(z-w).\label{Om-chi-OPE2}
\end{align}
In addition, we set
\begin{equation}
p_\chi(z):=\frac{\I}{8\pi G}(\partial\Omega^2)(z),\label{pchi-def}
\end{equation}
such that the only non-trivial OPE among $p_\chi(z)$ and $\chi(z)$ is
\begin{equation}
p_\chi(z)\chi(w)\sim\frac{\hbar}{2\pi \I}\frac{1}{z-w}.\label{p-chi-OPE}
\end{equation}
The correspondence to the null surface degrees of freedom can be inferred from the mode expansion (\ref{chi-mode}, \ref{pchi-mode}). We obtain
\begin{align}
\chi(z)&=\frac{1}{\sqrt{2\pi}}\sum_{n=-\infty}^\infty\chi_n\frac{1}{z^n},\label{chi-serie}\\
p_\chi(z)&=\frac{1}{\sqrt{2\pi}}\sum_{n=-\infty}^\infty p_n\frac{1}{z^{n+1}}\label{p-serie}
\end{align}
The OPEs (\ref{Om-chi-OPE}, \ref{Om-chi-OPE2}, \ref{pchi-def}) are chosen such that the coefficients $\{p_n\}_{n\in\Z}$ and $\{\chi_n\}_{n\in\Z}$ that appear in the Laurent expansion of the operators define a Heisenberg algebra, which agrees with the canonical quantisation of the classical Poisson algebra for the coefficients that appear in the mode expansion on the null sheet, see (\ref{chi-mode}, \ref{pchi-mode}). In the same way, we will proceed for all other fields. The factor of $z^{-1}$ takes care of a measure factor, which appears because of the identification $\di u=-\I z^{-1}\di z$ on the (unit) circle.

\subsection{Embadino Sector}
In the previous section, following terminology of Laurent Freidel and collaborators in \cite{Ciambelli:2024swv}, we introduced the embadino, which is the bosonic or fermionic square root of the expansion. In terms of the auxiliary CFT, it has the mode expansion
\begin{align}
b(z)&=\frac{1}{\sqrt{2\pi}}\sum_{n=-\infty}^\infty b_n\frac{1}{z^{n+\frac{1}{2}}},\\
\bar{b}(z)&=\frac{1}{\sqrt{2\pi}}\sum_{n=-\infty}^\infty \bar{b}_n\frac{1}{z^{n+\frac{1}{2}}}.
\end{align}
The embadino is charged under $U(1)$ frame rotations at the null cone. By itself, it is not $U(1)$ gauge invariant, only its norm squared is, which defines the expansion of the null surface. This implies that we are free to choose either bosonic or fermionic commutation relations
\begin{align}
b(z)\bar{b}(w)&\sim\frac{\hbar}{2\pi}\frac{1}{z-w},\\
\bar{b}(z)b(w)&\sim\mp\frac{\hbar}{2\pi}\frac{1}{z-w}.
\end{align}
In the fermionic case, the signs of the two equations agree.
\subsection{SU(1,1) Sector}
Finally, there are the $SU(1,1)$ modes. Going back to the classical Poisson brackets, we infer the OPE
\begin{align}
\mu_i(z)\mu_j(w)&\sim 0,\\
\Pi_i(z)\mu_j(w)&\sim\frac{\hbar}{2\pi}g_{ij}\frac{1}{(z-w)^2}+\frac{\I\hbar}{2\pi}\uo{f}{ij}{k}\frac{1}{z-w}\mu_k(w),\label{pi-mu-OPE}\\
\mu_i(z)\Pi_j(w)&\sim\frac{\hbar}{2\pi}g_{ij}\frac{1}{(z-w)^2}+\frac{\I\hbar}{2\pi}\uo{f}{ij}{k}\frac{1}{z-w}\mu_k(w),\label{mu-pi-OPE}\\
\Pi_i(z)\Pi_j(w)&\sim\frac{\I\hbar}{2\pi}\uo{f}{ij}{k}\frac{1}{z-w}\Pi_k(w),\label{pi-pi-OPE}
\end{align}
In addition, we set
\begin{equation}
\mu(z)=\I(\partial S^{-1})(z)S(z)=\mu_i(z)T^i.
\end{equation}
Equivalently, we can also say
\begin{align}
\Pi_i(z)S(w)&\sim -\frac{\I\hbar}{2\pi}\frac{1}{z-w}T_iS(w),\label{Pi-S-OPE1}\\
\Pi_i(z)S^{-1}(w)&\sim+\frac{\I\hbar}{2\pi}\frac{1}{z-w}S^{-1}(w)T_i.\label{Pi-S-OPE2}
\end{align}
To match the operators with the classical mode expansion in terms of the null coordinate $u$, see \eref{Pi-modes} and \eref{mu-modes}, we can now make the identification
\begin{align}
\Pi_i(z)&=\frac{1}{2\pi}\sum_{n=-\infty}^\infty \Pi_{i|n}\frac{1}{z^{n+1}},\label{Pi-CFT-modes}\\
\mu_i(z)&=\sum_{n=-\infty}^\infty \mu_{i|n}\frac{1}{z^{n+1}}\label{mu-CFT-modes},
\end{align}
where the shift from $n$ to $n+1$ between e.g.\ \eref{Pi-CFT-modes} and \eref{Pi-modes} is again a measure factor that appears because $\Pi_i(u)$ and $\mu_i(u)$ are components of one-forms along the light ray.
\subsection{Much ado about nothing: the no-geometry vacuum\footnote{To avoid confusion: The title of this section is borrowed from a chapter of Carlo Rovelli's \emph{Quantum Gravity} \cite{rovelli}.}}
It is straightforward to show that the classical Poisson brackets (\ref{p-chi-poisson}, \ref{b-b-Poisson-modes}, \ref{S-Pi-Poiss-modes}, \ref{Pi-Pi-Poiss-modes}) arise from the $\hbar\rightarrow 0$ limit of all the OPE listed above. The joint Fock vacuum for the conformal factor, the chronoton modes $\{\chi_n\}_{n\in\Z}$ the oscillator modes $\{b_n,\bar{b}_n\}_{n\in\Z}$ (embadino), and the $SU(1,1)$ modes (non-linear graviton modes) $\{\mu_{i|n},\Pi_{i|n}\}_{n\in\Z}$ is defined by setting all positive frequency modes to zero such that the fields are regular as we send $z\rightarrow 0$. This amounts to the conditions
\begin{align}
\lim_{z\rightarrow 0}\Omega^2(z)|\emptyset\rangle=0,\quad p_0|\emptyset\rangle=0,\label{Om-regular}\\
\forall n>0: \chi_{n}|\emptyset\rangle=0,\, p_{n}|\emptyset\rangle=0,\label{p-chi-vac}\\
b_0|\emptyset\rangle=0\quad\text{and}\quad\forall n>0:b_n|\emptyset\rangle=\bar{b}_n|\emptyset\rangle=0,\label{b-vac}\\
\forall n>0:\Pi_{i|n}|\emptyset\rangle=\mu_{i|n}|\emptyset\rangle=0.\label{SU-vac}
\end{align}
In addition, the Fock space inner product is fixed by two further conditions: the normalisation
\begin{equation}
\langle\emptyset |\emptyset\rangle=1
\end{equation}
and the set of reality conditions
\begin{equation}
p_n^{\dagger}=p_{-n},\quad \chi_{n}^\dagger=\chi_{-n},\quad b^\dagger_n=\bar{b}_{-n},\quad \mu_{i|n}^\dagger=\mu_{i|-n},\quad \Pi_{i|n}^\dagger=\Pi_{i|-n}.
\end{equation}
In constructing the classical kinematical phase space, we introduced one further discrete parameter, namely the sign $\varsigma$ of the expansion \eref{metaspin-def} that splits the classical phase space into two disjoint sets. Disjoint regions on phase space represent orthogonal subspaces at the quantum level. We thus represent the sign of the expansion as an additional quantum number. The kinematical phase space is then the tensor product between an additional $\C^2$-space and the Fock space introduced above. We define the corresponding degenerate vacuum and inner product
\begin{equation}
|\emptyset_\pm\rangle=|\emptyset\rangle\otimes|\pm\rangle,\qquad \varsigma|\emptyset_\pm\rangle=\pm|\emptyset_\pm\rangle,\qquad \langle \pm|\pm\rangle=1,\qquad \langle\mp|\pm\rangle=0.\label{sig-vac-def}
\end{equation}
In addition, we define the raising and lowering operators
\begin{equation}
\varsigma_\pm|\emptyset_\pm\rangle=0,\qquad \varsigma_\pm|\emptyset_\mp\rangle = 2|\emptyset_\pm\rangle,
\end{equation}
such that $(\varsigma,\varsigma_\pm)$ satisfy the usual $SU(2)$ algebra.\smallskip

Let us briefly stop here to discuss the physical interpretation of this vacuum state and its relationship to earlier developments in quantum gravity. Elements of the Fock space represent the kinematical quantum data on a fattened null ray (recall that we obtained the oscillator modes by smearing the fundamental phase space variables across a two-dimensional plaquette in the angular directions on the null surface boundary). The Fock space is constructed over a Fock vacuum, which is a coherent (semi-classical) state in which all classical oscillators vanish (on average). The Fock vacuum represents, therefore, an infinitesimally thin null ray, which has no cross-sectional area. The mathematics is different, but the physical picture is shared with loop quantum gravity and group field theory: quantum states of the gravitational field are constructed by successively exciting geometric quanta (be it loops, areas, volumes, null rays) out of a ground state, in which there is no geometry excited \cite{Rovelli:1995ac,rovelli,thiemann,ALvacuum,status,thiemann,Oriti:2013aa,Carrozza:2020akv}. The next step ahead is to develop the more technical aspects of the null cone CFT representation of the constraints: In \hyperref[sec3.5]{Section 3.5}, we introduce the quantisation of the constraints and in \hyperref[sec4]{Section 4} we compute their algebra.
 
\subsection{CFT representation of the Raychaudhuri equation}\label{sec3.5}
In this section, we obtain a quantisation of the Hamilton constraint \eref{Ham-def-1}, whose (weak) imposition on the constraint hypersurface is equivalent to solving the Raychaudhuri equation. The strategy is to employ the following mapping between the modes on the null cone and the degrees of freedom of the CFT:\footnote{In what follows, when using the $u$-representation of the lightcone fields, we decorate them with an accent, corresponding plain letters represent the same degrees of freedom but mapped into the CFT, see also equation \eref{CFT-strtgy} above. The definition of the $(b, \bar{b})$-modes of the CFT requires a branch cut, which we put along the negative real axis.}
\begin{align}
&\int_{-\pi}^\pi\di u\Big[\cdots\Big]=-\I\oint_{K_\varepsilon(0)}\frac{\di z}{z}\Big[\cdots\Big],\label{CFT-mapping1}\\
&\frac{\di}{\di u}\Big[\cdots\Big]= +\I z\partial\Big[\cdots\Big],\label{CFT-mapping2}\\
&\left.\begin{matrix}
\check{\Omega}^2(u,I),\;\check{p}_\chi(u,I),\;\check{\chi}(u,I),\\
\phantom{xxxxxxxxi}\check{b}(u,I),\; \check{\bar{b}}(u,I),\\
\check{\Pi}_i(u,I),\;\check{\mu}_i(u,I),\;\check{S}(u,I)
\end{matrix}\right\}=
\left\{\begin{matrix}
\Omega^2(z,I),\;zp_\chi(z,I),\;\chi(z,I),\\
\sqrt{z}\,b(z,I),\;\sqrt{z}\,\bar{b}(z,I),\phantom{xxxxi}\\
z\Pi_i(z,I),\;z\mu_i(z,I),\;S(z,I)
\end{matrix}\right|_{z=\E^{\I u}}.\label{CFT-mapping3}
\end{align}

In the same way, we can now also map the lapse function that appears in the definition of the Hamiltonian constraint \eref{Ham-def-1} from the 
$u$-representation into the complex plane,
\begin{equation}
\check{N}(u,I):=N(u,\vec{\theta}_I)=\frac{1}{z}N(z,I)\big|_{z=\E^{\I u}}.\label{lapse-mapping}
\end{equation}
The lapse function $N(z,I)$ admits the mode expansion and reality conditions
\begin{equation}
N(z,I)=\sum_{n=-\infty}^\infty N_{I|n}z^{n+1},\quad \bar{N}_{I|n}=N_{I|-n}.
\end{equation}

Given the identifications \eref{CFT-mapping3}, we can now introduce the quantisation of the Raychaudhuri constraint,\footnote{Again, we restrict ourselves to a single plaquette, thus dropping the label $I$.}
\begin{align}
H[N]&=\oint\di z N(z)\left((p_\chi\partial\chi)(z)-\partial p_\chi(z)-z^{-1}p_\chi(z)\right)+\nonumber\\
&\quad+\frac{\I}{2}\oint \di z N\left((\bar{b}\partial b)(z)-(\partial\bar{b}b)(z)\right)-\I\oint N(z)\left((\Pi_i\mu^i)(z)+\mathcal{O}(\hbar)\right).\label{H-def0}
\end{align}
The integrals are a taken along a path that winds once around the origin (e.g.\ a circle). Notice that we allowed the addition of $\mathcal{O}(\hbar)$ terms to cancel otherwise possible anomalous terms. We determine the $\mathcal{O}(\hbar)$ anomalous terms such that  all fundamental fields of the CFT, i.e.\ $(\Omega^2(z),\chi(z),b(z),$ $\bar{b}(z),\Pi_i(z),\mu_i(z))$, become CFT primaries with the appropriate tensor weights inferred from the identification \eref{CFT-mapping3}. 
We thus write
\begin{equation}
H[N]=\frac{1}{2\pi\I}\oint \di z\,N(z) T(z)\equiv\frac{1}{2\pi\I}\oint \di z\,N(z) \left(T^\chi(z)+T^b(z)+T^{\text{\tiny$SU(1,1)$}}(z)\right).\label{H-def1}
\end{equation}

The contribution from the chronoton and embadino is unproblematic and simply given by
\begin{align}
T^\chi(z)&=2\pi\I\left[(p_\chi\partial\chi)(z)-(\partial p_\chi)(z)-z^{-1}p_\chi(z)\right],\label{T-chi-def}\\
T^b(z)&=\pi\left[(\partial\bar{b}b)(z)-(\bar{b}\partial b)(z)\right].\label{T-b-def}
\end{align}
For example, the OPE between the CFT auxiliary energy-momentum tensor and the conformal factor is obtained from Wick's theorem and the OPE \eref{Om-chi-OPE} together with the definition \eref{pchi-def}, which gives
\begin{align}
\Omega^2(z)T^\chi(w)&\sim\oint_{K_o(w)}\di x\frac{1}{x-w}\wick{\c1{\Omega^2(z)}p_\chi(x)\c1{(\partial\chi)(w)}}=\\
&\sim-4\hbar G_{K_o(w)}\di x\frac{1}{x-w}p_\chi(x)\partial_w\log(z-w)=\\
&\sim8\pi\I\hbar G\frac{1}{z-w}p_\chi(w)=\frac{\hbar}{w-z}(\partial\Omega^2)(w),
\end{align}
where ${K_o(w)}$ stands for a small $\varepsilon$-circle around $w\in\C$, whose radius is sent to zero upon computing the integral. Thus,
\begin{equation}
T^\chi(z)\Omega^2(w)\sim\frac{\hbar}{z-w}(\partial\Omega^2)(w),
\end{equation}
which shows us that the conformal factor behaves as a holomorphic scalar. In the same way, we obtain
\begin{align}
T^\chi(z) p_\chi(w)&\sim \frac{\hbar}{z-w}(\partial p_\chi)(w)+\frac{\hbar}{(z-w)^2}p_\chi(w),\label{T-p-chi}\\
T^\chi(z)\chi(w)&\sim \frac{\hbar}{z-w}(\partial\chi)(w)+\frac{\hbar}{(z-w)^2}-\frac{\hbar}{z-w}\frac{1}{w}.\label{T-chi}
\end{align}
The two $\chi$-independent terms in the last line take care of the fact that the chronoton is the clock's logarithmic derivative. The correspondence to the CFT version of the clock variable \eref{clock-fix-1} is given by
\begin{equation}
\I\,(\partial U)(z)=\frac{1}{z}\E^{\chi(z)},\qquad U(z)=\mathcal{U}(-\I\ln z).
\end{equation}

For the embadino, which is the fermionic (bosonic) square root of the expansion, we are left with a standard textbook calculation to show
\begin{align}
T^b(z)b(w)&=\frac{\hbar}{z-w}(\partial b)(w)+\frac{1}{2}\frac{\hbar}{(z-w)^2}b(w),\\
T^b(z)\bar{b}(w)&=\frac{\hbar}{z-w}(\partial \bar{b})(w)+\frac{1}{2}\frac{\hbar}{(z-w)^2}\bar{b}(w).&
\end{align}

The only tricky question is to find out what is the correct CFT energy momentum tensor for the non-linear graviton modes. The obvious ansatz is to start with
\begin{equation}
T^{\text{\tiny$SU(1,1)$}}_{o}(z)=2\pi (\Pi_i\mu^i)(z).\label{To-def}
\end{equation}
First of all, we note that this gives the desired property for the $SU(1,1)$ current $\mu_i(z)=\I\Tr({S^{-1}(z)T_i\partial S(z)})$. For indeed,
\begin{align}
&\mu_i(z)T^{\text{\tiny$SU(1,1)$}}_{o}(w)\sim-\I\oint_{K_o(w)} \di x\frac{1}{x-w}\wick{\c1{\mu_i(z)}\c1{\Pi_j(x)}\mu^j(w)}=\nonumber\\
&\qquad\sim\frac{\hbar}{2\pi\I}\oint_{K_o(w)} \di x\frac{1}{x-w}\left[\frac{1}{(z-x)^2}\mu_i(w)+\I\uo{f}{ij}{k}\frac{1}{z-x}\mu_k(x)\mu^j(w)\right]=\nonumber\\
&\qquad\sim\frac{\hbar}{(z-w)^2}\mu_i(w).
\end{align}
This implies that $\mu_i(z)$ transforms as a CFT primary 
\begin{equation}
T^{\text{\tiny$SU(1,1)$}}_{o}(z)\mu_i(w)\sim\frac{\hbar}{z-w}(\partial\mu_i)(w)+\frac{\hbar}{(z-w)^2}\mu_i(w).
\end{equation}
Consider now the momentum variable, which is $\Pi_i(z)$. Starting from the OPEs \eref{pi-mu-OPE} and \eref{pi-pi-OPE} and taking into account the generalised Wick theorem, we obtain, first of all,
\begin{align}
&\Pi_i(z)T^{\text{\tiny$SU(1,1)$}}_{o}(w)\sim-\I\int_{K_o(w)}\di x\frac{1}{x-w}\Big[\wick{\c1{\Pi_i(z)}\c1{\Pi_j(x)}}\mu^j(w)+\wick{\c1{\Pi_i(z)}\Pi_j(x)\c1{\mu^j(w)}}\Big]=\nonumber\\
&\sim\frac{\hbar}{2\pi\I}\oint_{K_o(w)}\di x\frac{1}{x-w}\frac{1}{(z-w)^2}\Pi_i(x)+\nonumber\\
&\quad+\frac{\hbar}{2\pi}\oint_{K_o(w)}\di x\frac{1}{x-w}\left[\uo{f}{ij}{k}\frac{1}{z-x}\Pi_k(x)\mu^j(w)-\uo{f}{ij}{k}\frac{1}{z-w}\Pi_k(x)\mu^j(w)\right]=\nonumber\\
&\sim\frac{\hbar}{(z-w)^2}\Pi_i(w)+\frac{\I\hbar}{(2\pi)^2}\oint_{K_o(w)}\di x\frac{1}{x-w}\Big[\uo{f}{ij}{k}\tensor{f}{_k^j_l}\frac{1}{z-x}\frac{1}{x-w}\mu^l(w)+\nonumber\\
&\quad-\uo{f}{ij}{k}\tensor{f}{_k^j_l}\frac{1}{z-w}\frac{1}{x-w}\mu^l(w)\Big].
\end{align}
We note that the integrals satisfy
\begin{align}
\text{$n\neq 1$:}\quad\frac{1}{2\pi\I}\oint_{K_o(w)}\di x \frac{1}{(x-w)^n}\frac{1}{(z-x)^m}&=\frac{1}{(n-1)!}\frac{m(m+1)\dots(m+n-2)}{(z-w)^{m+n-1}},\\
\frac{1}{2\pi\I}\oint_{K_o(w)}\di x \frac{1}{x-w}\frac{1}{(z-x)^m}&=\frac{1}{(z-w)^m}.
\end{align}
In addition, there is the contraction of the structure functions that gives
\begin{equation}
\uo{f}{ij}{k}\tensor{f}{_k^j_l}=-2g_{il}.
\end{equation}
Bringing everything together, we conclude
\begin{align}
\nonumber\Pi_i(z)T^{\text{\tiny$SU(1,1)$}}_{o}(w)&\sim\frac{\hbar}{w-z}(\partial \Pi_i)(z)+\frac{\hbar}{(w-z)^2}\Pi_i(z)+\\
&\quad+\frac{1}{\pi}\frac{\hbar^2}{w-z}(\partial\mu_i)(z)+\frac{1}{\pi}\frac{\hbar^2}{(w-z)^2}\mu_i(z).\label{To-OPE}
\end{align}
The two terms in the second line are problematic, because they tell us that our candidate for the CFT energy-momentum tensor $T^{SU(1,1)}_{o}(w)$ fails to make $\Pi_i(z)$ into a CFT primary field. This problem can, however, easily be cured. The solution is to add an $\mathcal{O}(\hbar)$ correction that thus disappears in the semi-classical limit. The correction is identified by first noting that
\begin{equation}
\mu_i(z)(\mu_j\mu^j)(w)\sim 0.
\end{equation}
We then also have
\begin{align}
\Pi_i(z)(\mu_j\mu^j)(w)\sim\frac{\hbar}{\pi}\frac{1}{(z-w)^2}\mu_i(w)\sim\frac{\hbar}{\pi}\frac{1}{w-z}(\partial\mu_i)(z)+\frac{\hbar}{\pi}\frac{1}{(w-z)^2}\mu_i(z).
\end{align}
We can then subtract the problematic terms in the second line of \eref{To-OPE} by improving our ansatz for the energy-momentum tensor \eref{To-def} by a $\hbar$-correction, which is proportional to $\mu_i\mu^i$. The corrected energy momentum tensor is then given by
\begin{equation}
T^{\text{\tiny$SU(1,1)$}}(z)=2\pi (\Pi_i\mu^i)(z)-\hbar (\mu_i\mu^i)(z).\label{T-SU-def}
\end{equation}
In the \hyperref[appdx]{Appendix}, we show that the $\hbar$-correction arises from a mere ordering ambiguity of the classical expression $T^{\text{\tiny$SU(1,1)$}}(z)_{\mtext{class.}}=2\pi\I\Tr(\Pi(z)(\partial SS^{-1})(z))$.
The improved energy-momentum tensor \eref{T-SU-def} satisfies the desired OPEs
\begin{align}
T^{\text{\tiny$SU(1,1)$}}(z)\mu_i(w)&\sim\frac{\hbar}{z-w}(\partial\mu_i)(w)+\frac{\hbar}{(z-w)^2}(\mu_i)(w),\\
T^{\text{\tiny$SU(1,1)$}}(z)\Pi_i(w)&\sim\frac{\hbar}{z-w}(\partial\Pi_i)(w)+\frac{\hbar}{(z-w)^2}(\Pi_i)(w).
\end{align}
By smearing the constraint \eref{H-def0} against the test functions $N(z)=z^{n+1}$, we obtain the Virasoro charges
\begin{equation}
L_n=\frac{1}{2\pi\I}\oint \di z\,\left(T^{\chi}(z)+T^b(z)+T^{SU(1,1)}(z)\right)z^{n+1}.\label{Ln-def}
\end{equation}

\subsection{CFT representation of the constraints other than the Raychaudhuri equation}
In the previous subsection, we found a quantisation of the Hamiltonian constraint (Raychaudhuri equation). This section deals with the remaining constraints.\smallskip

First of all, we introduce the quantisation of the Gauß constraint, which is the generator of $U(1)$ frame rotations
\begin{equation}
G[\Lambda]=-\I\oint\di z\,\Lambda(z)\left[\varsigma(\bar{b}b)(z)+2 Q(z)\right]\equiv\frac{1}{2\pi\I}\oint\di z\,\Lambda(z) j(z),\label{Gauss-def-CFT}
\end{equation}
where $Q=-\frac{1}{\sqrt{2}}\Pi_jt^j=-\frac{1}{2}\Tr(\Pi J)$. The corresponding abelian current $j(z)$  satisfies
\begin{align}
j(z)b(w)&\sim -\frac{\varsigma\hbar}{z-w}b(w),\\
j(z)\bar{b}(w)&\sim+\frac{\varsigma\hbar}{z-w}\bar{b}(w),\\
j(z)\mu(w)&\sim-\frac{\hbar}{(z-w)^2}J+\frac{\I\hbar}{z-w}[J,\mu(w)],\\
j(z)\Pi(w)&\sim+\frac{\I\hbar}{z-w}[J,\Pi(w)],
\end{align}
where $\mu(w)=\mu_i(w)T^i$ and $\Pi(w)=\Pi_i(w)T^i$ are the $\mathfrak{su}(1,1)$-valued currents.\smallskip

Besides the Gauß and Hamilton constraint, there are the matching constraints (\ref{Psi-def}, \ref{Y-def}, \ref{Xi-def}). At the classical level, they are second-class. We can represent them at the quantum level as follows. Once again, we only deal with the degrees of freedom on a single plaquette.
\begin{enumerate}
\item\emph{Phase-matching constraint:} The mapping (\ref{CFT-mapping1}, \ref{CFT-mapping2}, \ref{CFT-mapping3}) allow us to lift the $U(1)$ phase matching constraint \eref{Psi-def} into the CFT. This results into the quantisation
\begin{align}
\Psi[\lambda]&=\oint\di z\,\lambda(z)\left[\frac{\I}{2}\left((\bar{b}\partial b)(z)-(\partial\bar{b}b)(z)\right)-\frac{\I}{\gamma}p_\chi(z)\varphi(z)\right]=\nonumber\\
&=\frac{1}{2\pi\I}\oint\di z\,\lambda(z)\left[T^b(z)+\frac{2\pi}{\gamma}(p_\chi\varphi)(z)\right],\label{phase-match-CFT}
\end{align}
where $\varphi(z)=-\frac{1}{\sqrt{2}}\mu_i(z)t^i$ and $\lambda(z)$ is a test function that admits the mode expansion and reality conditions
\begin{equation}
\lambda(z)=\sum_{n=-\infty}^\infty \lambda_n z^{n+1},\qquad \bar{\lambda}_n=\lambda_{-n}.
\end{equation}\smallskip
\item\emph{Expansion-matching constraint:} Next, we have the expansion matching constraint \eref{Y-def}, which is represented at the level of the CFT by 
\begin{equation}
\Upsilon[\lambda]=-\I\oint\di z\,\lambda'(z)\left[p_\chi(z)+2\gamma Q(z)\right],\label{expans-match-CFT}
\end{equation}
where $Q(z)=-\frac{1}{\sqrt{2}}\Pi_i(z)t^i$ is the diagonal part of the $\mathfrak{su}(1,1)$ current \eref{Pi-modes}. The smearing function $\lambda'(z)$ admits the expansion
\begin{equation}
\lambda'(z)=\sum_{n=-\infty}^\infty \lambda'_n z^n,\qquad \bar{\lambda}'_n=\lambda'_{-n}.
\end{equation}
We point out that the expansion matching constraint \eref{expans-match-CFT} is analogous to the linear simplicity constraints \cite{flppdspinfoam,LQGvertexfinite,liftng,Dupuis:2011wy} of the EPRL (Engle--Pereira--Rovelli--Livine) spinfoam mode. The constraint links the boost generator $p_\chi$ to $Q$, which is the generator of a $U(1)$ symmetry. The Barbero--Immirzi parameter determines the relative strength between the two generators. In short, the constraint is analogous to $K_i-\gamma L_i=0$ that determines the EPRL spinfoam amplitudes.\smallskip

\item\emph{Shear-matching constraint:} Finally, there is the shear matching constraint \eref{Xi-def}. It is more difficult to quantise, because the OPEs for the conformal factor and the chronoton, see \eref{Om-chi-OPE}, are logarithmic. To deal with this situation, we  introduce a regulator $\lambda>0$ and choose an integration path that avoids the branch cut of the logarithm,
\begin{equation}
\Xi^\pm[\nu_\pm]=-\I\int_{H_o}\di z\left[\Pi_j(z)+\frac{1}{8\pi\gamma G}(\gamma\pm\I)(\mu_j\Omega^2)(z)\right]w^j_\pm \nu_\pm(z)\E^{\lambda(z-z^{-1})},\label{shear-match-CFT}
\end{equation}
where $\nu_\pm(z)=\sum_{n=-\infty}^\infty\nu_{\pm n}z^n$ is a smearing function and  $H_\varepsilon$ is a Hankel contour which starts at $z_-=-\infty-\I\varepsilon$, stays parallel to the negative real axis, circles around the origin $z=0$, before returning back to $z_+=-\infty+\I\varepsilon$ for $\varepsilon> 0$. The symbol $\int_{H_o}\di z\dots$ stands for the result of the $\varepsilon\searrow 0$ limit of the integral. In addition, $w_\pm^j$ are the complexified three-vectors
\begin{equation}
w_+^j=m^j,\qquad w^j_-=\bar{m}^j,
\end{equation}
which lie in the adjoint representation of $\mathfrak{su}(1,1)$, see also \eref{t-m-mbar} above.
\end{enumerate}

\section{Non-Perturbative Quantisation of the Constraint Algebra}\label{sec4}
In this section, we compute the constraint algebra. In the $\hbar\rightarrow 0$ limit, we recover the earlier results reported in \cite{Wieland:2021vef}. Compared to the classical constraint algebra, the  Gauß and Hamiltonian constraints contain $\hbar$ corrections. However, their positive (or negative) frequency part remain first-class. All other constraints are second-class.
\subsection{Commutator of Hamilton Constraints (Hypercut Deformations)}
To compute the commutator between the smeared Hamiltonian constraints, we consider first the OPE for the individual contributions to the energy momentum tensor of the auxiliary CFT. Going back to the OPE between the energy momentum tensor and the chronoton, we obtain
\begin{align}\nonumber
&T^\chi(z)T^\chi(w)\sim\oint_{K_o(w)}\di x\frac{1}{x-w}\left[\wick{\c1{T^\chi(z)}\c1{p_\chi(x)}}(\partial{\chi})(w)+
\wick{\c1{T^\chi(z)}p_\chi(x)\c1{(\partial{\chi})(w)}}\right]+\\
&\qquad -2\pi\I\wick{\c1{T^\chi(z)}\c1{(\partial p_\chi)(w)}}-2\pi\I\frac{1}{w}\wick{\c1{T^\chi(z)}\c1{p_\chi(w)}}\nonumber=\\
&\sim \hbar\oint_{K_o(w)}\di x\frac{1}{x-w}\left[\frac{1}{z-x}(\partial p_\chi)(x)(\partial\chi)(w)+\frac{1}{(z-x)^2}p_\chi(x)(\partial\chi)(w)+\right.\nonumber\\
&\qquad+\frac{1}{z-w}p_\chi(x)(\partial^2\chi)(w)+\frac{1}{(z-w)^2}p_\chi(x)(\partial\chi)(w)+\frac{2}{(z-w)^3}p_\chi(x)+\nonumber\\
&\qquad\left.-\frac{1}{(z-w)^2}\frac{1}{w}p_\chi(x)+\frac{1}{z-w}\frac{1}{w^2}p_\chi(x)\right]-2\pi\I\hbar\left[\frac{2}{(z-w)^2}(\partial p_\chi)(w)+\right.\nonumber\\
&\qquad\left.\frac{1}{z-w}(\partial^2p_\chi)(w)+\frac{2}{(z-w)^3}p_\chi(w)\right]+\nonumber\\
&\qquad-2\pi\I\hbar\left[\frac{1}{z-w}\frac{1}{w}(\partial p_\chi)(w)+\frac{1}{(z-w)^2}\frac{1}{w}p_\chi(w)\right].
\end{align}
Taking into account the definition of the energy momentum tensor \eref{T-chi-def} in terms of the chronoton and its conjugate momentum as well as their OPEs \eref{p-chi-OPE}, this lengthy expression collapses into
\begin{equation}
T^\chi(z)T^\chi(w)\sim\frac{\hbar}{z-w}(\partial T^\chi)(w)+\frac{2\hbar}{(z-w)^2}T^\chi(w)+\frac{\hbar^2}{(z-w)^4}.\label{TT-chi-OPE}
\end{equation}

In the same way, it is straight forward to derive the OPE for the energy momentum tensor of the embadino (the square root of the expansion). We obtain
\begin{equation}
T^b(z)T^b(w)\sim\frac{\hbar}{z-w}(\partial T^b)(w)+\frac{2\hbar}{(z-w)^2}T^b(w)\mp\frac{\hbar^2}{2}\frac{1}{(z-w)^4}.\label{TT-b-OPE}
\end{equation}
The sign of the central charge depends on whether we assume bosonic (negative sign) or fermionic commutation relations for the embadino.\smallskip

We are left to figure out the OPE for the $SU(1,1)$ modes, which contain the non-perturbative spin two graviton modes. To simplify the calculation, we introduce the shifted momentum variable
\begin{equation}
P_i(z)=\Pi_i(z)-\frac{\hbar}{2\pi}\mu_i(z),
\end{equation}
such that the energy momentum tensor is given by
\begin{equation}
T^{\text{\tiny$SU(1,1)$}}(z)=2\pi (\mu_iP^i)(z).
\end{equation}
The shifted momentum satisfies the OPE
\begin{align}
P_i(z)\mu_j(w)&\sim\frac{\hbar}{2\pi}g_{ij}\frac{1}{(z-w)^2}+\frac{\I\hbar}{2\pi}\uo{f}{ij}{k}\frac{1}{z-w}\mu_k(w),\\
P_i(z)P_j(w)&\sim-\frac{\hbar^2}{2\pi^2}g_{ij}\frac{1}{(z-w)^2}+\frac{\I\hbar}{2\pi}\uo{f}{ij}{k}\frac{1}{z-w}P_k(w)+\frac{\I\hbar^2}{2\pi^2}\uo{f}{ij}{k}\frac{1}{z-w}\mu_k(w).
\end{align}
It is now straight forward to calculate the central charge by considering the OPE
\begin{align}
&T^{\text{\tiny$SU(1,1)$}}(z)T^{\text{\tiny$SU(1,1)$}}(w)\sim-\I\oint_{K_o(w)}\di x\frac{1}{x-w}\left[\wick{\c1{T^{\text{\tiny$SU(1,1)$}}(z)}\c1{\mu_i(x)}P^i(w)}+\right.\nonumber\\
&\qquad\left.+\wick{\c1{T^{\text{\tiny$SU(1,1)$}}(z)}\mu_i(x)\c1{P^i(w)}}\right]=-\I\hbar\nonumber\oint_{K_o(w)}\di x\frac{1}{x-w}\left[\frac{1}{z-x}(\partial\mu_i)(x)P^i(w)+\right.\\
&\left.\qquad+\frac{1}{(z-x)^2}\mu_i(x)P^i(w)+\frac{1}{z-w}\mu_i(x)(\partial P^i)(w)+\frac{1}{(z-w)^2}\mu_i(x)P^i(w)\right]=\nonumber\\
&\sim-\I\hbar\oint_{K_o(w)}\di x\frac{1}{x-w}\left[\frac{1}{z-w}\partial(\mu_iP^i)(w)+\right.\nonumber\\
&\qquad+\frac{1}{(z-x)^2}(\mu_iP^i)(w)+\frac{1}{(z-w)^2}(\mu_iP^i)(w)-\frac{6\hbar}{2\pi}\frac{1}{z-x}\frac{1}{(x-w)^3}+\nonumber\\
&\qquad\left.+\frac{3\hbar}{2\pi}\frac{1}{(z-x)^2}\frac{1}{(x-w)^2}+\frac{6\hbar}{2\pi}\frac{1}{z-w}\frac{1}{(x-w)^3}+\frac{3\hbar}{2\pi}\frac{1}{(z-w)^2}\frac{1}{(x-w)^2}\right].
\end{align}
This is the same as to say
\begin{equation}
T^{\text{\tiny$SU(1,1)$}}(z)T^{\text{\tiny$SU(1,1)$}}(w)\sim\frac{\hbar}{z-w}(\partial T^{\text{\tiny$SU(1,1)$}})(w)+\frac{2\hbar}{(z-w)^2}T^{\text{\tiny$SU(1,1)$}}(w)+\frac{3\hbar^2}{(z-w)^4}.\label{TT-SU-OPE}
\end{equation}
The total energy momentum tensor of the auxiliary CFT thus satisfies the OPE
\begin{equation}
T(z)T(w)\sim\frac{\hbar}{z-w}(\partial T)(w)+\frac{\hbar}{(z-w)^2}T(w)+\frac{8\mp 1}{2}\frac{\hbar^2}{(z-w)^4}.
\end{equation}
This implies the Virasoro algebra for the Virasoro charges \eref{Ln-def}, 
\begin{equation}
\left[L_n,L_m\right]=\hbar(n-m)L_{n+m}+\frac{8\mp 1}{12}\hbar^2n(n^2-1)\delta_{n+m}.
\end{equation}

We notice the appearence of a central charge $c^{\mtext{plaquette}}=8\mp 1$ in the algebra. This implies that there are no non-trivial states $|\Psi\rangle$ in the Fock space of the auxiliary CFT that would be annihilated by the Virasoro charges, i.e.\ $\nexists \Psi\neq 0:\forall n:L_n|\Psi\rangle=0$. Is this a problem? We believe it is not. Recall where  the Virasoro charges came from. They arose from the quantisation of the Hamilton constraint smeared against the holomorphic test functions $N_n(z)=z^{n+1}$. 
The identification between the auxiliary CFT and the field theory on the null surface, see \eref{lapse-mapping}, maps $N_n(z)$ into the lapse function $\check{N}_n(u)=\E^{+\I nu}$, where $u\in[-\pi,\pi]$ is a null coordinate on a null slab $\mathcal{N}$, with the upper (lower) boundary at $u=\pm\pi$. At the classical level, the Hamiltonian constraint \eref{Hmltn-def} is the Hamiltonian generator of vertical (angle preserving) diffeomorphisms on the null slab. Seeking for states that set all Virasoro charges to zero, including those that violate the boundary condition $N(\pm \pi)=0$,  amounts to gluing the upper boundary to the lower. But this violates causality. The upper and lower boundary are causally disconnected. In short, there is no good physical reason to ask for all the Virasoro charges to vanish. We resolve this problem by only imposing that the positive frequency half of the charges should vanish. All physical states would then satisfy
\begin{equation}
L_n|\text{phys}\rangle=0,\quad\forall n> 0.
\end{equation}
In turn, gravitational observables are then identified with all operators $\mathcal{O}=\mathcal{O}^\dagger$ that satisfy
\begin{equation}
[L_n,\mathcal{O}]=0,\quad\forall n> 0.\label{oprt-cndtn}
\end{equation}

We can then consider a state operator correspondence in which we 
identify physical states with such operators. 
This suggests to define the physical inner product between any two such states $|\mathcal{O}'\rangle$ and $|\mathcal{O}\rangle$ as
\begin{equation}
\langle \mathcal{O}|\mathcal{O}'\rangle_{\mtext{phys}}:=\langle\emptyset|\mathcal{O}^\dagger\mathcal{O}' |\emptyset\rangle,
\end{equation}
such that the matrix elements of the Virasoro charges---except the $L_0$ mode that in any case generates diffeomorphisms that violate the boundary conditions---would vanish 
\begin{equation}
\forall n\neq 0:\langle \mathcal{O}|L_n\mathcal{O}'\rangle_{\mtext{phys}}=\langle L_{-n} \mathcal{O}|\mathcal{O}'\rangle_{\mtext{phys}}=0.
\end{equation}
\subsection{Commutator of  Hamilton and Gauß Constraints}
The algebra between the Gauß and Hamilton constraints follows in a few lines from the elementary OPEs
\begin{align}
T^b(z)\,(\bar{b}b)(w)&\sim\frac{\hbar}{z-w}\big(\partial(\bar{b}b)(w)\big)+\frac{\hbar}{(z-w)^2}(\bar{b}b)(w),\label{Tb-bb-OPE}\\
T^{\text{\tiny$SU(1,1)$}}(z)\,Q(w)&\sim\frac{\hbar}{z-w}(\partial Q)(w)+\frac{\hbar}{(z-w)^2}Q(w)
\end{align}
From here, we immediately find
\begin{equation}
[L_n,G_m]=-\hbar\, G_{n+m},
\end{equation}
where we defined the smeared Gauß constraints
\begin{equation}
G_n=-\I\oint\di z\, z^n\left[\varsigma(\bar{b}b)(z)+2 Q(z)\right].\label{Gauss-smeared}
\end{equation}

\subsection{Commutator of  Hamilton and Phase-Matching Constraints}
The algebra between the Hamilton (\ref{H-def1}, \ref{Ln-def}) and phase matching constraints  \eref{phase-match-CFT} follows from the OPEs for $T^b(z)$, see \eref{TT-b-OPE}, and the fact that $(p_\chi\varphi)(z)=p_\chi(z)\varphi(z)$ such that
\begin{equation}
[L_n,\Psi_m]=\hbar (n-m)\Psi_{n+m}\mp\frac{\hbar^2}{12}n(n^2-1)\delta_{m+n},
\end{equation}
depending on whether the embadino satisfies bosonic (negative sign) or fermionic (positive sign) commutation relations. In here, $\Psi_n$ denotes the smeared phase-matching constraint
\begin{equation}
\Psi_n=\frac{1}{2\pi\I}\oint \di z\,\left[T^{b}(z)+\frac{2\pi}{\gamma}p_\chi(z)\varphi(z)\right]z^{n+1}.\label{phase-match-smeared}
\end{equation}
\subsection{Commutator of Hamilton and Expansion-Matching Constraints}
The expansion matching constraint \eref{expans-match-CFT} is linear in the CFT primaries. It is therefore immediate to see
\begin{equation}
[L_n,\Upsilon_m]=-\hbar m \Upsilon_{n+m},
\end{equation}
where $\Upsilon_n$ are the smeared expansion-matching constraints
\begin{equation}
\Upsilon_n=-\I\oint \di z\left(p_\chi(z)+2\gamma Q(z)\right) z^n.\label{exp-match-smeared}
\end{equation}

\subsection{Commutator of Hamilton and Shear-Matching Constraints}
To compute the commutator between the Hamilton constraint (\ref{H-def1}, \ref{Ln-def}) and the shear matching constraint, let us first note that $\Pi_i(z)$, $\Omega^2(z)$ and $\mu_i(z)$ are CFT primaries. Furthermore, $\Omega^2(z)$ and $\mu_i(z)$ and commute. In doing the calculation, the only small subtlety is the presence of the regulator $\lambda>0$ through $\E^{\lambda(z-z^{-1})}$. The regulator enters the constraint algebra through
\begin{align}
[L_n,\Xi_m]&=-\hbar m\Xi_{m+n}-\hbar\lambda\left(\Xi_{m+n+1}+\Xi_{m+n-1}\right),\\
[L_n,\bar{\Xi}_m]&=-\hbar m\bar{\Xi}_{m+n}-\hbar\lambda\left(\bar{\Xi}_{m+n+1}+\bar{\Xi}_{m+n-1}\right),
\end{align}
where we introduced the smeared constraints
\begin{equation}
\Xi^\pm_n=-\I\oint\di z\left[\Pi_j(z)+\frac{1}{8\pi\gamma G}(\gamma\pm\I)(\mu_j\Omega^2)(z)\right]w^j_\pm z^n\E^{\lambda\left(z-\frac{1}{z}\right)},\label{xi-smeared}
\end{equation}
together with the abbreviations $\Xi_n\equiv \Xi^+_n$ and $\bar{\Xi}_n\equiv{\Xi}^-_n=\Xi^\dagger_{-n}$. We also point out that the regulator can be easily removed when $\Omega^2(z)$ has no logarithmic mode, i.e.\ $p_{n=0}=0$.

\subsection{Commutator of Gauß Constraints}
Next on the list are the commutators between the smeared Gauß constraints (\ref{Gauss-def}, \ref{Gauss-smeared}). We compute them by first noting the elementary OPEs
\begin{align}
Q(z)Q(w)&\sim 0,\\
(\bar{b}b)(z)\,(\bar{b}b)(w)&\sim\pm\frac{\hbar}{2\pi}\frac{1}{(z-w)^2},
\end{align}
from which we obtain the commutators between the smeared Gauß constraints
\begin{equation}
[G_m,G_n]=\mp\hbar^2 n\delta_{m+n}.
\end{equation}
The negative (positive) sign in this equation appears when we are considering bosonic (fermionic) commutation relations for the embadino.
\subsection{Commutator of Gauß and Phase-Matching Constraints}
To compute the commutator between the smeared Gauß and phase-matching constraints (\ref{Gauss-smeared}, \ref{phase-match-smeared}), let us first mention the OPE
\begin{equation}
Q(z)\varphi(w)\sim-\frac{\hbar}{4\pi}\frac{1}{(z-w)^2},	
\end{equation}
which follows from \eref{pi-mu-OPE} by twice contracting with $\frac{1}{\sqrt{2}}t^j$. Going back to the OPE for the energy-momentum tensor of the embadino with the $U(1)$ current $(\bar{b}b)(z)$, see \eref{Tb-bb-OPE}, we can then also conclude
\begin{align}
[G_n,\Psi_m]&=\frac{\hbar}{2\pi}\oint_{K_o(w)}\di z\oint_{H_o}\di w\, z^{m+1}w^n\left[\frac{1}{z-w}\partial\left(\varsigma(\bar{b}b)(w)\right)+\right.\nonumber\\
&\qquad\left.+\frac{1}{(z-w)^2}\left(\varsigma(\bar{b}b)(w)-\frac{1}{\gamma}p_\chi(z)\right)\right]=\nonumber\\
&=-\I\hbar n\oint_{H_o} \di w w^{m+n}\left(\varsigma(\bar{b}b)(w)-\frac{1}{\gamma}p_\chi(w)\right)\nonumber=\\
&=\hbar n G_{n+m}-\frac{\hbar}{\gamma} n\Upsilon_{n+m}.
\end{align}
\subsection{Commutator of Gauß and Expansion-Matching Constraints}
The commutator between the smeared Gauß and expansion matching constraint vanishes,
\begin{equation}
[G_m,\Upsilon_n]=0.
\end{equation}
This commutator follows in one line from the elementary OPE, in particular from the fact that the operator product $Q(z)Q(w)\sim 0$ is regular as $z\rightarrow w$.
\subsection{Commutator of Gauß and Shear-Matching Constraints}
From among the commutators involving the Gauß constraint, we are left to consider the shear-matching constraints \eref{xi-smeared}. Given the elementary OPEs of the CFT primaries, we obtain
\begin{align}\nonumber
&[G_n,\Xi^\pm_n]=\frac{1}{\sqrt{2}}\int_{H_o}\hspace{-0.5em}\di w\oint_{K_o(w)}\hspace{-1.5em}\di z\, z^nw^m\E^{\lambda(z-z^{-1})}\Pi_i(z)\left[\Pi_j(w)+\frac{\gamma\pm\I}{8\pi\gamma G}(\mu_j\Omega^2)(w)\right]t^iw^j_\pm=\\
&\quad=\frac{1}{\sqrt{2}}\frac{\I\hbar}{2\pi}\int_{H_o}\hspace{-0.5em}\di w\oint_{K_o(w)}\hspace{-1.5em}\di z\,z^nw^m\frac{1}{z-w}\E^{\lambda\left(w-\frac{1}{w}\right)}\uo{f}{ij}{k}\left[\Pi_k(w)+\frac{\gamma\pm\I}{8\pi\gamma G}(\mu_k\Omega^2)(w)\right]t^iw^j_\pm=\nonumber\\
&\quad\pm\I\hbar\int_{H_o}\di w\,w^{n+m}\E^{\lambda\left(z-\frac{1}{z}\right)}\left[\Pi_j(w)+\frac{\gamma\pm\I}{8\pi\gamma G}(\mu_j\Omega^2)(w)\right]w^j_\pm,
\end{align}
where we used
\begin{equation}
\uo{f}{ij}{k}t^iw^j_\pm=\mp\I\sqrt{2}w^k_\pm.
\end{equation}
We obtain, perhaps not very suprisingly, given that $\Xi^\pm$ are charged under the $U(1)$ gauge symmetry of frame rotations at the null boundary, that
\begin{align}
[G_n,\Xi_m]&=-2\hbar\Xi_{m+n},\label{G-xi-algbr1}\\
[G_n,\bar{\Xi}_m]&=+2\hbar\bar{\Xi}_{m+n}.\label{G-xi-algbr2}
\end{align}
\subsection{Commutator of  Phase-Matching Constraints}
In the previous subsections, we computed the constraint algebra between the Gauß and Hamiltonian constraint with all other constraints. At the classical level, both the Gauß and Hamiltonian constraint are first-class. We are left to compute the algebra among the remaining (second-class) constraints. The shape-matching constraints satisfy again a Virasoro algebra with positive or negative central charge depending on whether the embadinos are bosons or fermions respectively. Going back to the definition of the smeared constraint, i.e.\ \eref{phase-match-smeared}, and taking into account the elementary OPE, in particular \eref{TT-b-OPE}, we obtain, in fact
\begin{equation}
[\Psi_m,\Psi_n]=\hbar (m-n)\Psi_{m+n}\mp\frac{\hbar^2}{12}m(m^2-1)\delta_{m+n}.
\end{equation}
We notice that the central charge is positive, if the embadino satisfies fermionic commutation relations.

\subsection{Commutator of Phase-Matching and Expansion-Matching Constraints}
To determine the algebra among the smeared phase-matching and expansion-matching constraints, \eref{phase-match-CFT} and \eref{expans-match-CFT}, we first note that $Q(z)\varphi(w)\sim-\frac{\hbar}{4\pi}\frac{1}{(z-w)^2}$. Taking into account the mode expansion of the momentum variable $p_\chi$ in \eref{p-serie} above, we then obtain
\begin{equation}
[\Psi_m,\Upsilon_n]=\sqrt{2\pi}\,\hbar\, n\,p_{m+n}.\label{psi-upsilon-algbr}
\end{equation}
We note this equation nicely illustrates that both matching constraints are second-class in the $\hbar\rightarrow 0$ limit. This is so because for generic null initial data we will find $p_{m+n}\neq 0$.

\subsection{Commutator of Phase-Matching and Shear-Matching Constraints}
There is only one non-trivial OPE   that determines the  algebra among the phase-matching and shear-matching constraints to consider. It is
\begin{align}
\varphi(z)\Pi_j(w)w_\pm^j=-\frac{1}{\sqrt{2}}\mu_k(z)\Pi_j(w)t^kw_\pm^j\sim-\frac{\I\hbar}{2\sqrt{2}\pi}\frac{1}{z-w}\uo{f}{kj}{l}t^kw_\pm^j\mu_l(w).
\end{align}
We note $\uo{f}{ij}{k}t^iw^j_\pm=\mp\sqrt{2}\I w_\pm^k$ from which we can conclude
\begin{equation}
[\Psi_m,\Xi^\pm_n]=\pm\frac{\I\hbar}{\gamma}\int_{H_o}\di w\,w^{m+n+1}\E^{\lambda\left(z-z^{-1}\right)}p_\chi(w)\mu_l(w)w^l_\pm. 
\end{equation}
The right hand side involves shear and expansion. This implies that for generic null initial data, the right hand side will not vanish. As in \eref{psi-upsilon-algbr}, we obtain a second-class constraint. We stress this is not at all unexpected: It mirrors the situation of the classical theory \cite{Wieland:2021vef}.
\subsection{Algebra of Expansion-Matching Constraints}
The algebra of expansion matching constraints is abelian. All commutators among the $\Upsilon_n$ constraints, see \eref{exp-match-smeared}, vanish
\begin{equation}
[\Upsilon_n,\Upsilon_m]=0.
\end{equation}
This follows from the fundamental OPEs for $p_\chi(z)$ and $Q(z)$, which satisfy $p_\chi(z)p_\chi(w)\sim 0$ and $Q(z)Q(w)\sim 0$.
\subsection{Commutator of Expansion-Matching and Shear-Matching Constraints}
The commutator between the smeared expansion-matching constraints \eref{exp-match-smeared} and the shear matching constraints \eref{xi-smeared} is computed in the same way as the commutators between the $U(1)$ generator $\{G_n\}_{n\in\Z}$ and the shear-matching charges $\{\Xi^\pm_n\}_{n\in\Z}$. We obtain
\begin{align}
[\Upsilon_m,\Xi_n]&=-2\hbar\gamma\, \Xi_{m+n},\\
[\Upsilon_m,\bar{\Xi}_n]&=+2\hbar\gamma\, \bar{\Xi}_{m+n}.
\end{align}
\subsection{Algebra of Shear-Matching Constraints}
Each of the shear-matching constraints is charged under the $U(1)$ frame rotations. The spin charge is $\pm 2$, which is the spin of the graviton. First of all it is clear that the elements of each charge sector are mutually commuting, i.e.\
\begin{align}
[\Xi_n,\Xi_m]&=0,\\
[\bar{\Xi}_n,\bar{\Xi}_m]&=0.
\end{align}
The only non-trivial commutator is $[\Xi_m,\bar{\Xi}_n]$. To compute this commutator, we note the elementary OPEs
\begin{align}
\Pi_j(z)\Pi_k(w)w_+^jw_-^k&\sim+\frac{\hbar}{\pi}\frac{1}{z-w}Q(w),\\
\Pi_j(z)\mu_k(w)w^j_\pm w^k_\mp&\sim\frac{\hbar}{2\pi}\frac{1}{(z-w)^2}\pm\frac{\hbar}{\pi}\frac{1}{z-w}\varphi(w),
\end{align}
where $\varphi(w)$ is the $U(1)$ connection that we introduced earlier. We obtain
\begin{align}
\left[\Xi_m,\bar{\Xi}_n\right]&=-\int_{H_o}\di w\oint_{K_o(w)}\di z\, z^m w^n\E^{\lambda(z-z^{-1})}\E^{\lambda(w-w^{-1})}\left[+\frac{\hbar}{\pi}\frac{1}{z-w}Q(w)+\right.\nonumber\\
&\quad+\frac{\hbar}{2\pi}\frac{1}{8\pi\gamma G}(\gamma-\I)\frac{1}{(z-w)^2}\Omega^2(w)+\frac{\hbar}{2\pi}\frac{1}{8\pi\gamma G}(\gamma+\I)\frac{1}{(z-w)^2}\Omega^2(z)+\nonumber\\
&\quad\left.+\frac{\hbar}{\pi}\frac{1}{8\pi\gamma G}(\gamma-\I)\frac{1}{z-w}\varphi(w)\Omega^2(w)+\frac{\hbar}{\pi}\frac{1}{8\pi\gamma G}(\gamma+\I)\frac{1}{z-w}\varphi(z)\Omega^2(z)\right]=\nonumber\\
&=-\int_{H_o}\di w\oint_{K_o(w)}\di z\, z^mw^n\E^{\lambda(z-z^{-1})}\E^{\lambda(w-w^{-1})}\left[+\frac{\hbar}{\pi}\frac{1}{z-w}Q(w)+\right.\nonumber\\
&\quad+\frac{\hbar}{\pi}\frac{1}{8\pi G}\frac{1}{(z-w)^2}\Omega^2(w)
+\frac{\hbar}{2\pi}\frac{1}{8\pi\gamma G}(\gamma+\I)\frac{1}{z-w}(\partial\Omega^2)(w)\nonumber\\
&\quad \left.+\frac{\hbar}{\pi}\frac{1}{4\pi G}\frac{1}{z-w}\varphi(w)\Omega^2(w)\right].
\end{align}
Taking into account that $p_\chi:=\frac{\I}{8\pi G}(\partial\Omega^2)(z)$, we can simplify this expression further. We obtain
\begin{align}
\left[\Xi_m,\bar{\Xi}_n\right]&=-\frac{\I\hbar}{\gamma}\int_{H_o}\di z\,z^{m+n}\E^{2\lambda(z-z^{-1})}\left(p_\chi(z)+2\gamma Q(z)\right)+\nonumber\\
&\quad +\frac{\I\hbar}{8\pi G}\int_{H_o}\di z\, \left(n-m-4z\varphi(z)\right)z^{m+n-1}\E^{2\lambda(z-z^{-1})}\Omega^2(z).\label{Xi-barXi}
\end{align}
Two observations: The first line is proportional to the expansion-matching constraint \eref{expans-match-CFT}. The second line involves the $U(1)$ connection $\varphi(z)$. This results from the fact that the constraints $\Xi^\pm_n$ are charged under $U(1)$ while the smearing functions $z^n$ are not. If we introduce the CFT version of the finite $U(1)$ angle $\Delta(u)$, see \eref{Delta-def} above, through
\begin{equation}
\Delta(z):(\partial\Delta)(z)=-\I\, \varphi(z),
\end{equation}
the second line of \eref{Xi-barXi} arises from the commutator of the spin-$s$ dressed vector fields
\begin{equation}
\xi^s_n(z)=z^{n+1}\E^{\I s\Delta(z)}\partial_z.
\end{equation}
The Lie bracket of these vector fields satisfies
\begin{equation}
[\xi^s_n,\xi^{s'}_m]=\left(m-n+(s'-s)z\varphi(z)\right)\xi^{s+s'}_{n+m},
\end{equation}
which is precisely the expression that appears on the right hand side of \eref{Xi-barXi} for the spin weights $(s,s')=(-2, +2)$ of the graviton. This conlcudes the algebra of constraints.

\section{Stability of the Area Spectrum under Time Evolution}\label{sec5}
In this section, we study a simple physical application. Loop quantum gravity predicts a discrete area spectrum. The quantisation of area can be understood from the quantisation of a gravitational boundary charge. Charges satisfy flux-balance laws. By Noether's theorem, the difference of two charges evaluated at two consecutive cuts of the null surface can be written as a flux integral between. In this section, we show that our quantisation of fluxes is compatible with the quantisation of area in loop quantum gravity.\smallskip

The (oriented) area of a plaquette $\mathcal{C}_i$ on the initial (final) cut of the null surface $\mathcal{N}$ can be written 
as the integral of the spinor-valued edge modes,\footnote{The spectrum is discrete because the reality conditions $K=\gamma J$ relate the boost charge ${K}=\mathfrak{Re}(\pi_A\ell^A)$ to the $U(1)$ gauge generator ${J}=\mathfrak{Im}(\pi_A\ell^A)$ of rotations in the plane of the surface.} 
\begin{equation}
\mathrm{Ar}[\mathcal{C}_I]=\frac{8\pi\gamma G}{\gamma+\I}\normord{\pi_A(I)\ell^A(I)},
\end{equation}
where $\normord{AB}$ denotes symmetric ordering and $\pi_A(I)$ and $\ell^A(I)$ satisfy the commutation relations
\begin{equation}
\left[\pi_A(I),\ell^B(J)\right]=-\I\hbar\delta^B_A\delta_{IJ},\qquad
\left[\bar\pi_{\bar A}(I),\bar{\ell}^{\bar B}(J)\right]=-\I\hbar\delta^{\bar B}_{\bar A}\delta_{IJ}.
\end{equation}
Notice that these commutation relations follow directly from the boundary terms in the symplectic potential, see \eref{sympl-pot-2} above.
In terms of the continuum fields, $\pi_A(I)$ and $\ell^A(I)$ are defined as
\begin{align}
\pi_A(I)&=\int_{\mathcal{C}_I}\pi_A,\\
\ell^A(I)&=\ell^A(\vec{\theta}_I).
\end{align}
Taking into account the reality conditions, it is then relatively straight-forward to show that the spectrum of the normally ordered area operator is discrete,\footnote{The eigenfunctions lie in the unitary irreducible representations of $SL(2,\C)$ \cite{ruhl,komplexspinors,Wieland:2017cmf} labelled by quantum numbers $(\rho,k)=(\gamma k,k)$, where $k\in\Z/2$.}
\begin{equation}
\frac{\mathrm{Ar}[\mathcal{C}_I]}{8\pi\hbar \gamma G}=0,\pm\tfrac{1}{2},\pm1,\dots.\label{area-quant}
\end{equation}
Notice that the area can have either sign, depending on the orientation of the physical frame $(m_a,\bar{m}_a)$ relative to $(m_a^{(0)}),\bar{m}_a^{(0)})$. We will now show how the quantisation of area in terms of gravitational edge modes is compatible with the quantisation of the null surface bulk degrees of freedom.\medskip

The difference between the area at the initial and the final cut is the integral of the expansion against the physical volume element. Thus,
\begin{equation}
\Delta\mathrm{Ar}_I:=\mathrm{Ar}[\mathcal{C}_I^+]-\mathrm{Ar}[\mathcal{C}_I^-]=\int_{-\pi}^\pi\di u\int_{\mathcal{C}_I}d^2v_o\,\frac{\di}{\di u}\Omega^2(u,\vec{\theta}).
\end{equation}
It is straight forward to show that the right hand side admits the following representation in terms of the auxiliary CFT,
\begin{equation}
\Delta\mathrm{Ar}=-8\pi\I\gamma G\,\varsigma\oint\di z(\bar{b}b)(z),\label{Delta-Ar}
\end{equation}
where $\varsigma$ is the sign operator \eref{sig-vac-def} and we dropped for simplicity the index that labels the individual punctures. The operator product $(\bar{b}b)(z)$ is normally ordered,
\begin{align}\nonumber
&\frac{1}{2\pi\I}\oint\di z(\bar{b}b)(z):=\frac{1}{(2\pi\I)^2}\oint\di z\oint_{K_o(z)}\di x\frac{1}{x-z}\sqrt{\frac{x}{z}}\bar{b}(x)b(z)=\\
&=\frac{1}{(2\pi\I)^2}\sum_{n=0}^\infty\left[\oint\di z\oint_{|x|>|z|}\hspace{-1em}\di x\,\frac{z^{n-\frac{1}{2}}}{x^{n+\frac{1}{2}}}\bar{b}(x)b(z)\pm\oint\di z\oint_{|x|<|z|}\hspace{-1em}\di x\,\frac{x^{n+\frac{1}{2}}}{z^{n+\frac{3}{2}}}b(z)\bar{b}(x)\right]=\nonumber\\
&=\frac{1}{2\pi}\sum_{n=0}^\infty
\left[\bar{b}_{-n}b_n\pm b_{-n-1}\bar{b}_{n+1}\right]=:\frac{1}{2\pi}N_b,\label{N-b-oprt}
\end{align}
which shows that we can naturally pair the zero mode $b_0$ with the annihilation operators, see also \eref{b-vac} above. Notice now that \eref{N-b-oprt} defines simply a number operator that counts how many embadinos are excited. This follows from the elementary Heisenberg relations
\begin{equation}
b_n\bar{b}_m\mp\bar{b}_mb_n=\hbar\delta_{m+n}m,
\end{equation}
depending on whether the embadino satisfies bosonic or fermionic commutation relations. 
 The spectrum of the difference of the initial and final area is thus given by
\begin{equation}
\Delta\mathrm{Ar}=8\pi\gamma G\,\varsigma\,N_b=\pm 0,\pm 1,\pm 2,\dots.\label{flux-quant}
\end{equation}
Note that our conventions are such that for states with $\varsigma=1$ the null slab is outgoing (the final area is larger than the initial), whereas $\varsigma=-1$ corresponds to infalling null slabs. Notice also that the theory allows superpositions of both configurations, i.e.\ quantum null geometries that are not eigenstates of $\varsigma$.\medskip

The final result \eref{flux-quant} is clearly compatible with \eref{area-quant}. We also notice however that the flux-spectrum \eref{flux-quant} lacks half-integer spins. This is a result of not having considered representations of the double cover of $U(1)$. The missing representations can be recovered by including fermions and allowing thereby also for half integer representations of the $U(1)$ group of frame rotations $m_a\rightarrow \E^{\I\alpha}m_a$. Such as shift would amount to replacing the definition of the embadino \eref{b-def} by
\begin{equation}
b_{s=1/2}:=\frac{1}{\sqrt{4\pi\gamma G}}\sqrt{\left|\frac{\di}{\di u}\Omega^2\right|}\E^{+\frac{\I}{2}\varsigma \Delta}.\label{b-def}
\end{equation}

\section{The Hilbert Space of Infinitely Many Punctures}\label{sec6}
To conclude this paper, let us discuss the limit of infinitely many punctures. The definition of the $N\rightarrow\infty$ limit of the model follows standard projective techniques used in the construction of the Ashtekar--Lewandowski vacuum and spinfoam amplitudes \cite{ALvacuum,status,thiemann,Fleischhack:2004jc,Steinhaus:2020lgb,Dittrich:2014ala,Asante2023}. We start by considering a fixed number of $N$ plaquetes $\{\mathcal{C}_I\}_{I=1}^N$ that tesselate the initial cut. Each plaquette contains one marked point, a puncture $\vec{\theta}_I$. Each puncture carries the Fock space $\mathcal{F}$ constructed over a choice of vacuum, e.g.\ $|\emptyset\rangle:=\frac{1}{\sqrt{2}}(|\emptyset_+\rangle+|\emptyset_-\rangle)$, see (\ref{Om-regular}--\ref{SU-vac}) above.  For any $N<\infty$, we can then define the Hilbert space
\begin{equation}
\mathcal{K}_N:=\mathcal{S}_N\Big(\underbrace{\mathcal{F}\otimes\dots\otimes\mathcal{F}}_{\text{$N$ times}}\Big),\label{K-def}
\end{equation}
in which we assume all punctures are indistinguishable.\footnote{More general statistics for such punctures on isolated horizons have been considered by Andreas Pithis in \cite{Pithis:2014uva}.}
In addition, $\mathcal{S}_N$ is the projector onto the symmetric subspace
\begin{equation}
\mathcal{S}_N|\psi_1,\dots,\psi_N\rangle=\frac{1}{N!}\sum_{\pi\in S_N}|\psi_{\pi(1)},\dots,\psi_{\pi(N)}\rangle.
\end{equation}
Any family of observables $\{\mathcal{O}_\alpha\}$ on the Fock space of a single puncture can be then lifted naturally into $\mathcal{K}_N$ by defining
\begin{equation}
\mathcal{O}_{I\alpha}=\underbrace{\bbvar{1}\otimes\dots\otimes\bbvar{1}}_{\text{\tiny$I$--$1$ times}} \otimes\,\mathcal{O}_\alpha\otimes\bbvar{1}\otimes\dots\otimes\bbvar{1}.\label{OP1}
\end{equation}
Given tensor coefficients $(f^\mu,f^{\mu\nu},\dots)$, we can then introduce the operators
\begin{multline}
\mathcal{O}[f]:=\sum_{I=1}^Nf^\mu \mathcal{O}_{I\mu}+\sum_{I=1}^N\sum_{J=I+1}^Nf^{\mu\nu}\mathcal{O}_{I\mu}\mathcal{O}_{J\nu}+\sum_{I=1}^N\sum_{J=I+1}^N\sum_{K=J+1}^Nf^{\mu\nu\rho}\mathcal{O}_{I\mu}\mathcal{O}_{J\nu}\mathcal{O}_{K\rho}+\dots\\
+f^{\mu_1\dots\mu_N}{\mathcal{O}_{\mu_1}\otimes\dots\otimes\mathcal{O}_{\mu_N}},\label{OPN}
\end{multline}
Notice that these operators create entanglement between the otherwise isolated punctures. It is at this stage that we can consider diffeomorphisms of the two-dimensional cross sectional quantum geometry: Spatial diffeomorphisms of the cross sectional geometry, which would be generated by \eref{J-def-charge} in the continuum, will now simply act as permutations of the slots of the entangling tensors $\{f^\mu, f^{\mu\nu},\dots\}$. We expect that recently developed tools \cite{Broukal:2025cgx,Bengyat:2026med} on quantum-controlled permutations for discrete theories defined on graphs will play an important role in quantising the angular parts of the Einstein equations, i.e.\ $R_{ab}\vo{4}{\ell}{a}\vo{4}{m}{b}=0$.\smallskip
 
Next, we define a natural embedding map $\iota_{N\rightarrow N+m}:\mathcal{K}_N\rightarrow \mathcal{K}_{N+m}$ in which $m> 0$, by simply saying
\begin{equation}
\iota_{N\rightarrow N+m}|\Psi\rangle=\mathcal{S}_{N+m}\Big(|\Psi\rangle\otimes\underbrace{|\emptyset\rangle\otimes\dots|\emptyset\rangle}_{\text{\tiny$m$ times}}\Big).\label{embedding-def}
\end{equation}
This map allows us to take sums of elements of different Hilbert spaces $\mathcal{K}_N$ and $\mathcal{K}_{N'}$. For example, assuming $N\leq N'$, we have
\begin{equation}
\text{for}\;\Psi\rangle\in\mathcal{K}_N,\,|\Phi\rangle\in\mathcal{K}_{N'}:|\Phi+\Psi\rangle:=\iota_{N\rightarrow N'}|\Psi\rangle+|\Phi\rangle.\label{sumdef}
\end{equation}
The embedding map is stable under refinements, i.e.\ $\iota_{N+r\rightarrow N+r+s}\circ\iota_{N\rightarrow N+r}=\iota_{N\rightarrow N+r+s}$ for $r,s> 0$. Thus, sums of elements $|\Psi\rangle\in\bigcup_{N=1}^\infty\mathcal{K}_N$ satisfy the usual rules of associativity. We can now define the kinematical state space $\mathcal{K}_\infty$ as the union  $\bigcup_{N=1}^\infty\mathcal{K}_N$ equipped with the vector space structure inherited from \eref{sumdef}. The inner product $\langle\cdot|\cdot\rangle_N$ on $\mathcal{K}_N$ can be then naturall lifted into $\mathcal{K}_\infty$. If, in fact,  $|\Psi\rangle\in\mathcal{K}_N$ and $|\Phi\rangle\in\mathcal{K}_{N'}$, with $N\leq N'$, their inner product is simply
\begin{equation}
\langle \Psi|\Phi\rangle_\infty=\langle \iota_{N\rightarrow N'} \Psi|\Phi\rangle_{N'}.
\end{equation}
The completion of the vector space  $\mathcal{K}_\infty$ with respect to the norm induced by the inner product $\langle \cdot|\cdot\rangle_\infty$ defines the kinematical Hilbert space $\mathcal{K}$ (assuming a positive definite inner product).
 To define the physical phase space, we note that an observable is simply an operator that commutes with all the constraints (both first and second class constraints).\footnote{The following toy model explains the strategy. Consider a phase space $\R^4$ with canonical coordinates $p$, $q$, $\psi$, $\bar{\psi}$ and Poisson brackets $\{p,q\}=\I\{\bar{\psi},\psi\}=1$. Consider $\psi$ and $\bar{\psi}$ as a pair of (second-class) constraints. Observables are identified with all functions on phase space that satisfy $\{f,\psi\}=\{f,\bar{\psi}\}=0$, in other words, observables are functions $f(p,q)$ of $p$ and $q$ alone. This system can be quantised as follows: Choose a vacuum state (Gaußian state) that is annihilated by one half of the constraints, e.g.\ $\hat{\psi}|0\rangle=0$. Excited physical states can be then constructed from the vacuum $|0\rangle$ by acting with physical observables, i.e.\ operators that satisfy $[\hat{f},\hat{\psi}]=0$ on the vacuum state: $|f\rangle:=\hat{f}|0\rangle$.} Suppose we identified a maximally commuting set of (bounded) observables $\{\mathcal{O}_\alpha\}$, $\forall\alpha:\mathcal{O}_\alpha=\mathcal{O}_\alpha^\dagger$ on the Fock space of a single plaquette. Thus, for all $n$ and $\alpha$:
\begin{align}
&[\mathcal{O}_\alpha,\mathcal{O}_{\alpha'}]=0,\\
&[L_n,\mathcal{O}_\alpha]=[G_n,\mathcal{O}_\alpha]=0,\\
&[\Upsilon_n,\mathcal{O}_\alpha]=[\Phi_n,\mathcal{O}_\alpha]=[\Xi_n,\mathcal{O}_\alpha]=[\bar{\Xi}_n,\mathcal{O}_\alpha]=0.
\end{align}
Through (\ref{OP1}, \ref{OPN}), we can then lift these observables into $\mathcal{K}_\infty$. Through a state-operator correspondence, we can introduce physical states $|f\rangle_{\mtext{phys}}:={\mathcal{O}}[f]|\emptyset\rangle$ with corresponding physical inner product $\langle f |f'\rangle_{\mtext{phys}}=\langle\emptyset|{\mathcal{O}}^\dagger[\bar{f}]{\mathcal{O}}[f']|\emptyset\rangle$.  

\section{Summary and Discussion}

\begin{flushright}
\parbox{25em}{
\noindent \small Wenn man fragt: Wie kommt es, dass die euklidischen Sätze über die Gerade auf die Wirklichkeit anwendbar sind?, so lautet die (von Poincaré und Helmholtz gefundene) Antwort bekanntlich: Weil wir diejenigen Gebilde Gerade \emph{nennen}, von denen die euklidischen Sätze gelten!\newline
\phantom{x}\hfill Moritz Schlick---\emph{Gesetz und Wahrscheinlichkeit} (1930).
}
\end{flushright}

\noindent First, we briefly summarise. In \hyperref[sec2]{Section 2}, we gave a brief pedagogical overview of the construction of the radiative phase space for gravitational null initial data in terms of $T^\ast SU(1,1)$-valued variables. The basic strategy is the same as in \cite{Wieland:2021vef}: Starting from an auxiliary kinematical phase space, we obtain the two radiative modes upon imposing the constraints and dividing out the gauge symmetries: The counting of physical degrees of freedom is immediate. The kinematical phase consists of the following sectors: 
\begin{itemize}
\item The \emph{chronoton}, i.e.\ the rate of change of \emph{dressing time} relative to fiducial time and its conjugate momentum, which measures the expansion of the null surface,
\item the \emph{embadino}, i.e.\ the square root of the expansion of the null surface dressed by an $U(1)$ spin connection,
\item the $T^\ast SU(1,1)$ modes, which are charged under the $U(1)$ gauge symmetry and contain shear, expansion and gravitational memory.
\end{itemize}
Together these are $2+2+2\times 3=10$ local phase space dimensions of the kinematical phase space. The Gauß constraint \eref{Gauss-def} and scalar constraint (Raychaudhuri equation) \eref{Hmltn-def} are first-class, the matching constraints (\ref{Psi-def}--\ref{Xi-def2}) for expansion, shear and the $U(1)$ connection are $1+1+2=4$ second-class constraints. Thus, the physical phase space has $10-2\times 4=2$ local dimensions, describing the two modes of gravitational radiation passing through the null surface. In \hyperref[sec3]{Section 3}, we lifted the kinematical phase space and constraints into an auxiliary CFT. Compared to earlier results \cite{Wieland:2025qgx}, we work with a much simpler form of constraints. The constraints are at most cubic polynomials of the CFT primaries. For most of the constraints, there is no ambiguity in the normal ordering. However, a non-trivial choice of ordering had to be made for the auxiliary energy momentum tensor of the $SU(1,1)$ modes. The naive expression \eref{To-def} fails to generate the correct OPE between the CFT primaries and the energy momentum tensor. As explained in the \hyperref[appdx]{Appendix}, the required $\hbar$-correction removes an ordering ambiguity, which is fixed by the simple requirement that the energy momentum tensor generates the correct OPE. In \hyperref[sec4]{Section 4}, we computed the commutator algebra of constraints. It is immediate to check that the $\hbar\rightarrow 0$ limit of this algebra reproduces the earlier results at  the classical level: Gauß and scalar constraint are first-class, the rest of the constraints are second-class \cite{Wieland:2021vef}. Finally, we discussed two further results: In \hyperref[sec5]{Section 5}, we computed the spectrum of the flux of expansion along the null surface boundary. This gave a consistency check for our model: The quantisation of area agreed with the quantisation of the expansion of the null surface. The integral of the expansion along the null surface generators turns into a number operator at the quantum level: It simply counts the number of embadinos excited over the Fock vacuum. Finally, in \hyperref[sec6]{Section 6}, we introduced a framework for how to construct physical states that can have the correct entanglement structure over the angular directions.\smallskip

Let us also briefly touch upon a few conceptual and technical concerns. To speak about dyanmics in our approach, we a need a notion of amplitudes associated to regions bounded by null surfaces. Such amplitudes can be constructed by a gluing procedure, in which we evaluate the boundary states against the covariant vacuum and trace over the interjacent edge modes at the entangling corners, where the various components of the boundary meet \cite{Theofilis:2025ggs}. One important conceptual problem is the teleological nature of the construction. Imagine a causal diamond, which is determined by two events that must be sufficiently close to avoid caustics: These are the future and past vertices of the diamond. The construction is clearly teleological: If we keep the past vertex fixed, the location of the two-dimensional cut, where the past and future components of the boundary will meet, depends on the location of the future vertex (and the metric  between). Only very special cuts will arise from such a procedure. A generic cut of the past cone will fail to collapse into a point. Instead, more intricate caustics will form. Classically, the problem of caustics could be avoided by a gluing procedure in which we go around a zig-zag of null surfaces to avoid the problematic region. But this either requires new data---if we extend the causal diamond outside of its Cauchy development, thus running into problems with unitarity, or---if we take the zig-zag within the Cauchy development of the region---it requires additional constraints. In either case, there would be topology change between the future and past boundaries of the causal diamond. At the quantum level the problem is worse, because there could be quantum superpositions in which a caustic would only form in one of the branches of the wave function. The solution is, in our opinion, not to avoid caustics by hand, but to find a way to describe them at the quantum level. In loop quantum gravity,  we routinely encounter degenerate quantum configurations in which the volume of space is squashed into a plane \cite{Bianchi_2011,bianchisommer}. This is a hint that quantum gravity remains meaningful even when the metric is degenerate.\footnote{This resonates with Ashtekar's original sefdual veriables, in which the Hamiltonian formulation remains meaningful even when the densitised triads are degenerate \cite{newvariables, ashtekar}. } The fact that the kinematical Hilbert space \eref{K-def} represents a bundle of disentangled light rays may be seen as a good indication that the smooth regular geometries are actually secondary. A smooth classical geometry may then only arise from a large $N$ limit, in which there is enough room to realise the correct entanglement structure \cite{Bianchi:2012ev} of semi-classical states. We expect that the breaking of entanglement indicates the emergence of caustics.\smallskip

Another frequent concern is that there is no good reason to think that the classical notion of geometric null rays should survive all the way down to the Planck scale. In our approach, it is essential to assume that such geometric null rays exist. Otherwise we cannot extract the free radiative data. The entire framework is similar to a deparametrised approach to quantum gravity, in which matter fields or auxiliary dust particles serve to create physical reference frames \cite{Brown:1994py,Kuchar1990,Domagala:2010bm}. But then no real particle moves along geodesics. The idealisation will inevitably break down in the extreme curvature regime where we want to actually use the theory. 
However, these concerns are misleading. They arise from a misconception between physical theory and reality. 
We encounter the same problem when we start wondering how it can possibly be that gravity is described by a metric tensor that satisfies vacuum Einstein's equations: Any real metric tensor only exists as an array of measurement outcomes relative to physical rods and clocks, but measurement devices create backreaction that modify the metric. 
Clearly, this reasoning creates an infinite regress. 
The apparent answer to such and similar \emph{measurement problems} have been found by philosophers before. Moritz Schlick, whom we quote in the beginning of this section, wrote about it extensively in \cite{Schlick1948-SCHGKUZ-2}, which was published posthumously in 1948. When we apply his ideas to our problem, we can realise that all fundamental theories are built around abstract conventions. No real light ray moves along null geodesics. 
Still, such abstraction is very useful to formulate the theory. When we assume that a collection of events lie on a null hypersurface, 
the mathematical definition provides us with the conditions under which we can say that statement is true. The mathematical notion of a null hypersurface is a mere geometrical convention. But the constraints and correlations that our theories predict for the data on such idealised null surfaces are not conventions. They are subject to empirical tests. They would be different depending on which theory we choose. Gravitational wave physics has greatly benefitted from such abstraction: The mathematical analysis of the abstract and idealised causal structure of space time led to new insights into asymptotic observables that are measured today. 
We expect that the same logic applies to the development of quantum gravity.\smallskip






\smallskip


Throughout this research, we stressed 
how our results connect to loop quantum gravity. To some readers, this may seem rather strange: The mathematics is clearly very different. We work with infinitely many positive (negative) frequency modes of an auxiliary CFT. Loop quantum gravity and spinfoams are based on altogether different tools: Quantum geometry as an almost quantum mechanical system: Countably many spin networks links, nodes, four-simplices. Have we not constructed an entirely new approach? How can our results have anything to do with loop quantum gravity? In our opinion, such questions miss the greater perspective. 
History tells us that largely incongruent mathematical models can still describe the same physics: The Bohr atom, Bohr--Sommerfeld quantisation, Heisenberg's matrix mechanics, Schrödinger's wave function, the relativistic Dirac atom, the Bethe--Salpeter equation are all approximations that can model the same physical system---an atom out there in the real world. We cannot see the future, but perhaps various approaches are all part of a connected story that nature will tell.\bigskip  

\noindent \emph{Acknowledgments:} W.W.\ thanks Alejandro Perez for comments. C.T.\ acknowledges support from  {Studienstiftung des Deutschen Volkes} and  {Marianne-Plehn-Programm} of the Bavarian State Ministry for Science and the Arts. W.W.\ thanks the German Research Foundation: This research was funded in part by the Heisenberg programme of {Deutsche Forschungsgemeinschaft} (DFG, German Research Foundation)---project number 543301681.

\section*{Appendix: Normal ordering of the $SU(1,1)$ energy momentum tensor}\label{appdx}
\addcontentsline{toc}{section}{Appendix: Normal ordering of the {{\bfseries {\it\bfseries SU}(1,1)}} energy momentum tensor}
\setcounter{section}{1}
\setcounter{equation}{0}
\renewcommand{\theequation}{\Alph{section}.\arabic{equation}}
\renewcommand{\thesubsection}{\Alph{section}.\arabic{\subsection}}

For a non-abelian theory, normal ordering can be both non-assosciative and non-com\-mutative, i.e.\
\begin{equation}
(A(BC))(z)\neq ((AB)C)(z),\qquad (AB)(z)\neq (BA)(z).
\end{equation}
The naive energy momentum tensor of the $SU(1,1)$ modes is
\begin{equation}
T^{\text{\tiny$SU(1,1)$}}_o=2\pi (\Pi_i\mu^i)(z),\label{T-SU-naive}
\end{equation}
in which the relative ordering of $\Pi_i(z)$ and $S(z)$ matters. We explained in above, that the actual energy momentum tensor of the $SU(1,1)$ modes differs from \eref{T-SU-naive} by an $\hbar$ correction,
\begin{equation}
T^{\text{\tiny$SU(1,1)$}}(z)=2\pi (\Pi_i\mu^i)(z)-\hbar (\mu_i\mu^i)(z).\label{T-SU-tens}
\end{equation}
In this appendix, we show that this correction determines the correct ordering of the operators $\Pi_i(z)$ and $S(z)$  that enter the definition of the energy momentum tensor.

First of all, we note that the OPE of the $SU(1,1)$ modes, see (\ref{pi-mu-OPE}, \ref{mu-pi-OPE}, \ref{pi-pi-OPE}), imply
\begin{equation}
(\Pi_i\mu^i)(z)=(\mu^i\Pi_i)(z).
\end{equation}
So there is no relative ordring ambiguity between $\Pi_i(z)$ and $\mu^i(z)$. However, $\mu_i(z)$ is a composite field, built from the $SU(1,1)$ modes, i.e.\ $\mu(z)=\I (\partial S)(z)S^{-1}(z)$. This suggests to consider the commutator 
\begin{equation}
[\Pi_i,S^{-1}](z):=(\Pi_iS^{-1})(z)-(S^{-1}\Pi_i)(z).
\end{equation}
In general, such commutators can be evaluated by noting \cite{CFT}
\begin{align}\nonumber
B(z)A(w)&=A(w)B(z)=\sum_{n=-\infty}^\infty\frac{\{AB\}_n(z)}{(w-z)^n}=\\
&=\sum_{n=-\infty}^\infty\sum_{m=0}^\infty\frac{(-1)^n}{m!}(z-w)^{m-n}\partial^m\{AB\}_n(w).
\end{align}
Thus
\begin{equation}
(BA)(w)=\sum_{n=0}^\infty\frac{(-1)^n}{n!}\partial^n\{AB\}_n(w).
\end{equation}
From $(AB)(w)=\{AB\}_0(w)$, we obtain
\begin{equation}
[A,B](w):=(AB)(w)-(BA)(w)=\sum_{n=1}^\infty\frac{(-1)^{n+1}}{n!}\partial^n\{AB\}_n(w).
\end{equation}
The OPE between the $\mathfrak{su}(1,1)$-valued momentum $\Pi_i(z)$ and the $SU(1,1)$ configuration variable $S(z)$ is
\begin{equation}
\Pi_i(z)S^{-1}(w)\sim\frac{\I\hbar}{2\pi}\frac{1}{z-w}S^{-1}(w)T_i.
\end{equation}
This implies
\begin{equation}
[\Pi_i,S^{-1}](w)=\frac{\I\hbar}{2\pi}(\partial S^{-1})(w)T_i.
\end{equation}
And furthermore also
\begin{equation}
\Tr\left((\partial S)(w)[\Pi_i,S^{-1}](w)T^i\right)=\frac{\I\hbar}{2\pi}\Tr\left((\partial S)(w)(\partial S^{-1})(w)T_iT^i\right).
\end{equation}
Taking into account that the $\mathfrak{su}(1,1,)$ basis $\{T_i\}_{i=1}^3$ satisfies $T_iT^i=\tfrac{3}{2}\bbvar{1}$, we now also have
\begin{align}
\Tr\left((\partial S)(z)[\Pi_i,S^{-1}](z)T^i\right)&=-\frac{3\I\hbar}{4\pi}\Tr\left((\partial SS^{-1})(z)(\partial SS^{-1})(z)\right)=\nonumber\\
&=\frac{3\I\hbar}{4\pi}(\mu_i\mu^i)(w).
\end{align}
We insert this expression back into the improved energy momentum tensor \eref{T-SU-tens} and obtain
\begin{align}
T^{\text{\tiny$SU(1,1)$}}(z)&=2\pi\I\Tr\left(\big(\Pi(\partial SS^{-1})\big)(z)\right)+\frac{4\pi\I}{3}\Tr\left(\big(\partial S(\Pi_iS ^{-1})\big)(z)T^i\right)+\\
&\qquad-\frac{4\pi\I}{3}\Tr\left(\big(\partial S(S ^{-1}\Pi)\big)(z)\right).
\end{align}
The OPE for the $SU(1,1)$ modes imply $\Tr\left(\big(\partial S(S ^{-1}\Pi)\big)(z)\right)=\Tr\left(\big(\Pi(\partial SS^{-1})\big)(z)\right)$. This allows us to simplify the expression for the energy momentum tensor further. We obtain
\begin{align}
T^{\text{\tiny$SU(1,1)$}}(z)&=\frac{2\pi\I}{3}\Big[\Tr\left(\big(\Pi(\partial SS^{-1})\big)(z)\right)+2\Tr\left(\big(\partial S(\Pi_iS ^{-1})\big)(z)T^i\right)\Big],
\end{align}
which shows that the correction that appears in the definition of the energy momentum tensor \eref{T-SU-tens} is merely the result of a particular ordering of the non-commuting operators $(\partial S)(z)$, $S^{-1}(z)$ and $\Pi_i(z)$. In the $\hbar\rightarrow 0$ limit, we recover $T^{\text{\tiny$SU(1,1)$}}_{\mtext{class.}}(z)=$ $2\pi\I\Tr(\Pi(z)(\partial S)(z)S^{-1}(z))$.
\noindent

\providecommand{\href}[2]{#2}\begingroup\raggedright\endgroup


\begin{thebibliography}{100}

\bibitem{Theofilis:2025ggs}
C.~Theofilis and W.~Wieland, ``{Foundational Structure of Local Amplitudes in
  Quantum Gravity},'' \href{http://arXiv.org/abs/2508.09679}{{\tt
  arXiv:2508.09679}}.

\bibitem{Sachs:1962zzb}
R.~K. Sachs, ``{On the characteristic initial value problem in gravitational
  theory},'' {\em J. Math. Phys.} {\bf 3} (1962)
908--914.

\bibitem{doublenull1}
S.~Frittelli, E.~T. Newman, and C.~N. Kozameh, ``On the dynamics of
  characteristic surfaces,'' {\em Journal of Mathematical Physics} {\bf 36}
  (1995), no.~11, 6397--6416,
  \href{http://arXiv.org/abs/https://doi.org/10.1063/1.531250}{{\tt
  arXiv:https://doi.org/10.1063/1.531250}}.

\bibitem{doublenull2}
S.~Frittelli, C.~Kozameh, and E.~T. Newman, ``GR via characteristic surfaces,''
  {\em Journal of Mathematical Physics} {\bf 36} (1995), no.~9, 4984--5004,
  \href{http://arXiv.org/abs/https://doi.org/10.1063/1.531210}{{\tt
  arXiv:https://doi.org/10.1063/1.531210}}.

\bibitem{Chrusciel:2012ap}
P.~T. Chrusciel and T.-T. Paetz, ``{The Many ways of the characteristic Cauchy
  problem},'' {\em Class. Quant. Grav.} {\bf 29} (2012) 145006,
\href{http://arXiv.org/abs/1203.4534}{{\tt arXiv:1203.4534}}.

\bibitem{ChoquetBruhat:2010ih}
Y.~Choquet-Bruhat, P.~T. Chrusciel, and J.~M. Martin-Garcia, ``{The Cauchy
  problem on a characteristic cone for the Einstein equations in arbitrary
  dimensions},'' {\em Annales Henri Poincare} {\bf 12} (2011) 419--482,
\href{http://arXiv.org/abs/1006.4467}{{\tt arXiv:1006.4467}}.

\bibitem{Wieland:2021vef}
W.~Wieland, ``{Gravitational SL(2, \ensuremath{\mathbb{R}}) algebra on the
  light cone},'' {\em JHEP} {\bf 07} (2021) 057,
  \href{http://arXiv.org/abs/2104.05803}{{\tt arXiv:2104.05803}}.

\bibitem{Wieland:2017cmf}
W.~Wieland, ``{Fock representation of gravitational boundary modes and the
  discreteness of the area spectrum},'' {\em Ann. Henri Poincar{\'e}} {\bf 18}
  (2017) 3695--3717,
\href{http://arXiv.org/abs/1706.00479}{{\tt arXiv:1706.00479}}.

\bibitem{Freidel:2020svx}
L.~Freidel, M.~Geiller, and D.~Pranzetti, ``{Edge modes of gravity. Part II.
  Corner metric and Lorentz charges},'' {\em JHEP} {\bf 11} (2020) 027,
  \href{http://arXiv.org/abs/2007.03563}{{\tt arXiv:2007.03563}}.

\bibitem{Ashtekar:1994mh}
A.~Ashtekar and J.~Lewandowski, ``{Projective techniques and functional
  integration for gauge theories},'' {\em J. Math. Phys.} {\bf 36} (1995)
  2170--2191,
\href{http://arXiv.org/abs/gr-qc/9411046}{{\tt arXiv:gr-qc/9411046}}.

\bibitem{Fleischhack:2004jc}
C.~Fleischhack, ``{Representations of the Weyl algebra in quantum geometry},''
  {\em Commun. Math. Phys.} {\bf 285} (2009) 67--140,
  \href{http://arXiv.org/abs/math-ph/0407006}{{\tt arXiv:math-ph/0407006}}.

\bibitem{Ashtekar:1993wf}
A.~Ashtekar and J.~Lewandowski, ``{Representation theory of analytic holonomy
  C* algebras},'' in {\em Knots and Quantum Gravity}, J.Baez, ed.
\newblock Oxford University Press, 1993.
\newblock
\href{http://arXiv.org/abs/gr-qc/9311010}{{\tt arXiv:gr-qc/9311010}}.
\newblock

\bibitem{ALvacuum}
J.~Lewandowski, A.~Okolow, H.~Sahlmann, and T.~Thiemann, ``{Uniqueness of
  diffeomorphism invariant states on holonomy-flux algebras},'' {\em Commun.
  Math. Phys.} {\bf 267} (2006) 703--733,
\href{http://arXiv.org/abs/gr-qc/0504147}{{\tt arXiv:gr-qc/0504147}}.

\bibitem{Dittrich:2011ien}
B.~Dittrich, ``{How to construct diffeomorphism symmetry on the lattice},''
  {\em PoS} {\bf QGQGS2011} (2011) 012,
  \href{http://arXiv.org/abs/1201.3840}{{\tt arXiv:1201.3840}}.

\bibitem{DittrichSteinhaus13}
B.~Dittrich and S.~Steinhaus, ``{Time evolution as refining, coarse graining
  and entangling},'' {\em New J. Phys.} {\bf 16} (2014) 123041,
\href{http://arXiv.org/abs/1311.7565}{{\tt arXiv:1311.7565}}.

\bibitem{Dittrich:2014ala}
B.~Dittrich, ``{The continuum limit of loop quantum gravity - a framework for
  solving the theory},'' in {\em Loop Quantum Gravity, The First Thirty Years},
  A.~Abhay and J.~Pullin, eds., vol.~4.
\newblock World Scientific, 2017.
\newblock
\href{http://arXiv.org/abs/1409.1450}{{\tt arXiv:1409.1450}}.
\newblock

\bibitem{Asante2023}
S.~K. Asante, B.~Dittrich, and S.~Steinhaus, ``Spin Foams, Refinement Limit,
  and Renormalization,'' in {\em Handbook of Quantum Gravity}, C.~Bambi,
  L.~Modesto, and I.~Shapiro, eds., pp.~1--37.
\newblock Springer Nature Singapore, Singapore, 2023.
\newblock \href{http://arXiv.org/abs/2211.09578}{{\tt arXiv:2211.09578}}.

\bibitem{Wieland:2017zkf}
W.~Wieland, ``{New boundary variables for classical and quantum gravity on a
  null surface},'' {\em Class. Quantum Grav.} {\bf 34} (2017) 215008,
\href{http://arXiv.org/abs/1704.07391}{{\tt arXiv:1704.07391}}.

\bibitem{Wieland:2020gno}
W.~Wieland, ``{Null infinity as an open Hamiltonian system},'' {\em JHEP} {\bf
  04} (2021) 095, \href{http://arXiv.org/abs/2012.01889}{{\tt
  arXiv:2012.01889}}.

\bibitem{Wieland:2024dop}
W.~Wieland, ``{Quantum geometry of the null cone},'' {\em Phys. Rev. D} {\bf
  112} (2025), no.~4, 044042, \href{http://arXiv.org/abs/2401.17491}{{\tt
  arXiv:2401.17491}}.

\bibitem{Wieland:2025LP}
W.~Wieland, ``Evidence for Planck luminosity bound in quantum gravity,'' {\em
  {Class. Quant. Grav.}} {\bf 42} (2025), no.~6, 06LT01.

\bibitem{Wieland:2025qgx}
W.~Wieland, ``{Quantum geometry of the light cone: Fock representation and
  spectrum of radiated power},'' {\em Class. Quant. Grav.} {\bf 42} (2025),
  no.~19, 195006, \href{http://arXiv.org/abs/2504.10802}{{\tt
  arXiv:2504.10802}}.

\bibitem{AndradeeSilva:2026mpa}
R.~Andrade~e Silva and S.~Speziale, ``An algebra of proper observables at null
  infinity: Dirac brackets, memory and Goldstone probes,'' {\em JHEP} {\bf 11}
  (2026) 66, \href{http://arXiv.org/abs/2605.13804}{{\tt arXiv:2605.13804}}.

\bibitem{Ciambelli:2023mir}
L.~Ciambelli, L.~Freidel, and R.~G. Leigh, ``{Null Raychaudhuri: Canonical
  Structure and the Dressing Time},''
  \href{http://arXiv.org/abs/2309.03932}{{\tt arXiv:2309.03932}}.

\bibitem{Ciambelli:2024swv}
L.~Ciambelli, L.~Freidel, and R.~G. Leigh, ``{Quantum null geometry and
  gravity},'' {\em JHEP} {\bf 12} (2024) 028,
  \href{http://arXiv.org/abs/2407.11132}{{\tt arXiv:2407.11132}}.

\bibitem{Freidel:2026gcp}
L.~Freidel and J.~Kirklin, ``Gravitational null rays: covariant quantization
  and the dressing time,'' {\em JHEP} {\bf 08} (2026) 130.

\bibitem{Freidel:2025ous}
L.~Freidel and J.~Kirklin, ``{Localization and anomalous reference frames in
  gravity},'' \href{http://arXiv.org/abs/2510.26589}{{\tt arXiv:2510.26589}}.

\bibitem{Fuchs:2017jyk}
A.~Fuchs and M.~P. Reisenberger, ``{Integrable structures and the quantization
  of free null initial data for gravity},'' {\em Class. Quant. Grav.} {\bf 34}
  (2017), no.~18, 185003, \href{http://arXiv.org/abs/1704.06992}{{\tt
  arXiv:1704.06992}}.

\bibitem{Reisenberger:2012zq}
M.~P. Reisenberger, ``{The symplectic 2-form for gravity in terms of free null
  initial data},'' {\em Class. Quant. Grav.} {\bf 30} (2013) 155022,
  \href{http://arXiv.org/abs/1211.3880}{{\tt arXiv:1211.3880}}.

\bibitem{Reisenberger:2018xkn}
M.~P. Reisenberger, ``{The Poisson brackets of free null initial data for
  vacuum general relativity},'' {\em Class. Quant. Grav.} {\bf 35} (2018),
  no.~18, 185012,
\href{http://arXiv.org/abs/1804.10284}{{\tt arXiv:1804.10284}}.

\bibitem{Peraza:2019agr}
J.~Peraza, M.~Paternain, and M.~Reisenberger, ``On the classical and quantum
  Geroch group,'' {\em {Class. Quant. Grav.}} {\bf 38} (2021), no.~1, 015013.

\bibitem{Hopfmuller:2016scf}
F.~Hopfm{\"u}ller and L.~Freidel, ``{Gravity Degrees of Freedom on a Null
  Surface},'' {\em Phys. Rev.} {\bf D95} (2017), no.~10, 104006,
\href{http://arXiv.org/abs/1611.03096}{{\tt arXiv:1611.03096}}.

\bibitem{Hrytseniak:2026ebu}
O.~Hrytseniak, L.~Mrini, A.~Riello, and M.~Schiavina, ``Reduction and
  superselection of General Relativity on a null surface with boundary,''
  \href{http://arXiv.org/abs/2612.10036}{{\tt arXiv:2612.10036}}.

\bibitem{Rovelli:1990pi}
C.~Rovelli, ``{Quantum Reference Frames},'' {\em Class. Quant. Grav.} {\bf 8}
  (1991) 317--332.

\bibitem{DonnellyGiddings2015}
W.~Donnelly and S.~B. Giddings, ``{Diffeomorphism-invariant observables and
  their nonlocal algebra},'' {\em Phys. Rev.} {\bf D93} (2016), no.~2, 024030,
  \href{http://arXiv.org/abs/1507.07921}{{\tt arXiv:1507.07921}}.
[Erratum: Phys. Rev.D94,no.2,029903(2016)].

\bibitem{Donnelly:2016auv}
W.~Donnelly and L.~Freidel, ``{Local subsystems in gauge theory and gravity},''
  {\em JHEP} {\bf 09} (2016) 102, \href{http://arXiv.org/abs/1601.04744}{{\tt
  arXiv:1601.04744}}.

\bibitem{Geiller:2019bti}
M.~Geiller and P.~Jai-akson, ``{Extended actions, dynamics of edge modes, and
  entanglement entropy},'' {\em JHEP} {\bf 09} (2020) 134,
  \href{http://arXiv.org/abs/1912.06025}{{\tt arXiv:1912.06025}}.

\bibitem{Freidel:2020xyx}
L.~Freidel, M.~Geiller, and D.~Pranzetti, ``{Edge modes of gravity. Part I.
  Corner potentials and charges},'' {\em JHEP} {\bf 11} (2020) 026,
  \href{http://arXiv.org/abs/2006.12527}{{\tt arXiv:2006.12527}}.

\bibitem{Carrozza:2021gju}
S.~Carrozza and P.~A. Hoehn, ``{Edge modes as reference frames and boundary
  actions from post-selection},'' {\em JHEP} {\bf 02} (2022) 172,
  \href{http://arXiv.org/abs/2109.06184}{{\tt arXiv:2109.06184}}.

\bibitem{Francois:2021aa}
J.~Fran{\c c}ois, ``Bundle geometry of the connection space, covariant
  Hamiltonian formalism, the problem of boundaries in gauge theories, and the
  dressing field method,'' {\em Journal of High Energy Physics} {\bf 2021}
  (2021), no.~3, 225.

\bibitem{Freidel:2023bnj}
L.~Freidel, M.~Geiller, and W.~Wieland, ``{Corner symmetry and quantum
  geometry},'' in {\em Handbook of Quantum Gravity}, L.~M. Cosimo~Bambi and
  I.~Shapiro, eds.
\newblock Springer, 2023.
\newblock \href{http://arXiv.org/abs/2302.12799}{{\tt arXiv:2302.12799}}.

\bibitem{Giacomini:2017zju}
F.~Giacomini, E.~Castro-Ruiz, and {\v C}.~Brukner, ``{Quantum mechanics and the
  covariance of physical laws in quantum reference frames},'' {\em Nature
  Commun.} {\bf 10} (2019), no.~1, 494,
  \href{http://arXiv.org/abs/1712.07207}{{\tt arXiv:1712.07207}}.

\bibitem{Giacomini:2018gxh}
F.~Giacomini, E.~Castro-Ruiz, and v.~Brukner, ``{Relativistic Quantum Reference
  Frames: The Operational Meaning of Spin},'' {\em Phys. Rev. Lett.} {\bf 123}
  (2019), no.~9, 090404, \href{http://arXiv.org/abs/1811.08228}{{\tt
  arXiv:1811.08228}}.

\bibitem{Hoehn:2019fsy}
P.~A. Hoehn, A.~R.~H. Smith, and M.~P.~E. Lock, ``{Trinity of relational
  quantum dynamics},'' {\em Phys. Rev. D} {\bf 104} (2021), no.~6, 066001,
  \href{http://arXiv.org/abs/1912.00033}{{\tt arXiv:1912.00033}}.

\bibitem{Carrozza:2021sbk}
S.~Carrozza and P.~A. Hoehn, ``{Edge modes as reference frames and boundary
  actions from post-selection},'' \href{http://arXiv.org/abs/2109.06184}{{\tt
  arXiv:2109.06184}}.

\bibitem{Kabel:2023jve}
V.~Kabel, {\v{C}}.~Brukner, and W.~Wieland, ``{Quantum reference frames at the
  boundary of spacetime},'' {\em Phys. Rev. D} {\bf 108} (2023), no.~10,
  106022, \href{http://arXiv.org/abs/2302.11629}{{\tt arXiv:2302.11629}}.

\bibitem{Giesel:2024xtb}
K.~Giesel, V.~Kabel, and W.~Wieland, ``{Linking edge modes and geometrical
  clocks in linearized gravity},'' {\em Phys. Rev. D} {\bf 112} (2025), no.~6,
  064063, \href{http://arXiv.org/abs/2410.17339}{{\tt arXiv:2410.17339}}.

\bibitem{Araujo-Regado:2024dpr}
G.~Araujo-Regado, P.~A. Hoehn, F.~Sartini, and B.~Tomova, ``{Soft edges: the
  many links between soft and edge modes},''
  \href{http://arXiv.org/abs/2412.14548}{{\tt arXiv:2412.14548}}.

\bibitem{Fewster:2025ijg}
C.~J. Fewster, D.~W. Janssen, and K.~Rejzner, ``{Semi-local observables, edge
  modes and quantum reference frames in quantum electromagnetism: an algebraic
  approach},'' \href{http://arXiv.org/abs/2508.20939}{{\tt arXiv:2508.20939}}.

\bibitem{Neri:2026vak}
G.~Neri and L.~Varrin, ``Representation Theory of Three-dimensional Corner
  Symmetries,'' \href{http://arXiv.org/abs/2609.17666}{{\tt arXiv:2609.17666}}.

\bibitem{Kowalski-Glikman:2026bwg}
J.~Kowalski-Glikman and L.~Varrin, ``Quantum geometry from area fluctuations,''
  {\em JHEP} {\bf 08} (2026) 007.

\bibitem{Ciambelli:2019lap}
L.~Ciambelli, R.~G. Leigh, C.~Marteau, and P.~M. Petropoulos, ``{Carroll
  Structures, Null Geometry and Conformal Isometries},'' {\em Phys. Rev. D}
  {\bf 100} (2019), no.~4, 046010, \href{http://arXiv.org/abs/1905.02221}{{\tt
  arXiv:1905.02221}}.

\bibitem{Donnay:2019jiz}
L.~Donnay and C.~Marteau, ``{Carrollian Physics at the Black Hole Horizon},''
  {\em Class. Quant. Grav.} {\bf 36} (2019), no.~16, 165002,
  \href{http://arXiv.org/abs/1903.09654}{{\tt arXiv:1903.09654}}.

\bibitem{Adami:2023wbe}
H.~Adami, A.~Parvizi, M.~M. Sheikh-Jabbari, V.~Taghiloo, and H.~Yavartanoo,
  ``{Carrollian structure of the null boundary solution space},'' {\em JHEP}
  {\bf 02} (2024) 073, \href{http://arXiv.org/abs/2311.03515}{{\tt
  arXiv:2311.03515}}.

\bibitem{Freidel:2024emv}
L.~Freidel and P.~Jai-akson, ``{Geometry of Carrollian stretched horizons},''
  {\em Class. Quant. Grav.} {\bf 42} (2025), no.~6, 065010,
  \href{http://arXiv.org/abs/2406.06709}{{\tt arXiv:2406.06709}}.

\bibitem{Ashtekar:1999wa}
A.~Ashtekar, A.~Corichi, and K.~Krasnov, ``{Isolated horizons: The Classical
  phase space},'' {\em Adv. Theor. Math. Phys.} {\bf 3} (1999) 419--478,
  \href{http://arXiv.org/abs/gr-qc/9905089}{{\tt arXiv:gr-qc/9905089}}.

\bibitem{Ashtekar:2000eq}
A.~Ashtekar, J.~C. Baez, and K.~Krasnov, ``{Quantum geometry of isolated
  horizons and black hole entropy},'' {\em Adv. Theor. Math. Phys.} {\bf 4}
  (2000) 1--94,
\href{http://arXiv.org/abs/gr-qc/0005126}{{\tt arXiv:gr-qc/0005126}}.

\bibitem{Isohorizonreview}
A.~Ashtekar and B.~Krishnan, ``Isolated and Dynamical Horizons and Their
  Applications,'' {\em Living Reviews in Relativity} {\bf 7} (2004), no.~10,.

\bibitem{Engle:2010kt}
J.~Engle, K.~Noui, A.~Perez, and D.~Pranzetti, ``{Black hole entropy from an
  SU(2)-invariant formulation of Type I isolated horizons},'' {\em Phys. Rev.}
  {\bf D82} (2010) 044050,
\href{http://arXiv.org/abs/1006.0634}{{\tt arXiv:1006.0634}}.

\bibitem{DiazPoloPranzetti}
J.~Diaz-Polo and D.~Pranzetti, ``{Isolated Horizons and Black Hole Entropy In
  Loop Quantum Gravity},'' {\em SIGMA} {\bf 8} (2012) 048,
\href{http://arXiv.org/abs/1112.0291}{{\tt arXiv:1112.0291}}.

\bibitem{FernandoBarbero:2009ai}
G.~J. Fernando~Barbero, J.~Lewandowski, and E.~J.~S. Villasenor, ``{Flux-area
  operator and black hole entropy},'' {\em Phys. Rev. D} {\bf 80} (2009)
  044016, \href{http://arXiv.org/abs/0905.3465}{{\tt arXiv:0905.3465}}.

\bibitem{Ghosh:2014rra}
A.~Ghosh and D.~Pranzetti, ``{CFT/Gravity Correspondence on the Isolated
  Horizon},'' {\em Nucl. Phys. B} {\bf 889} (2014) 1--24,
\href{http://arXiv.org/abs/1405.7056}{{\tt arXiv:1405.7056}}.

\bibitem{Girelli:2005ii}
F.~Girelli and E.~R. Livine, ``{Reconstructing quantum geometry from quantum
  information: Spin networks as harmonic oscillators},'' {\em Class. Quant.
  Grav.} {\bf 22} (2005) 3295--3314,
\href{http://arXiv.org/abs/gr-qc/0501075}{{\tt arXiv:gr-qc/0501075}}.

\bibitem{twist}
L.~Freidel and S.~Speziale, ``{Twistors to twisted geometries},'' {\em Phys.
  Rev. D} {\bf 82} (2010), no.~8, 084041,
  \href{http://arXiv.org/abs/1006.0199}{{\tt arXiv:1006.0199}}.

\bibitem{komplexspinors}
W.~Wieland, ``{Twistorial phase space for complex Ashtekar variables},'' {\em
  {Class. Quant. Grav.}} {\bf 29} (2011) 045007,
  \href{http://arXiv.org/abs/1107.5002}{{\tt arXiv:1107.5002}}.

\bibitem{Thiemannfermihiggs}
T.~Thiemann, ``Kinematical Hilbert spaces for fermionic and Higgs quantum field
  theories,'' {\em Class. Quantum Grav.} {\bf 15} (1997) 1487--1512,
  \href{http://arXiv.org/abs/gr-qc/9705021}{{\tt arXiv:gr-qc/9705021}}.

\bibitem{thiemann}
T.~Thiemann, {\em Modern Canonical Quantum General Relativity}.
\newblock Cambridge University Press, Cambridge, 2008.

\bibitem{penroserindler}
R.~Penrose and W.~Rindler, {\em Spinors and Space-Time, Two-Spinor Calculus and
  Relativistic Fields}, vol.~1 and 2.
\newblock Cambridge University Press, Cambridge, 1984.

\bibitem{ashtekar}
A.~Ashtekar, {\em {Lectures on Non-Pertubative Canonical Gravity}}.
\newblock World Scientific, 1991.

\bibitem{Krasnov_2020}
{\em Formulations of General Relativity: Gravity, Spinors and Differential
  Forms}.
\newblock Cambridge Monographs on Mathematical Physics.
\newblock Cambridge University Press, 2020.

\bibitem{CFT}
P.~D. Francesco, P.~Mathieu, and D.~S{\'e}n{\'e}chal, {\em Conformal Field
  Theory}.
\newblock Springer, New York, November, 1997.

\bibitem{holst}
S.~Holst, ``{Barbero's Hamiltonian derived from a generalized Hilbert-Palatini
  action},'' {\em Phys. Rev. D} {\bf 53} (November, 1996) 5966--5969,
  \href{http://arXiv.org/abs/gr-qc/9511026}{{\tt arXiv:gr-qc/9511026}}.

\bibitem{Immirziparam}
G.~Immirzi, ``{Real and complex connections for canonical gravity},'' {\em
  Class. Quant. Grav.} {\bf 14} (1997) L177--L181,
\href{http://arXiv.org/abs/gr-qc/9612030}{{\tt arXiv:gr-qc/9612030}}.

\bibitem{Barberoparam}
{J. F. Barbero G.}, ``{Real Ashtekar variables for Lorentzian signature space
  times},'' {\em Phys. Rev. D} {\bf 51} (1995) 5507--5510,
\href{http://arXiv.org/abs/gr-qc/9410014}{{\tt arXiv:gr-qc/9410014}}.

\bibitem{PhysRevD.47.1703}
C.~Rovelli, ``Area is the length of Ashtekar's triad field,'' {\em Phys. Rev.
  D} {\bf 47} (Feb, 1993) 1703--1705.

\bibitem{AshtekarLewandowskiArea}
A.~Ashtekar and J.~Lewandowski, ``{Quantum theory of geometry I.: Area
  operators},'' {\em Class. Quant. Grav.} {\bf 14} (1997) A55--A82,
\href{http://arXiv.org/abs/gr-qc/9602046}{{\tt arXiv:gr-qc/9602046}}.

\bibitem{Ashtekar:2021kfp}
A.~Ashtekar and E.~Bianchi, ``{A short review of loop quantum gravity},'' {\em
  Rept. Prog. Phys.} {\bf 84} (2021), no.~4, 042001,
  \href{http://arXiv.org/abs/2104.04394}{{\tt arXiv:2104.04394}}.

\bibitem{Freidel:2005sn}
L.~Freidel, D.~Minic, and T.~Takeuchi, ``{Quantum gravity, torsion, parity
  violation and all that},'' {\em Phys. Rev. D} {\bf 72} (2005) 104002,
  \href{http://arXiv.org/abs/hep-th/0507253}{{\tt arXiv:hep-th/0507253}}.

\bibitem{1987CrnkovicWitten}
C.~{Crnkovic} and E.~{Witten}, ``{Covariant description of canonical formalism
  in geometrical theories.},'' in {\em Three Hundred Years of Gravitation},
  S.~W. {Hawking} and W.~{Israel}, eds., pp.~676--684.
\newblock Cambridge University Pressbridge, 1987.

\bibitem{Ashtekar:1990gc}
A.~Ashtekar, L.~Bombelli, and O.~Reula, ``{The Covariant Phase Space Of
  Asymptotically Flat Gravitational Fields},'' in {\em Mechanics, Analysis and
  Geometry: 200 Years after Lagrange}, M.~Francaviglia and D.~Holm, eds.
\newblock North Holland, Amsterdam,
1990.
\newblock

\bibitem{Wald:1999wa}
R.~M. Wald and A.~Zoupas, ``{A General definition of `conserved quantities' in
  general relativity and other theories of gravity},'' {\em Phys. Rev. D} {\bf
  61} (2000) 084027,
\href{http://arXiv.org/abs/gr-qc/9911095}{{\tt arXiv:gr-qc/9911095}}.

\bibitem{G:2022ger}
J.~F.~B. G., J.~Margalef-Bentabol, V.~Varo, and E.~J.~S. Villase\~nor, ``{The
  Covariant Phase Space of Gravity with Boundaries},'' {\em Phys. Rev. D} {\bf
  105} (2022), no.~6, 064066, \href{http://arXiv.org/abs/2201.12141}{{\tt
  arXiv:2201.12141}}.

\bibitem{Rovelli2001}
C.~Rovelli, ``{Partial observables},'' {\em Phys. Rev. D} {\bf 65} (2002)
  124013,
\href{http://arXiv.org/abs/gr-qc/0110035}{{\tt arXiv:gr-qc/0110035}}.

\bibitem{newmanpenrose}
E.~Newman and R.~Penrose, ``An Approach to Gravitational Radiation by a Method
  of Spin Coefficients,'' {\em Journal of Mathematical Physics} {\bf 3} (1962),
  no.~3, 566--578.

\bibitem{newvariables}
A.~Ashtekar, ``{New Variables for Classical and Quantum Gravity},'' {\em Phys.
  Rev. Lett.} {\bf 57} (1986) 2244--2247.

\bibitem{Aretakis:2021lzi}
S.~Aretakis, S.~Czimek, and I.~Rodnianski, ``{The characteristic gluing problem
  for the Einstein equations and applications},'' {\em Duke Math. J.} {\bf 174}
  (2025) 355--402.

\bibitem{Mercati:2014aa}
F.~Mercati, ``A Shape Dynamics Tutorial,''
  \href{http://arXiv.org/abs/1409.0105}{{\tt arXiv:1409.0105}}.

\bibitem{Gomes:2011zi}
H.~Gomes and T.~Koslowski, ``{The Link between General Relativity and Shape
  Dynamics},'' {\em Class. Quant. Grav.} {\bf 29} (2012) 075009,
  \href{http://arXiv.org/abs/1101.5974}{{\tt arXiv:1101.5974}}.

\bibitem{Isenberg:2013iva}
J.~Isenberg, ``{The Initial Value Problem in General Relativity},'' in {\em
  Springer Handbook of Spacetime}, A.~Ashtekar and V.~Petkov, eds.,
  pp.~303--321.
\newblock Springer, 2014.
\newblock \href{http://arXiv.org/abs/1304.1960}{{\tt arXiv:1304.1960}}.

\bibitem{Isenberg:2021nzn}
J.~Isenberg and D.~Maxwell, ``A Phase Space Approach to the Conformal
  Constructioon of Non-vacuum Initial Data Sets in General relativity,'' {\em
  {Annales Henri Poincar{\'e}}} {\bf 26} (2021), no.~7, 2505--2555,
  \href{http://arXiv.org/abs/2106.15027}{{\tt arXiv:2106.15027}}.

\bibitem{Domagala:2010bm}
M.~Domagala, K.~Giesel, W.~Kaminski, and J.~Lewandowski, ``{Gravity quantized:
  Loop Quantum Gravity with a Scalar Field},'' {\em Phys. Rev. D} {\bf 82}
  (2010) 104038, \href{http://arXiv.org/abs/1009.2445}{{\tt arXiv:1009.2445}}.

\bibitem{PhysRevD.42.2638}
C.~Rovelli, ``Quantum mechanics without time: A model,'' {\em Phys. Rev. D}
  {\bf 42} (Oct, 1990) 2638--2646.

\bibitem{Rovelli:1989jn}
C.~Rovelli, ``{Time in Quantum Gravity: Physics beyond the Schrodinger
  Regime},'' {\em Phys. Rev. D} {\bf 43} (1991) 442--456.

\bibitem{Haggard:2023tnj}
H.~M. Haggard, J.~Lewandowski, and H.~Sahlmann, ``{Emergence of Riemannian
  Quantum Geometry},'' in {\em Handbook of Quantum Gravity}, C.~Bambi,
  L.~Modesto, and I.~Shapiro, eds.
\newblock Springer, 2023.
\newblock \href{http://arXiv.org/abs/2302.02840}{{\tt arXiv:2302.02840}}.

\bibitem{Panella:2025fkj}
C.~S. Panella and W.~Wieland, ``Fermionisation of the Aharonov--Bohm Phase on
  the Lightfront,'' \href{http://arXiv.org/abs/2511.19756}{{\tt
  arXiv:2511.19756}}. to appear in \emph{Gen. Rel. Grav.}

\bibitem{memory_frauendiener}
J.~Frauendiener, ``Note on the memory effect,'' {\em {Class. Quant. Grav.}}
  {\bf 9} (1992), no.~6, 1639.

\bibitem{Oreshkov:2012aa}
O.~Oreshkov, F.~Costa, and {\v C}.~Brukner, ``Quantum correlations with no
  causal order,'' {\em Nature Communications} {\bf 3} (2012), no.~1, 1092.

\bibitem{Brukner:2014aa}
{\v C}.~Brukner, ``Quantum causality,'' {\em Nature Physics} {\bf 10} (2014),
  no.~4, 259--263.

\bibitem{Castro-Ruiz:2017gzs}
E.~Castro-Ruiz, F.~Giacomini, and {\v C}.~Brukner, ``{Dynamics of quantum
  causal structures},'' {\em Phys. Rev. X} {\bf 8} (2018), no.~1, 011047,
\href{http://arXiv.org/abs/1710.03139}{{\tt arXiv:1710.03139}}.

\bibitem{status}
A.~Ashtekar and J.~Lewandowski, ``{Background independent quantum gravity: a
  status report},'' {\em Class. Quant. Grav.} {\bf 21} (2004), no.~15,
  R53--R152, \href{http://arXiv.org/abs/gr-qc/0404018v2}{{\tt
  arXiv:gr-qc/0404018v2}}.

\bibitem{rovelli}
C.~Rovelli, {\em Quantum Gravity}.
\newblock Cambridge University Press, Cambridge, 2008.

\bibitem{Rovelli:1995ac}
C.~Rovelli and L.~Smolin, ``{Spin networks and quantum gravity},'' {\em Phys.
  Rev.} {\bf D52} (1995) 5743--5759,
\href{http://arXiv.org/abs/gr-qc/9505006}{{\tt arXiv:gr-qc/9505006}}.

\bibitem{Oriti:2013aa}
D.~Oriti, ``Group field theory as the 2nd quantization of Loop Quantum
  Gravity,'' \href{http://arXiv.org/abs/1310.7786}{{\tt arXiv:1310.7786}}.

\bibitem{Carrozza:2020akv}
S.~Carrozza, S.~Gielen, and D.~Oriti, ``{Editorial for the Special Issue
  ''Progress in Group Field Theory and Related Quantum Gravity Formalisms''},''
  {\em Universe} {\bf 6} (2020), no.~1, 19,
  \href{http://arXiv.org/abs/2001.08428}{{\tt arXiv:2001.08428}}.

\bibitem{flppdspinfoam}
J.~Engle, R.~Pereira, and C.~Rovelli, ``Flipped spinfoam vertex and loop
  gravity,'' {\em Nucl. Phys. B} {\bf 798} (2008) 251--290,
  \href{http://arXiv.org/abs/0708.1236v1}{{\tt arXiv:0708.1236v1}}.

\bibitem{LQGvertexfinite}
J.~Engle, E.~Livine, and C.~Rovelli, ``{LQG vertex with finite Immirzi
  parameter},'' {\em Nucl. Phys. B} {\bf 799} (2008) 136--149,
  \href{http://arXiv.org/abs/0711.0146}{{\tt arXiv:0711.0146}}.

\bibitem{liftng}
{Ma{\"\i}t{\`e} Dupuis and Etera R. Livine}, ``{Lifting SU(2) spin networks to
  projected spin networks},'' {\em Phys. Rev. D} {\bf 82} (2010), no.~6,
  \href{http://arXiv.org/abs/1008.4093}{{\tt arXiv:1008.4093}}.

\bibitem{Dupuis:2011wy}
M.~Dupuis, L.~Freidel, E.~R. Livine, and S.~Speziale, ``{Holomorphic Lorentzian
  Simplicity Constraints},'' {\em J. Math. Phys.} {\bf 53} (2012) 032502,
  \href{http://arXiv.org/abs/1107.5274}{{\tt arXiv:1107.5274}}.

\bibitem{ruhl}
W.~R{\"u}hl, {\em {The Lorentz Group and Harmonic Analysis}}.
\newblock W. A. Benjamin, New York, 1970.

\bibitem{Steinhaus:2020lgb}
S.~Steinhaus, ``{Coarse Graining Spin Foam Quantum Gravity\textemdash{}A
  Review},'' {\em Front. in Phys.} {\bf 8} (2020) 295,
  \href{http://arXiv.org/abs/2007.01315}{{\tt arXiv:2007.01315}}.

\bibitem{Pithis:2014uva}
A.~G.~A. Pithis and H.-C. Ruiz~Euler, ``{Anyonic statistics and large horizon
  diffeomorphisms for Loop Quantum Gravity Black Holes},'' {\em Phys. Rev. D}
  {\bf 91} (2015) 064053,
\href{http://arXiv.org/abs/1402.2274}{{\tt arXiv:1402.2274}}.

\bibitem{Broukal:2025cgx}
E.~Broukal, A.~Di~Biagio, E.~Bianchi, and M.~Christodoulou, ``Observables are
  glocal,'' \href{http://arXiv.org/abs/2508.02346}{{\tt arXiv:2508.02346}}.

\bibitem{Bengyat:2026med}
O.~Bengyat, {\v{C}}.~Brukner, and M.~Christodoulou, ``Quantum Permutations and
  Beyond Quantum Controlled Reference Frames,''
  \href{http://arXiv.org/abs/2608.16532}{{\tt arXiv:2608.16532}}.

\bibitem{Bianchi_2011}
E.~Bianchi, P.~Don{\'a}, and S.~Speziale, ``Polyhedra in loop quantum
  gravity,'' {\em Physical Review D} {\bf 83} (Feb, 2011).

\bibitem{bianchisommer}
E.~Bianchi and H.~M. Haggard, ``{Discreteness of the volume of space from
  Bohr-Sommerfeld quantization},'' {\em Phys. Rev. Lett.} {\bf 107} (2011)
  011301,
\href{http://arXiv.org/abs/1102.5439}{{\tt arXiv:1102.5439}}.

\bibitem{Bianchi:2012ev}
E.~Bianchi and R.~C. Myers, ``{On the Architecture of Spacetime Geometry},''
  {\em Class. Quant. Grav.} {\bf 31} (2014) 214002,
\href{http://arXiv.org/abs/1212.5183}{{\tt arXiv:1212.5183}}.

\bibitem{Brown:1994py}
J.~D. Brown and K.~V. Kuchar, ``{Dust as a standard of space and time in
  canonical quantum gravity},'' {\em Phys. Rev. D} {\bf 51} (1995) 5600--5629,
\href{http://arXiv.org/abs/gr-qc/9409001}{{\tt arXiv:gr-qc/9409001}}.

\bibitem{Kuchar1990}
K.~V. Kuchar and C.~G. Torre, ``{Gaussian reference fluid and interpretation of
  quantum geometrodynamics},'' {\em Phys. Rev.} {\bf D43} (1991)
419--441.

\bibitem{Schlick1948-SCHGKUZ-2}
M.~Schlick, {\em Gesetz, Kausalit\"{a}t und Wahrscheinlichkeit}.
\newblock Gerold \& Co, Vienna, 1948.

\end{thebibliography}
\end{document}